\documentclass[11pt,a4paper]{article}
\pdfoutput=1

\usepackage{jheppub}
\makeatletter
\renewcommand{\@fpheader}{}
\makeatother
\usepackage{amsthm}
\usepackage{mathtools}
\usepackage{booktabs}
\usepackage{array}
\usepackage{longtable}
\usepackage{enumitem}
\usepackage{microtype}
\usepackage{xspace}
\usepackage{verbatim}
\renewcommand{\afterTocRuleSpace}{\clearpage}

\hypersetup{
  bookmarksdepth=subsubsection,
  pdftitle={Towards a full classification of free quotients of CICY threefolds},
  pdfauthor={Juntao Wang},
  pdfkeywords={Calabi-Yau manifolds, CICYs, free quotients, discrete symmetries, automorphisms}
}

\newtheorem{theorem}{Theorem}[section]
\newtheorem{proposition}[theorem]{Proposition}
\newtheorem{lemma}[theorem]{Lemma}

\newtheorem*{corollary*}{Corollary}
\newtheorem*{lemma*}{Lemma}
\theoremstyle{definition}
\newtheorem{definition}[theorem]{Definition}
\newtheorem{example}[theorem]{Example}
\theoremstyle{remark}

\newcommand{\CICY}{\ifmmode\mathrm{CICY}\else\textsc{CICY}\xspace\fi}
\newcommand{\PP}{\mathbb P}
\newcommand{\ZZ}{\mathbb Z}
\newcommand{\QQ}{\mathbb Q}
\newcommand{\RR}{\mathbb R}
\newcommand{\CC}{\mathbb C}
\newcommand{\cA}{\mathcal A}
\newcommand{\cO}{\mathcal O}
\newcommand{\Aut}{\operatorname{Aut}}
\newcommand{\Pic}{\operatorname{Pic}}
\newcommand{\Nef}{\operatorname{Nef}}
\newcommand{\Stab}{\operatorname{Stab}}

\newcommand{\GL}{\operatorname{GL}}

\newcommand{\im}{\operatorname{im}}
\newcommand{\ord}{\operatorname{ord}}
\newcommand{\Free}{\operatorname{Free}}

\title{\boldmath Towards a full classification\\
of free quotients of CICY threefolds}

\author{Juntao Wang}
\affiliation{Beijing Institute of Mathematical Sciences and Applications,\\
No.~544, Hefangkou Village, Huaibei Town, Huairou District, Beijing 101408, China}
\emailAdd{jtwang.bimsa@gmail.com}

\abstract{Free quotients of complete-intersection Calabi-Yau (CICY)
threefolds are usually constructed using automorphisms of an
ambient product of projective spaces. Different presentations
can reveal additional free actions, raising the question of
whether a classification based on a single configuration
matrix can be complete. In this paper, we develop computable
geometric criteria which establish, for $7{,}509$ of the
$7{,}820$ CICY-list entries under consideration, that every
finite free action on every smooth member of a chosen
presentation extends to the ambient product. For all
$7{,}509$ entries, we further prove that arbitrary finite
chains of configuration identities yield no additional nontrivial free quotients up to
free equivariant deformation. For at least $7{,}487$ of these
entries, this conclusion holds up to isomorphism.
Moreover, for $7{,}126$ of the $7{,}509$ entries, we rule
out nontrivial finite free actions throughout the smooth
projective deformation type.
These results provide a systematic alternative to
case-by-case analysis and substantially narrow the search
for additional free quotients of CICY threefolds.
}

\begin{document}
\addtocontents{toc}{\protect\linespread{1}\protect\selectfont
  \protect\enlargethispage{2\baselineskip}}
\maketitle
\raggedbottom

\section{Introduction}
\label{sec:introduction}

Let $X$ be a simply connected Calabi-Yau threefold.  If a finite group $G$
acts on $X$ by holomorphic automorphisms and no nonidentity element fixes a
point, then
\begin{equation}
  Y=X/G,\qquad \pi_1(Y)\simeq G .
  \label{eq:quotient}
\end{equation}
The quotient is again a smooth Calabi-Yau threefold, since a free finite
action preserves the holomorphic three-form by the holomorphic Lefschetz
formula \cite{AtiyahBott1968}.  Such quotients provide
a basic source of non-simply connected compactification spaces; in heterotic
models their fundamental groups can support discrete Wilson lines
\cite{CHSW1985,Witten1985,BraunHeOvrutPantev2005}.
The standard list of configuration matrices for CICY threefolds in
products of projective spaces provides a finite setting in which to
study this construction systematically
\cite{GreenHubsch1987,CandelasEtAl1988}.
Ref.~\cite{Braun2011} listed free actions induced by ambient
automorphisms for the original $7{,}890$ configuration matrices.
However, this list need not be complete
for the underlying threefold.  One CICY can admit several
product-projective presentations, and a symmetry that is nonlinear in one may
be linear in another.  Using the favourable presentations of
ref.~\cite{AndersonEtAl2017}, the search for cyclic actions in
ref.~\cite{GrayWang2022} found free actions absent from the original
fixed-presentation list.

The basic question is whether a smooth CICY threefold $X$ has one
product-projective presentation in which every finite free action on $X$
is induced by the ambient product. A complete classification in that
presentation would then capture its free actions without enumerating all
other presentations. A configuration matrix, however, describes a family
of threefolds. For each configuration identity considered here, some smooth
threefold admits both presentations. An identity valid for general defining
equations need not identify all smooth members of two configuration families: a special smooth
member of one may have no isomorphic representative in the other.

We therefore separate the problem into two questions.
First, under what conditions is every finite free action
on every smooth member of a chosen configuration $C_0$
induced by automorphisms of its ambient product?
Second, under what conditions does a complete classification
on $C_0$ also cover free quotients arising in other
configurations? We address the first question through computable
topological and cohomological criteria, and the second
by studying configuration identities and the possible CICY
presentations within a smooth projective deformation type.
Under suitable geometric conditions, we show that a
smooth member of another configuration $C$, together
with its given free action, can be carried to a member
of $C_0$ either by isomorphism or by equivariant
deformation. The classification on $C_0$ then covers
the corresponding free quotients up to isomorphism
or deformation, respectively. This does not require
the action to be ambient-induced in $C$ itself.

Our two sufficient criteria for the first question use data determined by
the configuration matrix, without selecting special defining equations.
They consequently apply to every smooth member of the chosen family,
including members with larger automorphism groups.

The stronger criterion is based on the ambient-extension
argument of ref.~\cite{Yanez2022}. We formulate its
hypotheses as three embedding conditions, E1--E3:
the restricted ambient hyperplane classes form an
integral basis of $\Pic(X)$, their nonnegative span
is the full nef cone, and the ambient coordinates
give the complete section spaces of the corresponding
line bundles.
E1 and E2 force every automorphism to permute the
ambient divisor classes, while E3 allows it to extend
to an automorphism of the ambient product.
Thus every automorphism, not only those belonging
to finite freely acting groups, is ambient-induced.

We study the $7{,}820$ entries of the standard CICY list
obtained by excluding the $22$ product entries and the
$48$ non-product entries for which
ref.~\cite{AndersonEtAl2017} did not find a favourable
presentation. Here favourable means that the restricted
ambient hyperplane classes span $\Pic(X)$ over $\QQ$.
Our criteria require the stronger integral basis
condition E1, which we verify separately.

We establish E1--E3 for every smooth member of chosen
presentations associated with the $4{,}874$ CICY-list
entries identified as K\"ahler favourable in
ref.~\cite{AndersonEtAl2017}. For a further $2{,}635$ entries, we use E2$^\chi$ as an
alternative to E2 for finite free actions.
Following the column-by-column search strategy of
ref.~\cite{ChandraEtAl2024}, we use nef inequalities
and a definiteness condition to reduce the possible
integral actions on $\Pic(X)$ to a finite list.
Divisibility conditions for free cyclic actions then
exclude every finite-order candidate that does not permute the
ambient divisor classes. Together with E1 and E3,
this gives an ambient realization of every finite
free action on every smooth member of the chosen
presentations. The two criteria establish completeness for $7{,}509$
of the $7{,}820$ entries considered. Throughout this paper we count numbered entries of the standard CICY list.
Different entries can belong to the same deformation type.
We refer to the $4{,}874$ entries treated using E1--E3 as the
\emph{direct class} and to the $2{,}635$ entries treated using
E1, E2$^\chi$ and E3 as the \emph{extended class}.

For the $4{,}874$ direct-class entries, we independently exclude
nontrivial finite free actions in $4{,}800$ chosen presentations.
The remaining $74$ admit free actions listed in
ref.~\cite{Braun2011}, after relabelling the configuration matrices.
For the other $2{,}635$ entries, we perform the ambient
classification directly. Of these, $2{,}625$ admit no
nontrivial finite free action on any smooth member.
For each of the remaining ten, $C_3$ is the only possible
nontrivial freely acting group. Ref.~\cite{GrayWang2022}
listed these actions in the favourable
presentations, while free
quotients of the same order were constructed earlier
in refs.~\cite{CandelasDavies2010,CandelasConstantin2012}. We prove
that these ten families exhaust the nontrivial finite free actions
on smooth members of the $2{,}635$ chosen presentations.
We also verify that each of the ten families contains smooth
members on which $C_3$ acts freely.

We next ask whether a finite chain of configuration identities can
reveal free quotients missed by the starting presentation. For all
$7{,}509$ entries, we show that no new nontrivial free quotients
arise up to free equivariant deformation. We also determine all
reachable reduced configuration matrices whenever a nontrivial
free quotient can occur.

We use the deformation invariance of the general K\"ahler
cone~\cite{Wilson1997} to compare divisor classes
under parallel transport.
For the $4{,}874$ direct-class entries, the big ambient divisor
classes remain unchanged along any chain of identities. We recover
the remaining rows from the bases of K3 fibrations over curves and
genus-one fibrations over surfaces. When necessary, we deform all
$\mathbb{F}_2$ bases simultaneously to $\mathbb{P}^1\times\mathbb{P}^1$
while preserving the given free action on the threefold.
Combining this reconstruction with a finite enumeration gives all
reachable reduced matrices for the direct class
(Theorem~\ref{thm:common-member-return}).

For the $2{,}635$ extended-class entries, no identity chain is
required. Using the general nef cone and divisibility conditions,
we exclude nontrivial finite free actions throughout the smooth
projective deformation type for $2{,}625$ entries. For the remaining
ten entries in Table~\ref{tab:ten}, only $C_3$ can act freely and
nontrivially. We enumerate all $35$ reduced matrices in these ten
cases and recover the starting presentation up to equivariant
isomorphism for every ordinary CICY threefold in these deformation
types carrying a free $C_3$-action
(Theorems~\ref{thm:extended-deformation} and~\ref{thm:extended-cicy-return}).

Of the $74$ direct-class entries admitting nontrivial free actions,
only $22$ have a pair of identical $\mathbb{P}^1$ rows, a necessary
condition for an $\mathbb{F}_2$ base to arise. Thus for at least
$7{,}509-22=7{,}487$ entries, an equivariant isomorphism suffices
for every nontrivial finite free action arising along an identity
chain. For $4{,}501$ of the $4{,}800$ direct-class entries with no nontrivial
finite free action in the chosen presentation, the exclusion extends
to the entire smooth projective deformation type. Together with the
$2{,}625$ extended-class entries, this gives a total of $7{,}126$.

For each of the remaining $311$ entries, the enumeration in
Subsection~\ref{sec:direct-reachable} gives a finite list containing
every reachable reduced configuration matrix. Finding all nontrivial
finite free actions on smooth members of the reachable configurations
is likely to require substantial further computation. Determining
when different actions yield isomorphic quotients may also require
new geometric tools. We leave both problems for future work and
focus here on the $7{,}509$ entries for which we establish
completeness.

The paper is organized as follows.
Section~\ref{sec:target} establishes the criteria for
completeness in a chosen presentation, and
Section~\ref{sec:verification} develops methods for
verifying these criteria from configuration data.
Section~\ref{sec:results} applies them to the CICY list
and determines which chosen presentations admit nontrivial finite free actions.
Section~\ref{sec:configuration-changes} extends completeness
to related configurations, up to isomorphism or equivariant
deformation.
Section~\ref{sec:conclusion} summarizes our results.
The appendices contain the technical proofs and geometric
constructions used in the main text.
\section{Completeness criteria for a single presentation}
\label{sec:target}
In this section and the next, we fix a configuration matrix and ask whether,
for every smooth threefold it defines, every free quotient can be obtained
from an action induced by automorphisms of the ambient product.  Section~\ref{sec:configuration-changes}
then considers the relation to smooth threefolds described by other
configurations. Throughout, a Calabi-Yau threefold is a smooth connected
projective threefold $X$ over $\CC$ with $K_X\simeq\cO_X$ and
$H^1(X,\cO_X)=H^2(X,\cO_X)=0$.
\subsection{Free actions, divisors and effective curves}

Let $C$ be a product-projective CICY presentation of a fixed connected smooth
threefold $X$, written as
\begin{equation}
 X\subset \cA_C=\prod_{r=1}^{m_C}\PP^{n_{C,r}}.
 \label{eq:embedding}
\end{equation}
Here $m_C$ is the number of rows of the configuration matrix, and the $r$th
row corresponds to the factor $\PP^{n_{C,r}}$.
We include in $\Aut(\cA_C)$ the permutations of equal-dimensional
projective factors.  Define
\begin{equation}
 \Stab_{\cA_C}(X)=\{a\in\Aut(\cA_C):a(X)=X\}
 \label{eq:stabilizer}
\end{equation}
and define the subgroup realized by ambient automorphisms,
\begin{equation}
 \Aut_{\mathrm{lin}}(X;C)=
 \im\bigl(\Stab_{\cA_C}(X)\longrightarrow\Aut(X)\bigr).
 \label{eq:visible}
\end{equation}
Let $\Free_{\mathrm{intr}}(X)$ denote the finite subgroups of $\Aut(X)$
acting freely, and let $\Free_{\mathrm{lin}}(X;C)$ denote those contained in
$\Aut_{\mathrm{lin}}(X;C)$.  Our goal is to choose one presentation $C_0$
for which
\begin{equation}
 \Free_{\mathrm{lin}}(X;C_0)=\Free_{\mathrm{intr}}(X).
 \label{eq:free-target}
\end{equation}

A sufficient way to obtain \eqref{eq:free-target} is to realize every
automorphism of $X$ in the chosen ambient space.  This is stronger than what
we need for free quotients.  To establish it, we first ask how an automorphism
acts on divisors and curves.  Their intersection numbers and cones constrain
the action without reference to a presentation.

Since $X$ is smooth, $\Pic(X)$ can be viewed either as the group of line
bundles under tensor product or as Cartier divisors modulo linear equivalence.
A divisor is a formal integral sum of codimension-one subvarieties.
An effective curve is a nonnegative integral sum of irreducible algebraic
curves.  For an irreducible curve $C\subset X$, the intersection number
$D\cdot C$ is the degree of $\cO_X(D)$ restricted to the normalization of
$C$.

Divisors that have the same intersection numbers with all curves are called
numerically equivalent.  The real vector space of numerical divisor classes
is denoted by $N^1(X)_\RR$,
and the dual space of numerical curve classes is denoted $N_1(X)_\RR$.
For a Calabi-Yau threefold, $H^1(X,\cO_X)=0$, and the integral numerical
divisor lattice is $N^1(X)_\ZZ=\Pic(X)/\Pic(X)_{\rm tors}$.
Torsion classes are those killed by multiplication by a nonzero integer.
They are invisible to intersection numbers, so they must be excluded
separately before the ambient classes can form an integral basis of $\Pic(X)$.

The closed cone generated by effective curves is the Mori cone
$\overline{\operatorname{NE}}(X)$.  A divisor class $D$ is \emph{nef}
(numerically effective) if
\begin{equation}
 D\cdot C\geq0
 \quad\hbox{for every effective curve }C.
 \label{eq:nef-definition}
\end{equation}
Thus the nef cone is the dual of the Mori cone.  It is also the closure of the
ample cone, and its interior is the ample cone \cite{Lazarsfeld2004}.

An automorphism $\varphi$ pulls back divisor classes and pushes forward curve
classes.  Both maps are integral and invertible.  If $D$ is nef and $C$ is
an effective curve, the projection formula gives
\begin{equation}
 (\varphi^*D)\cdot C=D\cdot\varphi_*C\geq0,
 \label{eq:aut-preserves-nef}
\end{equation}
because an isomorphism sends effective curves to effective curves
\cite{Fulton1998}.  Hence
$\varphi^*\Nef(X)\subseteq\Nef(X)$; applying the same argument to
$\varphi^{-1}$ gives equality.  Similarly, pushforward preserves the Mori
cone.  Pullback also preserves the cubic intersection form and $c_2(TX)$.

To turn these constraints into ambient coordinate transformations, we use
the hyperplane line bundles of the projective factors and their sections.
Following the extension argument of ref.~\cite{Yanez2022}, the next
subsection gives conditions on the integral Picard group, the nef cone and
these section spaces that ensure every automorphism of $X$ extends to the
ambient product.

\subsection{Ambient realization of all automorphisms}
\label{sec:materialization}

Fix one distinguished presentation and call it $C_0$:
\begin{equation}
 X\subset\cA_0=\prod_{r=1}^{m}\PP^{n_r}.
 \label{eq:distinguished-presentation}
\end{equation}
An action induced from a product-projective ambient space has a concrete
form.  Equal-dimensional projective factors may be permuted, giving the
corresponding row permutations of the configuration matrix, and the
homogeneous coordinates of each factor transform by projective linear maps.  The
transformed equations generate the same ideal sheaf on the ambient product.
Changes of generators can involve nonconstant coefficients and do not
give additional maps on the points of $X$.

Every action of this form restricts to an automorphism of $X$, giving a
homomorphism
\begin{equation*}
 \operatorname{res}_{C_0}:\Stab_{\cA_0}(X)\longrightarrow\Aut(X).
\end{equation*}
For the converse, we follow the ambient-extension argument of
ref.~\cite{Yanez2022}, which uses the primitive generators of the nef cone
and their section spaces. That work treats general complete intersections
of ample divisors. Here we state the required conditions explicitly and
verify them for our chosen CICY configurations in Section~\ref{sec:verification}.
Each row
of the configuration matrix corresponds to an ambient projective factor and
hence to a distinguished line bundle $L_r$ on $X$, with divisor class $J_r$.
For an intrinsic automorphism to arise from the ambient product, these line
bundles must first be recognizable intrinsically.

There are two possible obstructions at the level of divisor classes.  The
ambient classes $J_r$ may generate only a proper sublattice of
$\operatorname{Pic}(X)$, in which case the presentation misses integral divisor
classes on which an automorphism may act.  Even if they form an integral basis,
their nonnegative span may be smaller than the intrinsic nef cone, so an
automorphism preserving the nef cone need not permute the classes $J_r$.
The first two conditions below exclude these possibilities.  They identify the
ambient hyperplane classes with the primitive extremal generators of the nef
cone, forcing every automorphism to permute them.  At the level of the
configuration matrix, this recovers the permutation of the ambient rows.

A further obstruction occurs at the level of homogeneous coordinates.
Once $\phi^*L_r \simeq L_s$, pullback gives an isomorphism
$H^0(X,L_r)\to H^0(X,L_s)$. An ambient extension must carry the
subspace spanned by the restricted coordinates of the $r$th factor
onto the corresponding subspace for the $s$th factor. The third
condition makes both subspaces the full section spaces.

Thus the three conditions below successively ensure that the chosen
presentation captures the integral divisor lattice, identifies its ambient
rows with the intrinsic nef-cone generators, and realizes the complete
coordinate spaces associated with those rows. We call these three requirements the embedding conditions E1--E3, in the order in which they
enter the proof.
Let $\pi_r:\cA_0\to\PP^{n_r}$ be the projection onto the $r$th factor.  Set
$H_r=\pi_r^*\cO_{\PP^{n_r}}(1)$ and $L_r=H_r|_X$, and denote the divisor
class of $L_r$ in $\Pic(X)$ by $J_r$.  We use the same symbol for its images
in $N^1(X)_\ZZ$ and $N^1(X)_\RR$.

\paragraph{Embedding condition E1: the ambient classes give the full integral Picard group.}
The first condition is that restriction gives an isomorphism of free abelian
groups
\begin{equation*}
 \Pic(\cA_0)\xrightarrow{\ \sim\ }\Pic(X).
 \tag{E1}
\end{equation*}
Since $\Pic(\cA_0)=\bigoplus_r\ZZ H_r$, this says that
$\Pic(X)=\bigoplus_r\ZZ J_r$.  To see why the integral statement is needed,
let $\Lambda_{\mathrm{amb}}=\sum_r\ZZ J_r$ be the group of divisor
classes obtained by taking integer combinations of the ambient hyperplane
classes.  If the $J_r$ form a basis only after tensoring with $\QQ$, then
$\Lambda_{\mathrm{amb}}$ may still be a proper subgroup of finite index in
$\Pic(X)$.  For example, $\Pic(X)$ could contain a divisor class $D$ satisfying
$2D=J_1+J_2$, even though $D\notin\Lambda_{\mathrm{amb}}$.  E1 rules this out:
it requires $\Lambda_{\mathrm{amb}}=\Pic(X)$, so the $J_r$ form an integral
basis of the full Picard group.

\paragraph{Embedding condition E2: the ambient cone is the full nef cone.}
The second condition is
\begin{equation*}
 \Nef(X)=\sum_r\RR_{\geq0}J_r.
 \tag{E2}
\end{equation*}
Each $J_r$ is nef because it is the restriction of a globally generated
ambient hyperplane bundle (its sections have no common zero), and
$J_1+\cdots+J_m$ is ample.  Thus the cone generated by the $J_r$ is always
contained in $\Nef(X)$; the reverse inclusion is the substantive part of E2.
Together with E1, E2 says that the rays $\RR_{\geq0}J_r$ are all the extremal
rays of the intrinsic nef cone and that each $J_r$ is the first nonzero
integral point on its ray.  These two conditions already determine how an
automorphism can act on the ambient divisor classes.

\begin{lemma}[Permutation of the ambient divisor classes]
\label{lem:frame}
If E1 and E2 hold, then every $\varphi\in\Aut(X)$ permutes the classes
$\{J_1,\ldots,J_m\}$.
\end{lemma}

\begin{proof}
We use the nef-cone argument of ref.~\cite{Yanez2022}.
An automorphism preserves the nef cone and acts on $N^1(X)_\ZZ$ by an integral
lattice automorphism with integral inverse.  By E1 the $J_r$ are primitive
and linearly independent, while E2 identifies their rays with all extremal
rays of the nef cone.  Thus initially
$\varphi^*J_r=\lambda_rJ_{\sigma(r)}$ for a permutation $\sigma$ and some
$\lambda_r>0$.  An integral lattice automorphism with integral inverse sends
primitive vectors to primitive vectors.  Since both $J_r$ and
$J_{\sigma(r)}$ are primitive, $\lambda_r=1$.  Hence
$\varphi^*J_r=J_{\sigma(r)}$.
\end{proof}

\paragraph{Embedding condition E3: the ambient coordinates give all sections.}
The first two conditions tell us how an automorphism acts on the divisor
classes $J_r$, but not yet how it acts on homogeneous coordinates.  Recall
that $J_r$ is the divisor class of the line bundle
$L_r=H_r|_X$.  The homogeneous coordinates of the $r$th projective factor
restrict to sections of $L_r$, and these sections are what give the map
$X\to\mathbb P^{n_r}$ in the chosen presentation.  If $L_r$ had additional
sections not coming from the ambient coordinates, an automorphism could act
on those extra sections and its action would not necessarily be a linear
coordinate transformation of the displayed factor.  We therefore require
\begin{equation*}
 H^0(\cA_0,H_r)\xrightarrow{\ \sim\ }H^0(X,L_r)
 \qquad\text{for every }r.
 \tag{E3}
\end{equation*}
Let $x_{r,0},\ldots,x_{r,n_r}$ be the homogeneous coordinates of the $r$th
projective factor.  E3 says exactly that their restrictions to $X$ form a
basis of $H^0(X,L_r)$.  Thus, when an automorphism identifies two of the line
bundles $L_r$, the pullbacks of the coordinates of one factor are linear
combinations of the coordinates of the other factor.  E3 does not create an
automorphism from an arbitrary permutation of the $J_r$; it allows an
automorphism already known to permute these classes to be extended to the
ambient product.

\begin{lemma}[Unique ambient extension from coordinate sections]
\label{lem:lift}
Assume E1 and E3.  An automorphism $\varphi\in\Aut(X)$ is induced by a
unique element of $\Aut(\cA_0)$ preserving $X$ if and only if it permutes
the classes $\{J_r\}$.
\end{lemma}

\begin{proof}
An automorphism of $\cA_0$ preserving $X$ permutes equal-dimensional
factors and hence their classes $J_r$.  Conversely, suppose that
$\varphi^*J_r=J_{\sigma(r)}$ for a permutation $\sigma$.  By E1 this
gives an isomorphism $\varphi^*L_r\simeq L_{\sigma(r)}$.  As in
ref.~\cite{Yanez2022}, pullback of sections then gives
\[
 H^0(X,L_r)\xrightarrow{\ \sim\ }H^0(X,L_{\sigma(r)}).
\]
By E3 the ambient coordinates form bases of both spaces, so
$n_r=n_{\sigma(r)}$.  In these bases the pullbacks of the $r$th
coordinates define a projective isomorphism
$a_r:\PP^{n_{\sigma(r)}}\to\PP^{n_r}$ satisfying
$\pi_r(\varphi(x))=a_r(\pi_{\sigma(r)}(x))$ for every $x\in X$.
Changing the line-bundle isomorphism rescales the coordinate matrix,
since $X$ is connected and projective.  The maps $a_r$, together with
the permutation $\sigma$, therefore give an ambient automorphism $F$
with $F|_X=\varphi$.

For uniqueness, let $B$ be an ambient automorphism fixing $X$ pointwise.
Its factor permutation fixes each $J_r$, so E1 makes this permutation
trivial.  On each factor the resulting projective transformation fixes
$\pi_r(X)$ pointwise.  This image is irreducible because $X$ is smooth
and connected, and it spans $\PP^{n_r}$ by E3.  The fixed points of a
projective transformation form the union of the projectivized
eigenspaces of its matrix.  The irreducible image lies in one such
space, which must be the whole factor since the image spans it.
Thus each matrix is scalar, and $B$ is the identity.
\end{proof}

The next theorem states this ambient-extension argument
\cite{Yanez2022} under E1--E3 and applies it to free actions.

\begin{theorem}[Ambient realization of all automorphisms]
\label{thm:materialization}
If $C_0$ satisfies E1--E3, restriction is an isomorphism
\begin{equation}
 \Stab_{\cA_0}(X)\xrightarrow{\ \sim\ }\Aut(X).
 \label{eq:materialization}
\end{equation}
Consequently, for every product-projective CICY presentation $C$ explicitly
identified with the same $X$,
\begin{equation}
 \Aut_{\mathrm{lin}}(X;C)
 \subseteq \Aut(X)=\Aut_{\mathrm{lin}}(X;C_0).
 \label{eq:all-presentations-in-one}
\end{equation}
Thus every finite free action visible in any such presentation, and in fact
every intrinsic automorphism of $X$, is induced by ambient transformations in
$C_0$.  In particular,
\begin{equation}
 \Free_{\mathrm{lin}}(X;C_0)=\Free_{\mathrm{intr}}(X).
 \label{eq:e123-free-completeness}
\end{equation}
\end{theorem}

\begin{proof}
Lemma~\ref{lem:frame} shows under E1 and E2 that every automorphism of $X$
permutes the classes $J_r$.  Lemma~\ref{lem:lift} then gives a unique ambient
extension of every automorphism.  Hence the restriction map is bijective;
since it is a group homomorphism, this proves \eqref{eq:materialization}.
An action visible in any other presentation is already a subgroup of
$\Aut(X)$, so \eqref{eq:all-presentations-in-one} follows immediately.
If $G\subset\Aut(X)$ is finite and acts freely, its inverse image under the
isomorphism \eqref{eq:materialization} is a unique subgroup of
$\Stab_{\cA_0}(X)$ with the same action on $X$.  It is therefore free, which
proves \eqref{eq:e123-free-completeness}.
\end{proof}

\subsection{An alternative to E2 for finite free actions}
\label{sec:e2chi}

When E1--E3 hold, the preceding argument identifies every automorphism of $X$ with an automorphism visible in the chosen ambient product. For the classification of free quotients, however, this conclusion can sometimes be obtained without proving the full equality in E2. It is enough to show that every element of every finite freely acting subgroup preserves the set of ambient divisor classes $\{J_1,\ldots,J_m\}$. E1 and E3 then realize those elements as ambient projective transformations exactly as before. The purpose of this section is to replace E2 by a finite criterion which proves that every automorphism occurring in a finite free action must preserve the set $\{J_1,\ldots,J_m\}$.

\subsubsection{From an arbitrary lattice action to finitely many possibilities}

Without E2, we no longer know that an automorphism must permute the
ambient divisor classes $J_1,\ldots,J_m$.  Its action on
$\operatorname{Pic}(X)$ is therefore, a priori, an element of the
group $\operatorname{GL}(m,\mathbb Z)$.  The first question is whether the
intrinsic numerical data of a given CICY are strong enough to restrict this
action to finitely many possibilities.

This need not hold in general.  The use of $c_2$ to constrain automorphisms
is established: if $c_2$ is strictly positive on nonzero nef classes, then
the nef classes with bounded $c_2$ pairing form a compact set
\cite{LesieutreSatriano2021}.  Here we obtain an explicit compact region
without first determining the nef cone.  We give below a sufficient
condition, expressed in terms of the triple intersection form and $c_2(TX)$,
under which the image
of each ambient divisor class $J_r$ under any automorphism is confined to a
compact region in $N^1(X)_\RR$.  The integral points in these regions
then give a finite and exhaustive list of possible Picard actions.  For the
CICY presentations satisfying this condition, the problem of determining
whether a finite free action can move the ambient divisor classes is therefore
reduced to a finite calculation.
Throughout this section we assume E1.  Thus $\Pic(X)$ is a free abelian group
with integral basis $J_1,\ldots,J_m$, and we may regard it as a lattice in
$N^1(X)_\RR$.  The pullback induced by an automorphism $\varphi$ on
$\Pic(X)$ is represented by a matrix $M_\varphi\in\GL(m,\ZZ)$, defined by
\begin{equation}
 \varphi^*J_r=\sum_{s=1}^m(M_\varphi)_{sr}J_s.
 \label{eq:picard-action-columns}
\end{equation}
In other words, the $r$th column of $M_\varphi$ is the coordinate vector of
the class
\begin{equation}
 v_r:=\varphi^*J_r
 \label{eq:vr-definition}
\end{equation}
in the basis $\{J_s\}$.  Therefore, to obtain a finite and exhaustive list of
possible matrices $M_\varphi$, it is enough to obtain a finite list of
possible classes $v_r$ for each column.

Two conditions satisfied by every $v_r$ provide the required bound.  First,
let $d(u,v,z)=u\cdot v\cdot z$ be the triple intersection form and let
$c_2\cdot u$ denote the pairing with $c_2(T_X)$.  Since both $d$ and $c_2(T_X)$
are preserved by automorphisms---for the latter, use
$\varphi^*T_X\simeq T_X$ and the naturality of Chern classes---we have
\begin{equation}
 c_2\cdot v_r=c_2\cdot J_r=: \kappa_r.
 \label{eq:c2-affine-slice}
\end{equation}
Thus $v_r$ lies in a fixed affine hyperplane.  More explicitly, if
\begin{equation}
 K_{c_2}:=\{x\in N^1(X)_\RR:c_2\cdot x=0\},
 \label{eq:kc2-definition}
\end{equation}
then every class in the same hyperplane as $J_r$ has the unique form
$J_r+x$ with $x\in K_{c_2}$.

Second, $J_r$ is nef, and an automorphism preserves the nef cone by
Equation~\eqref{eq:aut-preserves-nef}; hence $v_r$ is also nef.  Choose the
known ample class
\begin{equation}
 w:=J_1+\cdots+J_m,
 \label{eq:w-definition}
\end{equation}
which is the restriction of $\cO_{\cA_0}(1,\ldots,1)$.  The intersection of
nef divisor classes is nonnegative, so every possible column satisfies
\begin{equation}
 q_w(v_r):=d(v_r,v_r,w)=v_r^2\cdot w\geq0.
 \label{eq:qw-nonnegative}
\end{equation}
Notice that this argument does not assume $\varphi^*w=w$: it uses only that
both $v_r$ and $w$ are nef.

The two conditions obtained so far do not yet give a finite list of possible
classes.  The equation $c_2\cdot v=\kappa$ fixes only an affine
hyperplane, and the inequality $q_w(v)\geq0$ need not make the intersection
with that hyperplane bounded.  We therefore impose the following additional
condition on the known intersection form:
\begin{equation}
 x\in K_{c_2},\quad x\neq0
 \qquad\Longrightarrow\qquad
 q_w(x)<0.
 \label{eq:qw-negative-kernel}
\end{equation}
Equivalently, $q_w$ is negative definite on $K_{c_2}$.  To see why this
is the right condition, choose one point $v_0$ on the affine hyperplane
$c_2\cdot v=\kappa$.  Every other point on it is $v_0+x$ with
$x\in K_{c_2}$, and
\[
q_w(v_0+x)=q_w(v_0)+2d(v_0,x,w)+q_w(x).
\]
The last term is strictly negative and quadratic in $x$, while the middle
term is only linear.  Thus $q_w(v_0+x)\geq0$ can hold only for $x$ in a
bounded region.  This is exactly what turns the two necessary conditions
\eqref{eq:c2-affine-slice} and \eqref{eq:qw-nonnegative} into a finite lattice
enumeration.

The condition is not automatic for an arbitrary Calabi-Yau threefold and
does not follow merely from nefness.  The standard index theorem for divisor
intersections gives a negative hyperplane cut out by $w^2\cdot x=0$, whereas
$K_{c_2}$ is cut out by
$c_2\cdot x=0$; these hyperplanes need not agree
\cite{Lazarsfeld2004}.  We therefore verify
\eqref{eq:qw-negative-kernel} directly from the intersection numbers for each
presentation to which the finite-enumeration argument is applied.

\begin{proposition}[Finiteness of the possible Picard actions]
\label{prop:ellipsoid}
If $q_w$ restricted to $\ker(c_2\cdot -)$ is negative definite, then for
every integer $\kappa$ the set
\begin{equation}
 E_\kappa=\{v\in N^1(X)_\RR:q_w(v)\geq0,\ c_2\cdot v=\kappa\}
 \label{eq:ellipsoid}
\end{equation}
is compact.  Each class $\varphi^*J_r$ in the Picard action of an automorphism
lies in
$E_{c_2\cdot J_r}\cap\Pic(X)$.
\end{proposition}

\begin{proof}
If the affine hyperplane $c_2\cdot v=\kappa$ is empty, there is nothing to
prove.  Otherwise choose one point $v_0$ on it.  Every other point on this
hyperplane is uniquely of the form
\begin{equation}
 v=v_0+x,\qquad x\in K_{c_2}.
 \label{eq:affine-decomposition}
\end{equation}
Fix any norm on the finite-dimensional vector space $K_{c_2}$.  Negative
definiteness gives a constant $a>0$ such that
$q_w(x)\leq-a\lVert x\rVert^2$.  The linear term is bounded by
$|d(v_0,x,w)|\leq b\lVert x\rVert$ for some $b>0$.  Consequently
\begin{equation}
 q_w(v_0+x)
 =q_w(v_0)+2d(v_0,x,w)+q_w(x)
 \leq q_w(v_0)+2b\lVert x\rVert-a\lVert x\rVert^2.
 \label{eq:ellipsoid-bound}
\end{equation}
The right-hand side is negative when $\lVert x\rVert$ is sufficiently large.
The condition $q_w(v)\geq0$ therefore bounds $\lVert x\rVert$.  Since
$E_\kappa$ is also closed, it is compact.

For the final statement, take $v_r=\varphi^*J_r$.  Equation
\eqref{eq:c2-affine-slice} places it in the required hyperplane, while
Equation~\eqref{eq:qw-nonnegative} gives $q_w(v_r)\geq0$.  Hence
$v_r\in E_{c_2\cdot J_r}\cap\Pic(X)$.
\end{proof}

For the enumeration, the bounded region can be written explicitly.
Choose an integral basis $k_1,\ldots,k_\ell$ of
$K_{c_2}\cap\Pic(X)$ and write an integral point in the $r$th affine slice as
\begin{equation}
 v=J_r+\sum_a z_a k_a,\qquad z_a\in\ZZ.
 \label{eq:integer-affine-slice}
\end{equation}
Set
\begin{equation}
 H_{ab}:=-d(k_a,k_b,w),\qquad b_a:=d(J_r,k_a,w).
 \label{eq:ellipsoid-data}
\end{equation}
Condition~\eqref{eq:qw-negative-kernel} says exactly that $H$ is positive
definite.  Expanding $q_w(v)$ and completing the square shows that
$q_w(v)\geq0$ is equivalent to
\begin{equation}
 (z-H^{-1}b)^{\mathsf T}H(z-H^{-1}b)
 \leq q_w(J_r)+b^{\mathsf T}H^{-1}b.
 \label{eq:completed-square-ellipsoid}
\end{equation}
All coefficients in this ellipsoid are rational and are determined by the
triple intersection numbers and the $c_2$ pairings.
Equation~\eqref{eq:completed-square-ellipsoid}
therefore gives an exact finite region in which all integral vectors $z$ can
be enumerated.

Because $\Pic(X)$ is a lattice, each compact set
$E_{c_2\cdot J_r}\cap\Pic(X)$ contains only finitely many points.  We first
enumerate these possible values of $v_r$.  We then express them in the E1
basis and place their coordinate vectors in the $r$th column of a matrix.
From the resulting finite collection, we take the integral matrices of
determinant $\pm1$ that preserve $d$ and $c_2$ and satisfy the further
necessary nef inequalities
\begin{equation}
 \begin{aligned}
 d(v_r,J_s,J_t)&\geq0,\quad d(v_r,v_r,J_s)\geq0,
 \quad d(v_r,v_r,v_r)\geq0,\\
 d(v_r,v_s,J_t)&\geq0\qquad(r\ne s),
 \end{aligned}
 \label{eq:nef-necessary}
\end{equation}
for $1\leq r,s,t\leq m$, where $v_r$ is the $r$th column.
These inequalities hold for an automorphism because every $v_r$ and every
$J_s$ is nef, and triple intersections of nef classes are nonnegative.
Denote the resulting finite set by
$\mathcal C(C_0)$.  Every automorphism matrix occurs in this set, but a
matrix in the set need not be induced by an automorphism.  Thus
\begin{equation}
 \{M_\varphi:\varphi\in\Aut(X)\}\subseteq\mathcal C(C_0).
 \label{eq:finite-picard-collection}
\end{equation}
This inclusion is the reason for the construction: it replaces the
group $\GL(m,\ZZ)$ by a finite collection containing every
automorphism matrix.  We use the
criterion below only when every integral point in the compact regions and
every compatible matrix have been included.

\subsubsection{Divisibility conditions for free cyclic actions}

The index divisibility for free actions and the lift of a cyclic action
to an invariant line bundle are used in ref.~\cite{Braun2011}.  We apply
these facts to all divisor classes fixed by a candidate Picard action.

For an integral divisor class $u\in\Pic(X)$, let $L_u$ be the corresponding
line bundle and write $\chi(X,u):=\chi(X,L_u)$.

Here $\langle g\rangle=\{1,g,\ldots,g^{n-1}\}$ denotes the cyclic group
generated by $g$, and
\begin{equation}
 \Pic(X)^{\langle g\rangle}
 :=\{u\in\Pic(X):h^*u=u\text{ for every }h\in\langle g\rangle\}
 =\{u\in\Pic(X):g^*u=u\}.
 \label{eq:invariant-picard-lattice}
\end{equation}
Thus $\Pic(X)^{\langle g\rangle}$ is the sublattice of divisor classes
invariant under the cyclic action.  Equality here is equality in $\Pic(X)$;
equivalently, the corresponding line bundles are isomorphic.  Only such
classes descend to the quotient $X/\langle g\rangle$, which is why the
divisibility statements below are imposed on $u,v,z$ in this sublattice.

\begin{theorem}[Divisibility for a free cyclic action]
\label{thm:descent}
Let $g\in\Aut(X)$ have order $n$, and suppose that the cyclic subgroup
$\langle g\rangle$ acts freely on $X$.  If
$\Lambda=\Pic(X)^{\langle g\rangle}$, then for every $u,v,z\in\Lambda$,
\begin{equation}
 n\mid d(u,v,z),\qquad
 n\mid c_2\cdot u,\qquad
 n\mid\chi(X,u),\qquad
 n\mid\chi(X,\Omega_X^1).
 \label{eq:descent-divisibility}
\end{equation}
\end{theorem}

\begin{proof}
We first show directly that every invariant line bundle comes from the
quotient.  Let $L$ satisfy $g^*L\simeq L$, and choose an isomorphism
$\alpha:g^*L\to L$.  Iterating it around the cyclic group gives an
automorphism
\begin{equation}
 \alpha\circ g^*\alpha\circ\cdots\circ(g^{n-1})^*\alpha:
 (g^n)^*L=L\longrightarrow L.
\end{equation}
Since $X$ is connected and projective, this automorphism is multiplication by
some $c\in\CC^\times$.  Choose $\lambda\in\CC^\times$ with
$\lambda^n=c^{-1}$ and
replace $\alpha$ by $\lambda\alpha$.  The resulting maps satisfy the cyclic
compatibility condition.  Thus the group action on $X$ lifts consistently to
the fibres of $L$.

Let $\pi:X\to Y=X/\langle g\rangle$.  Since the action is free, $\pi$ is an
unramified covering of degree $n$.  The quotient
$\overline L=L/\langle g\rangle\to Y$ is a line bundle and
$\pi^*\overline L\simeq L$.  Thus every invariant class $u\in\Lambda$ is the
pullback of a divisor class $\overline u$ on $Y$.  For every top-degree class
$\alpha$ on $Y$,
\begin{equation}
 \int_X\pi^*\alpha=n\int_Y\alpha.
\end{equation}
Applying this identity to the descended classes
$\overline u,\overline v,\overline z$ proves the divisibility of the triple
intersections.  Since the covering is
unramified, $T_X\simeq\pi^*T_Y$, giving the $c_2$ divisibility.
Hirzebruch-Riemann-Roch on $X$ and $Y$ similarly gives
$\chi(X,u)=n\chi(Y,\overline u)$.  Finally
$\Omega_X^1\simeq\pi^*\Omega_Y^1$, so
$\chi(X,\Omega_X^1)=n\chi(Y,\Omega_Y^1)$.  Equivalently, the last statement
follows from the holomorphic Lefschetz formula for a free action
\cite{AtiyahBott1968}.  The line-bundle divisibility is the ordinary-index
specialization of the character-valued-index constraint in
\cite{Braun2011}; the last condition is the same descent argument
applied to $\Omega_X^1$.
\end{proof}

For a finite-order matrix $M$ in this finite set, define
$\Lambda_M=\ker(M-1)\cap\Pic(X)$.  This is a saturated sublattice: if $kv$ is
fixed for a nonzero integer $k$, then $v$ is fixed.  Define
\begin{equation}
 \begin{split}
 c_d(M)&=\gcd\{d(u,v,z):u,v,z\in\Lambda_M\},\\
 c_{c_2}(M)&=\gcd\{c_2\cdot u:u\in\Lambda_M\},\\
 c_\chi(M)&=\gcd\{\chi(X,u):u\in\Lambda_M\}.
 \end{split}
 \label{eq:gcds}
\end{equation}
If all values in one of these sets vanish, we define its gcd to be zero.
Each gcd can be computed from finitely many values, as explained in
Subsection~\ref{sec:finite-picard-computation}.

\subsubsection{The free-action criterion}

We now use the divisibility conditions to test the finite-order candidate
matrices that do not permute $\{J_1,\ldots,J_m\}$.  If every such matrix
fails at least one test, we obtain the following alternative to E2 for the
classification of free actions.  We denote it by E2$^\chi$.\footnote{If the
line-bundle index divisibility holds on the whole invariant lattice, the
intersection and $c_2$ divisibilities follow.  We also check them to verify
consistency of the calculation.}

\begin{definition}[E2$^\chi$]
\label{def:e2chi}
Suppose $\mathcal C(C_0)$ has been completely determined.  The presentation
satisfies E2$^\chi$ when every finite-order $M\in\mathcal C(C_0)$ that does
not preserve $\{J_1,\ldots,J_m\}$ as a set violates at least one of the four necessary
divisibilities
\begin{equation}
 \ord(M)\mid c_d(M),\qquad
 \ord(M)\mid c_{c_2}(M),\qquad
 \ord(M)\mid c_\chi(M),\qquad
 \ord(M)\mid\chi(X,\Omega_X^1).
 \label{eq:e2chi}
\end{equation}
Here preserving the set means that there is a permutation $\sigma$ such that
$MJ_r=J_{\sigma(r)}$ for every $r$.  Under E1 the classes
$J_r$ form a basis of the whole Picard group, so there is no additional
Picard direction on which a matrix could act while still preserving this set.
\end{definition}

E2$^\chi$ only excludes actions on the Picard
lattice that move the ambient basis and could belong to a finite freely
acting group.

\begin{theorem}[Ambient realization of all free actions]
\label{thm:free-materialization}
If E1 and E3 hold, if $\mathcal C(C_0)$ has been completely determined as in
\eqref{eq:finite-picard-collection}, and if E2$^\chi$ holds, then
every finite subgroup of $\Aut(X)$ acting freely permutes the set
$\{J_1,\ldots,J_m\}$.  Consequently it is induced by a unique subgroup of
$\Stab_{\cA_0}(X)$.
\end{theorem}

\begin{proof}
Let $G\subseteq\Aut(X)$ be finite and act freely.  For any $g\in G$, put
$n=\ord(g)$ and $M=g^*$ on $\Pic(X)$.  Completeness of the candidate set
gives $M\in\mathcal C(C_0)$.  Since $M^n=(g^n)^*=1$, the matrix has finite
order and $\ord(M)\mid n$.

The subgroup $\langle g\rangle$ also acts freely, and its fixed Picard
classes form exactly $\Lambda_M$.  By Theorem~\ref{thm:descent}, $n$ divides
each of $c_d(M)$, $c_{c_2}(M)$, $c_\chi(M)$ and
$\chi(X,\Omega_X^1)$.  Hence $\ord(M)$ divides all four numbers as well.
By E2$^\chi$, a finite-order candidate that does not permute
$\{J_1,\ldots,J_m\}$ cannot satisfy all four divisibilities.  Thus $M$
permutes these classes.

Under E1 and E3, Lemma~\ref{lem:lift} now gives a unique ambient extension
$F_g$ of each $g\in G$.  Both $F_gF_h$ and $F_{gh}$ restrict to $gh$ on
$X$, so uniqueness gives $F_gF_h=F_{gh}$.  Likewise $F_1=1$ and
$F_{g^{-1}}=F_g^{-1}$.  These extensions therefore form the required
subgroup of $\Stab_{\cA_0}(X)$, and it is unique because each $F_g$ is unique.
\end{proof}

We have now obtained two sufficient routes to ambient completeness.  E1--E3
realize every automorphism, while E1, E3, the completely determined finite
collection $\mathcal C(C_0)$, and E2$^\chi$ realize every finite free action.

\section{Computable reformulations of the completeness criteria}
\label{sec:verification}

The criteria of Section~\ref{sec:target} are intrinsic statements about the divisor geometry
and automorphisms of a fixed threefold $X$.  To apply them systematically to
CICYs, we need criteria that can be verified directly from a chosen
configuration matrix, and that hold uniformly for every smooth member
represented by that configuration.  We now develop such criteria.

The four issues are the integral Picard lattice, the nef cone, the complete
section spaces of the ambient hyperplane bundles, and, for the alternative
free-action argument, the possible induced actions on the Picard lattice.
They will be treated in turn using integral curve classes and intersection
pairings, effective curves, Koszul cohomology, and the numerical invariants
preserved by automorphisms.  In each case the required data are determined by
the ambient dimensions and multidegrees, without choosing a special defining
polynomial.

We use the following notation.  Write
\begin{equation}
 \cA=\prod_{i=1}^{m}\PP^{n_i},\qquad
 Q=(q_{ia})_{\substack{1\leq i\leq m\\1\leq a\leq K}},
 \label{eq:configuration-notation}
\end{equation}
where the $a$th column
$q_a=(q_{1a},\ldots,q_{ma})$ is the multidegree of the $a$th defining
equation and $K$ is the number of equations.  The vector $e_i$ denotes the
$i$th standard basis vector of $\ZZ^m$.  A \emph{defining tuple} means a
choice $s=(p_1,\ldots,p_K)$ of multihomogeneous sections of these degrees;
its common zero set is the corresponding member $X_s$ of the CICY family.
The expected-dimension condition and the row-sum condition ensuring
triviality of the canonical bundle by adjunction are, respectively,
\begin{equation}
 \sum_i n_i-K=3,
 \qquad
 \sum_{a=1}^{K}q_{ia}=n_i+1\quad(1\leq i\leq m).
 \label{eq:cicy-dimension-cy}
\end{equation}
\subsection{Integral Picard lattices and E1}
\label{sec:integral-picard}

Let
\[
\Lambda_{\rm amb}
=
\sum_{i=1}^{m}\mathbb Z J_i,
\qquad
\Lambda_X
=
\operatorname{Pic}(X)/\operatorname{Pic}(X)_{\rm tors}.
\]
The smooth non-product CICY threefolds considered here are simply
connected \cite{Braun2011,GrayWang2022}. Hence $H_1(X,\ZZ)=0$, so
$H^2(X,\ZZ)$ is torsion-free by the universal coefficient theorem.
Since $H^1(X,\cO_X)=H^2(X,\cO_X)=0$, the exponential sequence
identifies $\Pic(X)$ with $H^2(X,\ZZ)$. Thus $\Lambda_X=\Pic(X)$.

Recall that a presentation is favourable over $\mathbb Q$ if
\[
\Lambda_{\rm amb}\otimes_{\mathbb Z}\mathbb Q
=
\Lambda_X\otimes_{\mathbb Z}\mathbb Q.
\]
Thus the ambient hyperplane classes span all divisor directions, but
favourability over $\mathbb Q$ does not yet imply E1: the lattice
$\Lambda_{\rm amb}$ may still have finite index in the intrinsic integral
Picard lattice.

Effective curves dual to the ambient classes were used in
ref.~\cite{AndersonEtAl2017} to determine the nef cone.
The same pairings also determine the integral Picard lattice, as the
following proposition shows.

\begin{proposition}[Curves dual to the ambient divisor classes]
\label{prop:dual-curves}
Assume that the presentation is favourable over $\mathbb Q$.  Suppose that,
for every ambient factor $i$, there is an effective integral curve
$C_i\subset X$ such that
\[
J_j\cdot C_i=\delta_{ij}.
\]
Then
\[
\Lambda_{\rm amb}=\Lambda_X
\]
and
\[
\operatorname{Nef}(X)
=
\sum_{i=1}^{m}\mathbb R_{\geq 0}J_i.
\]
For the threefolds considered here, these are precisely E1 and E2.
\end{proposition}

\begin{proof}
By favourability over $\mathbb Q$, every class
$D\in\Lambda_X$ can be written as
\[
D=\sum_i a_iJ_i,
\qquad
a_i\in\mathbb Q.
\]
The pairings with the $C_i$ determine the coefficients uniquely.
Since an integral divisor has integral degree on every integral curve,
\[
a_i=D\cdot C_i\in\mathbb Z.
\]
Hence the classes $J_i$ generate the full integral lattice $\Lambda_X$.

For the nef cone, set
\[
S=\sum_i\mathbb R_{\geq 0}J_i.
\]
Each $J_i$ is nef because it is the restriction of a globally generated
ambient hyperplane class, so
\[
S\subseteq\operatorname{Nef}(X).
\]
Conversely, let
\[
D=\sum_i a_iJ_i\in\operatorname{Nef}(X).
\]
Pairing with the effective curve $C_i$ gives
\[
a_i=D\cdot C_i\geq 0.
\]
Thus $D\in S$, and therefore
\[
\operatorname{Nef}(X)=S.
\]
\end{proof}

Proposition~\ref{prop:dual-curves} gives a particularly strong statement:
the same effective curves prove both the integral statement E1 and the
nef-cone statement E2.  For the alternative approach of Subsection~\ref{sec:e2chi}, however, such
a strong statement is not necessary.  There E2 is replaced by the
free-action criterion, so the remaining divisor-theoretic problem is only to
prove E1, namely that the ambient classes form the full integral Picard
lattice.

For this purpose effectivity is no longer essential.  What matters is that an
integral divisor has integral degree on every integral one-cycle.  We may
therefore use any integral one-cycle classes that can be obtained from the
configuration matrix to determine whether a fractional enlargement of
$\Lambda_{\rm amb}$ is possible.

For brevity write
\[
L=\Lambda_{\rm amb},
\qquad
L_{\mathbb Q}=L\otimes_{\mathbb Z}\mathbb Q.
\]
For the lattice test below we also require the $J_i$ to be independent
over $\QQ$. This follows when the pairing matrix has rank $m$.
Favourability gives
\[
L\subseteq\Lambda_X\subseteq L_{\mathbb Q},
\]
with $[\Lambda_X:L]<\infty$.  Let $B$ be a collection of known integral
one-cycle classes and define
\[
N_B
=
\left\{
x\in L_{\mathbb Q}
:
x\cdot C\in\mathbb Z
\text{ for every }C\in B
\right\}.
\]
Every intrinsic integral divisor must pair integrally with every class in
$B$, and hence
\[
L\subseteq\Lambda_X\subseteq N_B.
\]
Thus $N_B$ is an upper bound on the possible intrinsic Picard lattice obtained
from the currently known curve pairings. Similar bounds from intersection
pairings are used in computations of numerical cycle groups
\cite{PoonenTestavanLuijk2015}. If $N_B=L$, E1 is
already proved.  If $N_B$ is larger, the remaining points represent possible
fractional divisor classes that must be excluded by additional information.

Choose integral one-cycle classes $C_\alpha\in B$ and form their pairing
vectors
\[
b_\alpha
=
\bigl(
J_1\cdot C_\alpha,\ldots,J_m\cdot C_\alpha
\bigr)
\in\mathbb Z^m.
\]
Let $P_B$ be the integer matrix whose columns are the vectors $b_\alpha$.
The columns of $P_B$ are elements of the dual lattice
\[
L^\vee=\operatorname{Hom}(L,\mathbb Z)\simeq \mathbb Z^m.
\]
Their integer span encodes all divisor pairings that can be obtained from
integer combinations of the known one-cycles. The Smith normal form
\cite{Cohen1993} of
$P_B$ determines whether this span is the whole dual lattice. In particular,
if $P_B$ has rank $m$ and all its nonzero Smith invariant factors are equal
to one, then its columns generate $\mathbb Z^m$.  Equivalently, there
exist integral one-cycles $\Gamma_i$ such that
\[
J_j\cdot\Gamma_i=\delta_{ij}.
\]
For any intrinsic integral divisor
\[
D=\sum_i a_iJ_i,
\qquad
a_i\in\mathbb Q,
\]
we then obtain
\[
a_i=D\cdot\Gamma_i\in\mathbb Z.
\]
Hence
\[
L=\Lambda_X.
\]
Notice that the cycles $\Gamma_i$ need not be effective: they may be signed
integral combinations of the original classes $C_\alpha$.  This is sufficient
for E1.  Unlike the effective curves in
Proposition~\ref{prop:dual-curves}, these cycles need not determine the nef cone.

\subsubsection{Verifying E1 by integral curve pairings}
\label{sec:e1-actual-classes}
\label{sec:e1-exact-scan}

\paragraph{The pairing matrix.}
We first specify the classes in $B$.  Since $X$ is a smooth compact threefold, Poincar\'e
duality sends an integral class in $H^4(X,\ZZ)$ to an integral class in
$H_2(X,\ZZ)$.  We denote this map by $\operatorname{PD}$.  For every
$1\leq j\leq k\leq m$, set
\begin{equation}
 \gamma_{jk}=\operatorname{PD}(J_jJ_k)\in H_2(X,\ZZ),
 \qquad
 b_{jk}=
 \bigl(d_{1jk},\ldots,d_{mjk}\bigr)^{\mathsf T}.
 \label{eq:e1-pd-columns}
\end{equation}
The equality for the pairing vector follows from
\[
 J_i\cdot\gamma_{jk}=\int_XJ_iJ_jJ_k=d_{ijk}.
\]
The second Chern class supplies one further integral homology class
\begin{equation}
 \gamma_{c_2}=\operatorname{PD}\bigl(c_2(TX)\bigr),
 \qquad
 b_{c_2}=
 \bigl(c_2\cdot J_1,\ldots,c_2\cdot J_m\bigr)^{\mathsf T}.
 \label{eq:e1-c2-column}
\end{equation}
Neither construction requires the Poincar\'e-dual class to be represented by
an effective curve.  Its integrality in $H_2(X,\ZZ)$ is all that is used for
E1.

A vertical line in the $i$th ambient factor contributes the column $e_i$
to the pairing matrix $P_B$.  Curves of this type in an ambient $\PP^1$
factor were constructed and counted in ref.~\cite{BuchbinderEtAl2017}
by setting the coefficient polynomials in the other coordinates to zero.
For each row $i$ of $Q$, we compute the top Chern number $\mathsf B_i$
in \eqref{eq:direct-top-chern-number} using
\eqref{eq:direct-top-chern-coefficient}.  The top Chern class argument
in Subsection~\ref{sec:e2-4874} shows, independently of E1, that
$\mathsf B_i\neq0$ guarantees such a line on every smooth member.
We thus obtain the pairing matrix
\begin{equation}
 P_B=
 \left(
  (b_{jk})_{j\leq k}\ \middle|\ b_{c_2}\ \middle|\
  (e_i)_{\mathsf B_i\neq0}
 \right).
 \label{eq:e1-pairing-matrix}
\end{equation}
We used SymPy~\cite{SymPy2017} to compute the Smith normal form of $P_B$.

\paragraph{Excluding fractional divisor classes.}
If $P_B$ has rank less than $m$, the test is inconclusive.
Otherwise its Smith invariant factors $s_1,\ldots,s_m$ give
\[
 \Lambda_X/L\subseteq N_B/L\simeq\bigoplus_{i=1}^m\ZZ/s_i\ZZ.
\]
If all $s_i=1$, then $L=\Lambda_X$.  Otherwise it suffices to exclude
the elements of prime order in $N_B/L$, since every nontrivial subgroup
contains such an element.  Analogous prime-by-prime tests are used
in Picard-lattice computations for K3 surfaces \cite{Festi2018}.
Write a representative as
$v=p^{-1}\sum_i a_iJ_i$, with $p$ prime and not all $a_i$ divisible by
$p$, and set $L_v=L+\ZZ v$.
If $v$ were an integral divisor, the triple intersection form, the $c_2$
pairing, and the Euler characteristic would be integral on all of $L_v$.
Intersection and Riemann-Roch integrality were also used to exclude
fractional divisor classes in the Picard-rank-one Calabi-Yau examples
of ref.~\cite{Lee2008}.
For the last condition, Hirzebruch-Riemann-Roch gives
\begin{equation}
\chi\bigl(X,\mathcal O_X(u)\bigr)
=
\frac{u^3}{6}
+
\frac{c_2(TX)\cdot u}{12}
\in\mathbb Z
\qquad\text{for every }u\in L_v.
\label{eq:overlattice-hrr-integrality}
\end{equation}
For a $\ZZ$-basis $D_1,\ldots,D_m$ of $L_v$, it suffices to test
$d(D_i,D_j,D_k)$ and $c_2\cdot D_i$ on basis vectors, and the cubic index
in \eqref{eq:overlattice-hrr-integrality} at
$u=\sum_i t_iD_i$ with $t_i\in\ZZ_{\geq0}$ and $\sum_i t_i\leq3$.
The last finite test follows by applying the standard finite-difference
expansion \cite{CahenChabert2016} in each variable.
A noninteger value anywhere on $L_v$ excludes $v$.

\paragraph{Additional curve classes.}
To exclude a remaining $v$, we seek an integral one-cycle of degree
$\beta$ with $v\cdot\beta\notin\ZZ$.  Appendix~\ref{sec:stable-map-appendix}
defines a number $n_\beta$ from the configuration, using genus-zero stable
maps \cite{Kontsevich1995,FultonPandharipande1997}.
By Lemma~\ref{lem:stable-map-picard}, $n_\beta\neq0$ guarantees such
a cycle on every smooth member.
We test the degrees $\beta=e_i+e_j$ and then $\beta=e_i+e_j+e_k$ with
distinct indices.  In each group we first try the degrees pairing
nonintegrally with the most remaining candidates.
Excluding every prime-order candidate proves $L=\Lambda_X$.
A remaining candidate or an unfinished required test leaves the
calculation inconclusive.

\begin{example}[A complete integral-E1 calculation for CICY 7367]
\label{ex:e1-7367}
Consider the favourable presentation
\begin{equation}
 X=\left[
 \begin{array}{c|rrrrrrr}
  \PP^1&1&1&0&0&0&0&0\\
  \PP^2&0&1&1&0&1&0&0\\
  \PP^1&0&0&1&1&0&0&0\\
  \PP^2&1&0&0&1&0&1&0\\
  \PP^4&0&0&0&0&2&1&2
 \end{array}
 \right].
 \label{eq:e1-7367-configuration}
\end{equation}
The line numbers $(\mathsf B_1,\ldots,\mathsf B_5)=(0,8,0,4,92)$
give the columns $e_2,e_4,e_5$ in \eqref{eq:e1-pairing-matrix}.
The Smith factors of $P_B$ are $(1,1,1,2,4)$, so
$N_B/L\simeq\ZZ/2\ZZ\oplus\ZZ/4\ZZ$.  Both $J_1$ and $J_3$
pair evenly with every column, and the three elements of order two
are represented by
\[
 v_1=\frac{J_1}{2},\qquad v_3=\frac{J_3}{2},\qquad
 v_{13}=\frac{J_1+J_3}{2}.
\]
For $v=v_1$ or $v_3$, the Riemann-Roch polynomial in
\eqref{eq:overlattice-hrr-integrality} takes the value $1$ at $v$.
However, $D=v+J_5\in L_v$ has $D^3=13$ and $c_2\cdot D=64$,
giving $13/6+64/12=15/2$ and excluding both extensions.
The lattice $L+\ZZ v_{13}$ passes the integrality tests.

For $\beta=(1,1,0,0,0)$, the localization sum~\eqref{eq:fixed-graph-sum}
has $360$ terms and gives $n_\beta=8$.
Lemma~\ref{lem:stable-map-picard} therefore gives an
effective integral one-cycle of degree $\beta$ on every smooth member.
Since $v_{13}\cdot\beta=1/2$, the last extension is also excluded,
and $L=\Lambda_X$.
\end{example}

\subsection{Effective curves and E2}

Consider the projection
\[
 \widehat\pi_i:X\longrightarrow\prod_{j\neq i}\PP^{n_j}
\]
that forgets the $i$th factor. Once E1 holds, we can test E2 using
curves in the fibres of these projections, regardless of their degrees.

\begin{proposition}[Coordinate-projection criterion for E2]
\label{prop:e2-projection}
Assume E1.  Then E2 holds if and only if every map
$\widehat\pi_i$ contracts a nonzero effective curve.
\end{proposition}

\begin{proof}
If $C_i$ is contracted by $\widehat\pi_i$, then
$J_j\cdot C_i=0$ for $j\neq i$.  The class
$J_{\rm tot}=\sum_jJ_j$ is ample, so
$J_i\cdot C_i=J_{\rm tot}\cdot C_i>0$.  Writing a nef divisor as
$D=\sum_ja_jJ_j$, E1 and the inequalities
$0\leq D\cdot C_i=a_i(J_i\cdot C_i)$ give $a_i\geq0$ for every $i$.
This proves E2.

Conversely, suppose E2 holds.  The class $\sum_{j\neq i}J_j$ lies on the
boundary of the nef cone and is therefore not ample.  It is the pullback by
$\widehat\pi_i$ of $\cO(1,\ldots,1)$ on the factors other than the $i$th.  If
$\widehat\pi_i$ were finite, this pullback would be ample \cite{Lazarsfeld2004}.  Hence the
projection has a positive-dimensional projective fibre, and that fibre
contains a curve.
\end{proof}

\subsubsection{Existence of vertical lines}
\label{sec:e2-4874}

To obtain the unit pairings of Proposition~\ref{prop:dual-curves},
we look for lines of multidegree $e_i$. In the ambient product these
lines are parametrized by
\begin{equation}
 \mathcal M_i=\operatorname{Gr}(2,n_i+1)\times
 \prod_{j\neq i}\PP^{n_j}.
 \label{eq:direct-line-parameter}
\end{equation}
Let $\mathcal S_i$ be the tautological rank-two bundle on the Grassmannian
and $h_j$ the hyperplane class from the $j$th projective factor. Put
\begin{equation}
 \ell_a=\sum_{j\neq i}q_{ja}h_j.
\end{equation}
For $W\in\operatorname{Gr}(2,n_i+1)$, a degree-$q$ form restricts
to an element of $\operatorname{Sym}^q W^\vee$ on the line $\PP(W)$.
The defining equations therefore give
a section of
\begin{equation}
 \mathcal F_i=
 \bigoplus_{a=1}^K
 \left(\operatorname{Sym}^{q_{ia}}\mathcal S_i^\vee
 \otimes\cO(\ell_a)\right)
 \longrightarrow\mathcal M_i.
 \label{eq:direct-obstruction-bundle}
\end{equation}
Its zeros parametrize the lines of multidegree $e_i$ contained in $X$.
By \eqref{eq:cicy-dimension-cy},
\begin{equation}
 \operatorname{rk}\mathcal F_i
 =\sum_a(q_{ia}+1)
 =K+n_i+1
 =\dim\mathcal M_i.
\end{equation}
The top Chern number
\begin{equation}
 \mathsf B_i=\int_{\mathcal M_i}c_{\rm top}(\mathcal F_i)
 \label{eq:direct-top-chern-number}
\end{equation}
equals the degree-$e_i$ stable-map integral of
Appendix~\ref{sec:stable-map-appendix}. The numbers $\mathsf B_i$
are the genus-zero invariants used in ref.~\cite{AndersonEtAl2017}
to identify the
$4{,}874$ K\"ahler-favourable entries.

A nowhere-vanishing section would force $c_{\rm top}(\mathcal F_i)=0$,
as in Lemma~\ref{lem:stable-map-picard}. Thus if $\mathsf B_i\ne0$,
every smooth member contains a line $C_i$ with
\begin{equation}
 J_j\cdot C_i=\delta_{ij}.
 \label{eq:direct-unit-pairing}
\end{equation}
If the presentation is favourable over $\QQ$ and $\mathsf B_i\ne0$ for
every row, Proposition~\ref{prop:dual-curves} gives E1 and E2 on every
smooth member.

Let $x,y$ be the Chern roots of $\mathcal S_i^\vee$. By the splitting
principle, those of $\operatorname{Sym}^q\mathcal S_i^\vee$ are
$rx+(q-r)y$ for $0\leq r\leq q$. For a symmetric polynomial $f$,
the Grassmannian integration formula \cite{Fulton1998} reads
\begin{equation}
 \int_{\operatorname{Gr}(2,n_i+1)}f(x,y)
 =[x^{n_i}y^{n_i-1}](x-y)f(x,y).
 \label{eq:grassmannian-integration}
\end{equation}
Applying it to \eqref{eq:direct-top-chern-number} gives
\begin{equation}
 \mathsf B_i=
 \left[x^{n_i}y^{n_i-1}\prod_{j\neq i}h_j^{n_j}\right]
 (x-y)
 \prod_{a=1}^K\prod_{r=0}^{q_{ia}}
 \bigl(\ell_a+r x+(q_{ia}-r)y\bigr).
 \label{eq:direct-top-chern-coefficient}
\end{equation}

\paragraph{CICY $7707$.}
The configuration and the line numbers computed from
\eqref{eq:direct-top-chern-coefficient} are
\begin{equation}
 X=\left[
 \begin{array}{c|cc}
  \PP^1&1&1\\
  \PP^1&0&2\\
  \PP^3&3&1
 \end{array}
 \right],
 \qquad
 (\mathsf B_1,\mathsf B_2,\mathsf B_3)=(36,10,192).
 \label{eq:vertical-lines-7707}
\end{equation}
Thus every smooth member contains a vertical line in each direction.
Fixing both $\PP^1$ coordinates leaves a cubic and a linear equation
in $\PP^3$, so every fibre of $\widehat\pi_3$ contains a curve.
Any such curve gives $a_3\geq0$ for a nef divisor $D=\sum_j a_jJ_j$.
The line supplied by $\mathsf B_3\ne0$ also gives the unit pairing
$J_3\cdot C_3=1$ used to prove E1.

\subsection{Section spaces and E3}
\label{sec:direct-e3-proof}

For $L_i=\cO_X(e_i)$, E3 requires the $n_i+1$ coordinates of the $i$th
factor to restrict to a basis of $H^0(X,L_i)$. Since
$H^1(\cA,\cO_\cA(e_i))=0$, the restriction sequence for the ideal sheaf
$\mathcal I_X$ gives
\begin{equation}
 0\to H^0(\cA,\mathcal I_X(e_i))\to H^0(\cA,\cO_\cA(e_i))
 \xrightarrow{\rho_i} H^0(X,L_i)\to H^1(\cA,\mathcal I_X(e_i))\to 0.
 \label{eq:e3-restriction-sequence}
\end{equation}
The kernel of $\rho_i$ records linear relations among the coordinates on
$X$, and its cokernel measures the extra sections.

Let $q_1,\ldots,q_K$ be the defining multidegrees and put
$q_S=\sum_{a\in S}q_a$ for each subset $S$, with $q_{\varnothing}=0$.
Twisting the Koszul resolution by $\cO_{\cA}(e_i)$ and taking ambient
cohomology gives the spectral sequence \cite{Braun2011}
\begin{equation}
 E_1^{-p,q}=
 \bigoplus_{\substack{S\subseteq\{1,\ldots,K\}\\|S|=p}}
 H^q\!\left(\cA,\cO_{\cA}(e_i-q_S)\right)
 \Longrightarrow H^{q-p}(X,L_i).
 \label{eq:direct-e3-spectral-sequence}
\end{equation}
We use the two diagonals $q=p$ and $q=p-1$ to define
\begin{equation}
\begin{aligned}
 U_i&=\sum_p\ \sum_{|S|=p}
 h^p\!\left(\cA,\cO_{\cA}(e_i-q_S)\right),\\
 V_i&=\sum_{p\geq1}\ \sum_{|S|=p}
 h^{p-1}\!\left(\cA,\cO_{\cA}(e_i-q_S)\right).
\end{aligned}
\label{eq:direct-e3-UV}
\end{equation}

\begin{proposition}[A sufficient cohomological criterion for E3]
\label{prop:e3-koszul-criterion}
The number $U_i$ in \eqref{eq:direct-e3-UV} bounds $h^0(X,L_i)$ from above,
and $V_i$ bounds the dimension of the kernel of ambient restriction.
Consequently
\begin{equation}
 U_i=n_i+1,\qquad V_i=0
 \label{eq:direct-e3-condition}
\end{equation}
implies that
$H^0(\cA,\cO_{\cA}(e_i))\to H^0(X,L_i)$ is an isomorphism.
\end{proposition}

\begin{proof}
In \eqref{eq:direct-e3-spectral-sequence}, the diagonal $q=p$ contributes
to $H^0(X,L_i)$. For the truncated resolution of $\mathcal I_X(e_i)$
the corresponding diagonal is $q=p-1$. Summing dimensions gives
\begin{equation}
 h^0(X,L_i)\leq U_i,\qquad
 \dim\ker\rho_i=h^0(\cA,\mathcal I_X(e_i))\leq V_i.
 \label{eq:e3-kernel}
\end{equation}
Thus $V_i=0$ makes $\rho_i$ injective, and $U_i=n_i+1$ then forces
surjectivity. By the cohomology of line bundles on projective space
\cite{Bott1957} and the K\"unneth formula, both bounds depend only on
the configuration matrix.
\end{proof}

We used NumPy~\cite{NumPy2020} to evaluate the Koszul bounds in
\eqref{eq:direct-e3-UV}.

After eliminating equations linear in a single factor, we can identify
exactly which blocks of the matrix give extra sections.

\begin{proposition}[E3 for a fixed configuration]
\label{prop:e3-uniform}
Let $Q$ be a linearly reduced ordinary CICY configuration with a smooth,
connected member $X$ satisfying $h^1(X,\cO_X)=0$.
Fix a row $i$.  The ambient coordinate sections are linearly independent
on every such member.  Their restriction map is an isomorphism if and
only if there is no pair consisting of a nonempty column set $I$ and
a row set $R$ with $i\notin R$ such that
\begin{equation}
 \sum_{\alpha\in I}q_{i\alpha}=1,\qquad
 \sum_{\alpha\in I}q_{j\alpha}=
 \begin{cases}n_j+1&j\in R,\\0&j\notin R\cup\{i\},\end{cases}
 \qquad \sum_{j\in R}n_j=|I|.
 \label{eq:e3-exact-subset-test}
\end{equation}
In particular, E3 on one smooth member is equivalent to E3 on every
smooth member of this configuration.
\end{proposition}

To see the block in \eqref{eq:e3-exact-subset-test}, put $p=|I|$ and let
$\alpha_0$ be the unique column in $I$ of degree one in row $i$.
Grouping the factors in $R$ into $\cA_R$ and those outside $R\cup\{i\}$
into $\cA'$, we obtain
\[
 Q=\left[
 \begin{array}{c|ccc}
  \cA_R& B&\mathbf a&0\\
  \PP^{n_i}&0&1&\mathbf b\\
  \cA'&0&0&Q'
 \end{array}
 \right].
\]
Here $B$ consists of the $p-1$ columns in $I\setminus\{\alpha_0\}$.
The columns in $I$ exhaust the row sums on $R$, giving the zero block
at the top right. Appendix~\ref{app:e3-uniform-proof} proves that
restriction fails to be surjective precisely when such a block occurs.

\subsubsection{Graph embeddings}
\label{sec:graph-embeddings}
A graph embedding uses a missing section of $L_i$ as an additional
homogeneous coordinate of the $i$th factor. In the cases used in
Section~\ref{sec:results}, this section comes from a single column
\begin{equation}
 q_a=2e_r+e_i,\qquad \cA_r=\PP^1.
 \label{eq:early-graph-obstruction}
\end{equation}
This is \eqref{eq:e3-exact-subset-test} with $I=\{a\}$ and $R=\{r\}$.
The corresponding Koszul term is
\begin{equation}
 H^1\!\left(\cA,\cO_\cA(e_i-q_a)\right)
 =H^1\!\left(\PP^1,\cO_{\PP^1}(-2)\right)\simeq\CC.
 \label{eq:graph-extra-section}
\end{equation}
With coordinates $[u:v]$ on $\PP^1_r$ and $x$ on $\PP^{n_i}_i$, write
the defining polynomial as
\begin{equation}
 p=a(x)u^2+b(x)uv+c(x)v^2.
\end{equation}
Here $a,b,c$ are linear in $x$. In $\PP^{n_i+1}$ with coordinates
$[x:z]$, replace $p=0$ by
\begin{equation}
 F_1=vz-2ua-vb=0,
 \qquad
 F_2=uz+ub+2vc=0.
 \label{eq:early-graph-equations}
\end{equation}
Since $uF_1-vF_2=-2p$, forgetting $z$ recovers $p=0$. This projection
is regular, since $x=0$ would imply $uz=vz=0$ and hence $z=0$.
Conversely, on $p=0$ the formulas
\[
 z=\frac{2ua+vb}{v}\quad(v\ne0),\qquad
 z=-\frac{ub+2vc}{u}\quad(u\ne0)
\]
agree on the overlap and give a regular inverse. The same argument works
simultaneously for several columns provided no source $\PP^1$ is itself
enlarged, since each pair of equations determines its own added coordinate.
The isomorphism identifies the hyperplane classes of corresponding
factors and hence preserves E1 and E2.

Related changes of presentation use splittings and contractions
\cite{CandelasEtAl1988,AndersonEtAl2017}, and extra sections also occur
in generalized CICYs \cite{AndersonEtAl2016gCICY}.
For a general hypersurface of bidegree $(d,1)$ in $\PP^1\times\PP^n$
with $d\leq n$, ref.~\cite{Ottem2015} uses extra sections to embed it
in $\PP^1\times\PP^{n+d-1}$. For $d=2$ the Cox coordinates satisfy
\begin{equation}
 a+vz_1=0,\qquad b-uz_1+vz_2=0,\qquad c-uz_2=0.
 \label{eq:ottem-d2-relations}
\end{equation}
Setting $z=-uz_1-vz_2$ gives \eqref{eq:early-graph-equations}.
The chart argument above applies to every defining tuple of the full
complete intersection. The source row in \eqref{eq:early-graph-obstruction}
also occurs as the $n=1$ case of the type-2 rows in ref.~\cite{BrodieEtAl2023}.

The full family of the new configuration allows arbitrary coefficients
in the two graph equations, and the added coordinates may occur in the
other equations. The next proposition gives conditions under which
E1--E3 hold throughout this family.

\begin{proposition}[The smooth graph family]
\label{prop:graph-whole-family}
Let $Q^{\rm gr}$ be obtained from $Q$ by the graph replacement
\eqref{eq:early-graph-equations}, with source $\PP^1_r$ and target $\PP^{n_i}_i$.
The vertical-line numbers \eqref{eq:direct-top-chern-number} satisfy
\begin{equation}
 \mathsf B_j(Q^{\rm gr})=\mathsf B_j(Q)\qquad\text{for every row }j.
 \label{eq:graph-line-number-invariance}
\end{equation}
If one smooth member of $Q$ satisfies E1, then every smooth connected member
of $Q^{\rm gr}$ satisfies E1. If also
$\mathsf B_j(Q)\ne0$ for all $j$ and the bounds \eqref{eq:direct-e3-condition}
hold for every row of $Q^{\rm gr}$, then every such member satisfies E1--E3.
\end{proposition}

\begin{proof}
Write $h,H$ for the source and target hyperplane classes. For $j\ne i$,
enlarging the target raises the required power of $H$ in
\eqref{eq:direct-top-chern-coefficient} by one. The new columns supply
exactly this factor. For $j=r$ their contribution changes from $H^3$
to $H^4$, and for $j\ne r,i$ it changes from $H+2h$ to
$(H+h)^2=H(H+2h)$ since $h^2=0$. For $j=i$, the required powers of the
Grassmannian roots $x,y$ each rise by one, and
$(x+h)^2(y+h)^2=xy(x+2h)(y+2h)$. This proves
\eqref{eq:graph-line-number-invariance}, also for successive compatible replacements.

The graph isomorphism identifies the row classes on one graph member with
the original ones. The smooth coefficient locus is a nonempty Zariski open
subset of a product of vector spaces, hence connected. The row bundles
extend over it, so an integral basis on one member remains an integral
basis on every member by parallel transport and $\Pic(Y)\simeq H^2(Y,\ZZ)$.
This gives E1. When all $\mathsf B_j$ are nonzero, the vertical lines have
the unit pairings \eqref{eq:direct-unit-pairing}, so
Proposition~\ref{prop:dual-curves} gives E2. The assumed bounds give E3 by
Proposition~\ref{prop:e3-koszul-criterion}.
\end{proof}

\begin{example}[An E3 failure resolved by a graph embedding]
\label{ex:direct-7888-graph}
Let $X$ be any smooth member of CICY $7888$ in its original configuration
\begin{equation}
 X=
 \left[
 \begin{array}{c|cc}
  \PP^1&0&2\\
  \PP^4&4&1
 \end{array}
 \right].
 \label{eq:early-7888-original}
\end{equation}
Twisting the Koszul resolution by $\cO_\cA(0,1)$ gives the degrees
\begin{equation}
 (0,1),\quad(0,-3),\quad(-2,0),\quad(-2,-4).
\end{equation}
The two terms of negative $\PP^4$-degree have no cohomology, while
$h^1(\cA,\cO_\cA(-2,0))=1$. The kernel and cokernel of restriction
in \eqref{eq:e3-restriction-sequence} therefore have dimensions
zero and one, giving $h^0(X,\cO_X(0,1))=5+1=6$.
Using the sixth section as a coordinate in
\eqref{eq:early-graph-equations} yields
\begin{equation}
 X^{\rm gr}=
 \left[
 \begin{array}{c|ccc}
  \PP^1&0&1&1\\
  \PP^5&4&1&1
 \end{array}
 \right]\simeq X.
 \label{eq:early-7888-graph}
\end{equation}
For the new matrix, \eqref{eq:direct-e3-UV} gives
\begin{equation}
 (U_u,V_u)=(2,0),\qquad (U_x,V_x)=(6,0).
\end{equation}
Thus E3 holds for every smooth member of the graph configuration.
By \eqref{eq:graph-line-number-invariance}, both matrices have
$(\mathsf B_1,\mathsf B_2)=(4,640)$.
\end{example}

In the computation we check \eqref{eq:direct-e3-condition} on every
row after each graph embedding. More generally, under the following
positivity hypothesis, replacing the curve blocks first allows us
to complete all row section spaces in finitely many steps.

\begin{proposition}[Finite completion of the row section spaces]
\label{prop:e3-finite-completion}
Let $X$ be a smooth, connected ordinary CICY threefold
with $h^1(\cO_X)=h^2(\cO_X)=0$.  Suppose
$c_2(X)\cdot D>0$ for every nonzero nef class $D$.
After eliminating pure linear equations, replace each maximal group of
proportional ambient classes of numerical dimension one by its common
$\PP^1$ base.  This replacement is an isomorphism, as proved in
Lemma~\ref{lem:curve-compression}.  In the resulting configuration let
$r_i$ be the number of columns $2e_s+e_i$ with $n_s=1$ and $s\ne i$.
Then
\begin{equation}
 h^0(X,L_i)=n_i+1+r_i.
 \label{eq:e3-exact-deficit}
\end{equation}
Applying \eqref{eq:early-graph-equations} once to each of these columns
gives an ordinary CICY presentation satisfying E3 for every row, after
exactly $\sum_i r_i$ replacements.
\end{proposition}

\begin{proof}
After curve replacement, every block in \eqref{eq:e3-exact-subset-test}
reduces to a single column $2e_s+e_i$ contributing one extra section,
as proved in Appendix~\ref{app:e3-uniform-proof}. This gives
\eqref{eq:e3-exact-deficit}. Each source row represents a fibre class with
exactly two sections, so it cannot itself require enlargement. Each
replacement removes one such column and introduces none.
\end{proof}

The isomorphisms transport any given finite free action and preserve
its quotient. Ambient realization also requires the action to permute
the new row classes, as in Lemma~\ref{lem:lift}.

The positivity assumption on $c_2$ holds for all $7{,}509$ chosen
presentations in Section~\ref{sec:results}.  For the $4{,}874$ direct-class
presentations, E2 expresses every nef class as a nonnegative combination
of the $J_i$, and the computed pairings $c_2\cdot J_i$ are all positive.
For the $2{,}635$ extended-class presentations, the verified condition
\eqref{eq:qw-negative-kernel} rules out a nonzero nef class $D$ with
zero $c_2$ pairing: it would have $q_w(D)<0$, whereas nefness gives
$q_w(D)\geq0$.  A negative pairing is also impossible, since
$c_2\cdot w>0$ and adding a positive multiple of $w$ would give a nonzero
nef class with zero pairing.

\subsection{Finite Picard actions and the free-action criterion}
\label{sec:finite-picard-computation}

To test E2$^\chi$ for a favourable presentation $C_0$ satisfying E1,
we adapt the column-by-column search of ref.~\cite{ChandraEtAl2024}.
That search compares two threefolds within a prescribed range.
Here \eqref{eq:completed-square-ellipsoid} bounds all possible images
of each $J_r$ under automorphisms of $X$.

\begin{enumerate}[label=\textbf{\arabic*.},leftmargin=*]
\item \emph{Enumerate the possible columns.}
  Choose an integral basis of $K_{c_2}\cap\Pic(X)$ and check that
  $H$ in \eqref{eq:ellipsoid-data} is positive definite by exact
  rational arithmetic. For each $J_r$, enumerate all lattice points
  in \eqref{eq:completed-square-ellipsoid} by an exact
  $LDL^{\mathsf T}$ recursion adapted to the shifted centre
  \cite{FinckePohst1985}. Round the interval bounds outwards and
  check each point against the original inequality.

\item \emph{Assemble the candidate matrices.}
  Keep the primitive columns $v_r$ satisfying
  \begin{equation}
    d(v_r,J_s,J_t)\geq0,\qquad
    d(v_r,v_r,J_s)\geq0,\qquad
    d(v_r,v_r,v_r)=d(J_r,J_r,J_r).
    \label{eq:algorithm-column-filters}
  \end{equation}
  Combine one column from each list, retaining the unimodular matrices
  that preserve $d$ and satisfy the mixed inequalities
  $d(v_r,v_s,J_t)\geq0$ in \eqref{eq:nef-necessary}.
  The affine slices already fix the $c_2$ pairings. A partial set of
  columns dependent modulo a prime cannot extend to a unimodular matrix
  and may be discarded. This gives $\mathcal C(C_0)$ in
  \eqref{eq:finite-picard-collection}.

\item \emph{Find the invariant lattices.}
  For each $M$ that does not permute the $J_i$, determine its order
  exactly. Discard matrices of infinite order. For the others, put
  $n=\ord(M)$. If an element $g$ of a finite freely acting group
  induces $M$, then $n\mid\ord(g)$, so Theorem~\ref{thm:descent}
  requires $n\mid\chi(X,\Omega_X^1)$. Whenever this test is met,
  compute an integral basis
  $\lambda_1,\ldots,\lambda_\ell$ of
  $\Lambda_M=\ker(M-1)\cap\Pic(X)$.

\item \emph{Test divisibility on $\Lambda_M$.}
  By multilinearity, the gcds of $d(\lambda_i,\lambda_j,\lambda_k)$
  and $c_2\cdot\lambda_i$ give $c_d(M)$ and $c_{c_2}(M)$ in
  \eqref{eq:gcds}. For $c_\chi(M)$ it suffices to take the gcd of
  \[
    \chi\Bigl(X,\sum_i a_i\lambda_i\Bigr),
    \qquad a_i\in\ZZ_{\geq0},\quad \sum_i a_i\leq3.
  \]
  The index has total degree at most three. Its coefficients in the
  basis $\prod_i\binom{a_i}{k_i}$ are finite differences at the origin,
  hence integral linear combinations of the displayed values.
  The basis polynomials are integer-valued on all of $\ZZ^\ell$
  \cite{CahenChabert2016}. Exclude $M$ if at least one gcd is not
  divisible by $n$.
\end{enumerate}

When $\mathcal C(C_0)$ is a group, conjugacy invariance allows us to
test divisibility once per class while checking the permutation
condition for each matrix.

For each of the $2{,}635$ extended-class entries, we verify that
$d$ is nonnegative on triples from the union $S$ of the column lists
in Step~2. For each candidate $M$, invariance of $d$ and
\eqref{eq:nef-necessary} give $M^{-1}J_i\in S$, so $M$ permutes $S$
by \eqref{eq:algorithm-column-filters}.
Since $S$ contains the basis, we enumerate the resulting group by a
stabilizer chain, taking one representative for each possible image
of the next basis vector while fixing the preceding ones.
Once $n\mid c_d(M)$, Riemann-Roch reduces the index test to the
$\lambda_i$ and their pairwise sums, since $6\mid(a^3-a)$ and
$2\mid(a^2-a)$ for every $a\in\ZZ$.

If the complete enumeration excludes every finite-order
nonpermutation matrix by \eqref{eq:e2chi}, then E2$^\chi$ holds.
Together with E1 and E3 this gives ambient realization of every
finite free action by Theorem~\ref{thm:free-materialization}.

\begin{example}[The free-action criterion for CICY 7559]
\label{ex:cicy7559-e2chi}
Take the favourable presentation
\begin{equation}
 X=
 \left[
 \begin{array}{c|ccccc}
  \PP^2&1&1&1&0&0\\
  \PP^1&0&0&1&1&0\\
  \PP^1&0&1&0&0&1\\
  \PP^1&1&0&0&0&1\\
  \PP^3&0&0&0&3&1
 \end{array}
 \right].
 \label{eq:cicy7559-conf}
\end{equation}
The E1 pairing matrix has five unit Smith factors.  For the five rows
the Koszul bounds are $(U_r,V_r)=(3,0),(2,0),(2,0),(2,0),(4,0)$.
Thus E1 and E3 hold on every smooth member.

The $c_2$ pairings are $(36,24,24,24,44)$.  In the integral basis
\[
 3J_2-2J_1,\quad J_3-J_2,\quad J_4-J_2,\quad 2J_2+3J_5-5J_1
\]
of $\ker(c_2\cdot-)\cap\Pic(X)$, the leading principal minors of
$H$ in \eqref{eq:ellipsoid-data} are $24,63,162,26244$.  All are
positive, so \eqref{eq:completed-square-ellipsoid} bounds the
possible columns.  The five ellipsoids contain $2,3,3,3,44$ lattice
points, respectively.  The column tests in
\eqref{eq:algorithm-column-filters} leave $2,3,3,3,1$ choices.
Of their $54$ combinations, four give unimodular matrices preserving
the triple intersections and satisfying the mixed nef inequalities.

Two of the four are row permutations, the identity and the
transposition $P$ of $J_3$ and $J_4$.  The other two are $R$ and
$PR$, where $R$ fixes $J_2,\ldots,J_5$ and sends
$J_1$ to $-J_1+J_2+J_3+J_4$.  Both have order two, and both fix
$D=J_2+J_5$.  The index $\chi(X,\Omega_X^1)=42$ is even.  For $D$,
\eqref{eq:cicy7559-conf} gives $D^3=20$ and $c_2\cdot D=68$, so
\[
 \chi(X,\cO_X(D))=\frac{20}{6}+\frac{68}{12}=9.
\]
An element of a finite free action inducing either matrix would have
even order, and Theorem~\ref{thm:descent} would make that order divide
$9$.  This excludes both candidates.  Hence E2$^\chi$ holds, and
Theorem~\ref{thm:free-materialization} gives an ambient realization of
every finite free action on every smooth member.
\end{example}

\section{Results on the CICY list}
\label{sec:results}
\label{sec:solver}

We apply the criteria of Sections~\ref{sec:target} and
\ref{sec:verification} to the $7{,}820$ non-product entries of the CICY list
for which a favourable presentation is available.  Subsection~\ref{sec:completeness-results}
gives our results on ambient realization.
Subsection~\ref{sec:free-action-results} determines which of the
$7{,}509$ chosen presentations covered by the two criteria admit
nontrivial finite free actions.

The $2{,}946$ alternative favourable configurations used below were
constructed by chains of ineffective splittings in ref.~\cite{AndersonEtAl2017}.
Ref.~\cite{GrayWang2022} searched these configurations for free cyclic actions.
A splitting may give another presentation of some smooth members, but
this alone does not cover the whole family. Our completeness results
apply to all smooth members of the chosen configuration. Section~\ref{sec:configuration-changes} gives
conditions under which every smooth member of another configuration
admits the chosen presentation, so its free quotients are also covered.

\subsection{Completeness results}
\label{sec:completeness-results}

\begin{table}[htbp]
\centering
\small
\begin{tabular}{@{}lrl@{}}
\toprule
Class of entries & Entries & Criterion \\
\midrule
Direct class & $4{,}874$ & E1--E3 \\
Extended class & $2{,}635$ & E1, E3 and E2$^\chi$ \\
\midrule
Total & $7{,}509$ & \\
\bottomrule
\end{tabular}
\caption{Entries for which the two criteria establish ambient realization
of every finite free action on every smooth member of the chosen
presentation.}
\label{tab:completeness-counts}
\end{table}

\paragraph{Rational favourability on every smooth member.}
We \href{https://github.com/jtwangbimsa-dragon/CICY_ambient_free_quotient_completeness/blob/3908e2726f99baeba5e24adc1015931c8b868ba3/code/check_uniform_picard.py}{verify} rational favourability directly on the $7{,}509$ chosen
matrices, including the graph presentations. For every subset $S$
of $p$ columns, put $q_S=\sum_{\alpha\in S}q_\alpha$. The same
ambient cohomology calculation as in Subsection~\ref{sec:direct-e3-proof} gives
\[
 H^{p+2}\bigl(\cA,\cO_{\cA}(e_i-q_S)\bigr)=0,\qquad
 H^{p+1}\bigl(\cA,\cO_{\cA}(q_\alpha-q_S)\bigr)=0
\]
for every row $i$ and every column $\alpha$.
The Koszul resolutions therefore give $H^2(X,L_i)=0$ and
$H^1(X,N_{X/\cA})=0$ on every smooth member $X$.
By Serre duality, the restricted Euler sequences and the conormal
sequence give surjections
\[
 \CC^m \twoheadrightarrow H^1(X,\Omega_{\cA}^1|_X)
 \twoheadrightarrow H^1(X,\Omega_X^1).
\]
The standard basis vectors map to the classes $J_i$. Since
$H^{2,0}(X)=0$, the $J_i$ span $\Pic(X)\otimes\QQ$.
We also verify that $(J_iJ_jw)_{ij}$ is nonsingular in every case,
where $w=\sum_i J_i$. Thus the $J_i$ form a rational basis.
The integral lattice tests of Subsection~\ref{sec:integral-picard} then determine whether
they form an integral basis.

\subsubsection*{Direct E1--E3 class}
\phantomsection
\label{sec:direct-e123-cohort}

The $4{,}874$ entries in the direct class are the K\"ahler-favourable
entries identified through genus-zero invariants in ref.~\cite{AndersonEtAl2017}.
Here we establish E1--E3 for every smooth member of their chosen
presentations, and hence ambient realization of all automorphisms.

\begin{table}[htbp]
\centering
\small
\begin{tabular}{@{}lrrl@{}}
\toprule
Chosen presentation & Entries & Ambient factors & E1--E2 proof \\
\midrule
Standard-list configuration & $4{,}615$ & $29{,}519$ & vertical lines \\
Chosen graph configuration & $259$ & $1{,}405$ & Proposition~\ref{prop:graph-whole-family} \\
\midrule
Total satisfying E1--E3 & $4{,}874$ & $30{,}924$ & all three conditions proved \\
\bottomrule
\end{tabular}
\caption{The entries satisfying the strongest ambient-realization criterion.}
\label{tab:direct-e123-cohort}
\end{table}

For every ambient row, the nonzero top-Chern coefficient in
\eqref{eq:direct-top-chern-coefficient} supplies the curves required by
Proposition~\ref{prop:dual-curves}, and therefore proves E1 and E2 for every
smooth member of the family.  Proposition~\ref{prop:e3-koszul-criterion}
proves E3 in the $4{,}615$ unchanged presentations. For the $259$ graph
presentations, E1--E2 follow from Proposition~\ref{prop:graph-whole-family},
and the same Koszul test proves E3.
Theorem~\ref{thm:materialization} therefore shows that every
automorphism of every smooth member of these $4{,}874$ entries is ambient-linear in the chosen
presentation.

\subsubsection*{Extended class}
\phantomsection
\label{sec:extended-class}

For a further $2{,}635$ entries, the alternative criterion of
Subsection~\ref{sec:e2chi} proves that every finite free action is
ambient-linear.  This conclusion uses E1, E3 and E2$^\chi$.

Table~\ref{tab:extended-e1-routes} groups the extended-class
presentations by the first test in Subsection~\ref{sec:e1-exact-scan}
that proves integral E1.

\begin{table}[htbp]
\centering
\small
\begin{tabular}{@{}lr@{}}
\toprule
Proof of integral E1 & Entries \\
\midrule
Unit Smith normal form for the curve-pairing lattice & $2{,}200$ \\
Integrality of $d$, the $c_2$ pairing and the Riemann-Roch index & $403$ \\
Stable-map curve classes excluding the remaining overlattices & $32$ \\
\midrule
Total & $2{,}635$ \\
\bottomrule
\end{tabular}
\caption{Proofs of integral E1 for the extended class.}
\label{tab:extended-e1-routes}
\end{table}

Of the $2{,}635$ chosen presentations, $2{,}564$ use the
favourable matrices of ref.~\cite{AndersonEtAl2017} and
$71$ use the graph embeddings of
Subsection~\ref{sec:graph-embeddings}.
Every row of each chosen presentation satisfies
\eqref{eq:direct-e3-condition}, so
Proposition~\ref{prop:e3-koszul-criterion} gives E3
for every smooth member.

For each of these CICYs, the negative-definiteness condition on $K_{c_2}$
reduces all possible finite-order actions on $\Pic(X)$ to a finite exhaustive
set.  Every matrix in this set that moves the ambient divisor frame violates
at least one of the four necessary divisibility conditions for a free action
in \eqref{eq:e2chi}.  Hence every finite free action preserves the ambient
divisor frame and, by E1 and E3, is ambient-linear.

Combining the two routes gives
\begin{equation}
 4{,}874+2{,}635=7{,}509,
\end{equation}
or $96.0\%$ of the $7{,}820$ entries considered here.

\subsection{Free actions in the chosen presentations}
\label{sec:free-action-results}

We now summarize which of these $7{,}509$ chosen presentations have
a smooth member $X$ with a nontrivial finite free action, drawing on
earlier work and our own calculations.

We use the representations on homogeneous coordinates and defining
equations described in refs.~\cite{Braun2011,GrayWang2022}.
If an ambient cyclic action of prime order preserves $X$,
Lemma~\ref{lem:equivariant-equations} allows us to choose defining
equations that transform by constant matrices.

To test freeness, we restrict the equations to each component of the
ambient fixed locus. For multidegrees permuted by the group we choose
bases by transport. Equations in the same orbit then restrict to
proportional sections, so we keep one per orbit. For a fixed multidegree
we choose an eigenbasis. Only equations whose character matches that
of the line bundle fibre can be nonzero on the component. If the
remaining divisor classes have nonzero product there, the equations
have a common zero, giving a fixed point on $X$.

\subsubsection*{The direct class}

The search in ref.~\cite{Braun2011} covered all $4{,}874$ chosen
presentations up to row and column permutations. The $259$ graph
presentations occur under other numbers in the standard list.
After this identification, the $216$ actions listed for $55$ distinct
configurations account for $74$ direct-class entries.

For the other $4{,}800$ entries, our independent
\href{https://github.com/jtwangbimsa-dragon/CICY_ambient_free_quotient_completeness/tree/3908e2726f99baeba5e24adc1015931c8b868ba3/beta/checks/extra/direct}{check}
using Theorem~\ref{thm:descent} and the ambient fixed loci rules out
free actions of prime order on every smooth member of the chosen
presentation. By Cauchy's theorem, this excludes all nontrivial
finite free actions. Our results thus agree entry by entry with
those of ref.~\cite{Braun2011}.

\subsubsection*{The extended class}
\phantomsection
\label{prop:ten-smooth-free}

The search for cyclic actions in ref.~\cite{GrayWang2022} covered
all $2{,}635$ chosen presentations up to row and column permutations,
with the $71$ graph presentations appearing under other numbers in
the favourable list.
It identified one $C_3$ action family for each of the ten entries
in Table~\ref{tab:ten}. The data accompanying ref.~\cite{GrayWang2022}
do not record a successful smoothness test for any of these ten
families. The determinantal comparison for entry $7800$ already
appears in ref.~\cite{GrayWang2022}.

In fact, by Theorem~\ref{thm:extended-deformation}, we can exclude
nontrivial finite free actions for the other $2{,}625$ entries,
even after smooth projective deformation. In the ten remaining
cases, only $C_3$ can act freely and nontrivially. Our independent
\href{https://github.com/jtwangbimsa-dragon/CICY_ambient_free_quotient_completeness/blob/3908e2726f99baeba5e24adc1015931c8b868ba3/beta/checks/extended_prime.py}{check}
leaves $22$ candidate row permutations, four for entry $3620$ and
two for each of the other nine. For each entry, these permutations
are equivalent up to relabelling and inversion of the generator,
and the freeness tests uniquely determine the characters of the
coordinate and equation representations. With these representations
fixed, smoothness and freeness define a Zariski open subset of the
vector space of equivariant equations, giving a single irreducible
family whenever this subset is nonempty.

We now verify explicitly that each of these ten families contains
a smooth member on which $C_3$ acts freely. For each entry, we take
the free action numbered $1$ in ref.~\cite{ConstantinGrayLukas2017}
on a smooth member of the original presentation~\cite{Braun2011}.
Deleting the plane rows in the order shown in Table~\ref{tab:ten}
takes the chosen matrix to the original one up to row and column
permutations. Each deletion replaces three bilinear equations by
a trilinear equation on $(\PP^1)^3$. The detailed calculations
are available \href{https://github.com/jtwangbimsa-dragon/CICY_ambient_free_quotient_completeness/blob/3908e2726f99baeba5e24adc1015931c8b868ba3/beta/checks/ten/README.md}{here}.

\begin{table}[htbp]
\centering
\small
\begin{tabular}{@{}rrcc@{}}
\toprule
CICY & $(h^{1,1},h^{2,1})_{X/C_3}$ & Rows deleted & Degrees \\
\midrule
242  & $(6,8)$  & $1,4$ & $18,15$ \\
1215 & $(5,9)$  & $1$   & $12$    \\
1306 & $(5,9)$  & $1,4$ & $12,9$  \\
2104 & $(5,10)$ & $1,4$ & $15,12$ \\
3620 & $(5,11)$ & $1,5$ & $12,9$  \\
4415 & $(4,11)$ & $1$   & $9$     \\
5967 & $(4,13)$ & $1$   & $6$     \\
5982 & $(4,13)$ & $1$   & $6$     \\
7664 & $(3,18)$ & $1$   & $3$     \\
7800 & $(3,21)$ & $1$   & $3$     \\
\bottomrule
\end{tabular}
\caption{Quotient Hodge numbers for the ten $C_3$ families.
Row numbers start at one in the chosen matrix before any deletions.
For earlier order-three actions with matching quotient Hodge numbers
\cite{ConstantinGrayLukas2017}, see ref.~\cite{CandelasConstantin2012}
for entries $242$, $1215$, $2104$ and $4415$, and
ref.~\cite{CandelasDavies2010} for the other six.
We leave open whether the corresponding actions are equivalent.}
\label{tab:ten}
\end{table}

The last column gives the intersection of the remaining column
classes with the sum of the hyperplane classes on the external factors.
By Appendix~\ref{app:surface-projections}, its positivity ensures
that the trilinear surface is smooth. In the determinantal representation
used in the proof of Theorem~\ref{thm:extended-cicy-return}, the matrix
has rank two on this surface. Its kernel recovers the plane point,
so each deletion is reversed by an isomorphism. By uniqueness, the
transported action belongs to the corresponding family in ref.~\cite{GrayWang2022}.

Overall, exactly $74+10=84$ of the $7{,}509$ chosen presentations
have a smooth member with a nontrivial finite free action.
No smooth member of the remaining $4{,}800+2{,}625=7{,}425$
presentations admits such an action.
Our \href{https://github.com/jtwangbimsa-dragon/CICY_ambient_free_quotient_completeness/tree/3908e2726f99baeba5e24adc1015931c8b868ba3/beta/catalogues}{comparison}
shows that among these $7{,}509$ entries, ref.~\cite{Braun2011}
lists actions on precisely these $84$ and ref.~\cite{GrayWang2022}
on the ten in Table~\ref{tab:ten}.

\section{Free quotients after changing the configuration}
\label{sec:configuration-changes}

We now consider the $7{,}509$ presentations covered by the two
ambient-realization criteria. For each such $C_0$, every finite free
action on every smooth member is ambient-induced. We now ask how far
this classification extends when the configuration is changed.
If a new smooth member $Y$ is isomorphic to a member of $C_0$,
the isomorphism transports its given free action and gives an
isomorphic quotient.

However, the smooth member shared by two configurations need not be the one
carrying the given action. As the example in
Subsection~\ref{sec:deformation-extensions} shows, a single change of the
tetraquadric configuration (entry $7862$) yields a family in which a special member admits a
free involution. The pair deforms to a smooth tetraquadric with the
involution acting freely throughout, although its original quotient is
not isomorphic to any free quotient of a smooth tetraquadric.

For the $4{,}874$ direct-class entries, we consider finite chains of
configuration identities in which each consecutive pair admits a
common smooth member, which may vary from step to step.
We choose the divisor markings successively.
At each step we identify the two presentations of the common member
by an isomorphism. Between consecutive steps we transport the classes
along a path in the connected smooth coefficient locus of the
intermediate configuration. Each occurrence of a configuration is
marked separately, so no condition on the monodromy of a closed
chain is imposed. In this sense every such chain admits compatible
divisor markings. In Subsection~\ref{sec:direct-configuration-changes} we recover the starting
presentation from K3 and genus-one fibrations on the final member,
allowing a free equivariant deformation when necessary.
By a free $G$-equivariant deformation we mean a smooth projective
family over a connected base with the same group $G$ acting
freely throughout and preserving each fibre.

For the $2{,}635$ extended-class entries, we prove a stronger result
in Subsection~\ref{sec:extended-configuration-changes}. Every
nontrivial finite free action on an ordinary CICY in the same smooth
projective deformation type is equivariantly isomorphic to one on a
member of $C_0$. No identity chain is required.

\paragraph{Configuration identities.}
We enumerate candidate matrices using the intersection form and the
$c_2$ pairing, independently of the identities used to reach them.
We work with reduced matrices, eliminating pure linear equations,
point factors and diagonal $\PP^1$ factors.
For the direct class, we show in Subsection~\ref{sec:direct-reachable}
that every reachable reduced matrix can be obtained using only
ineffective splittings and contractions
\eqref{eq:standard-splitting-change}, the surface identity
\eqref{eq:surface-two-one-rule} and the graph construction
\eqref{eq:graph-return-change}. To realize all $35$ reduced matrices
for the ten extended-class entries admitting nontrivial free actions,
we use just one further identity, the degree-six del Pezzo identity
\eqref{eq:delpezzo-six-identity} for entry $7800$.

Here $A$ denotes the unchanged ambient factors, $Q$ the degrees of
the remaining equations on $A$, $\mathbf a$ a row of degrees and
$\mathbf c_i$ a column of degrees.

\begingroup
\newcommand{\configurationpair}[3]{%
  \mathmakebox[.34\linewidth][r]{#1}\quad
  \mathmakebox[2em][c]{#2}\quad
  \mathmakebox[.34\linewidth][l]{#3}}

\begin{equation*}
\tag{$\alpha$}
\label{eq:standard-splitting-change}
\configurationpair
  {\left[\begin{array}{c|cc}
    A&\sum_{i=0}^{s}\mathbf c_i&Q
  \end{array}\right]}
  {\longleftrightarrow}
  {\left[\begin{array}{c|cccc}
    \PP^s&1&\cdots&1&\mathbf0\\
    A&\mathbf c_0&\cdots&\mathbf c_s&Q
  \end{array}\right].}
\end{equation*}

\begin{equation*}
\tag{$\beta$}
\label{eq:surface-two-one-rule}
\configurationpair
  {\left[\begin{array}{c|cc}
    \PP^1&2&\mathbf0\\
    \PP^2&1&\mathbf a\\
    A&\mathbf0&Q
  \end{array}\right]}
  {\longleftrightarrow}
  {\left[\begin{array}{c|c}
    \PP^1&\mathbf a\\
    \PP^1&\mathbf a\\
    A&Q
  \end{array}\right].}
\end{equation*}

\begin{equation*}
\tag{$\gamma$}
\label{eq:graph-return-change}
\configurationpair
  {\left[\begin{array}{c|ccc}
    \PP^1&1&1&\mathbf0\\
    \PP^{n+1}&1&1&\mathbf a\\
    A&\mathbf0&\mathbf0&Q
  \end{array}\right]}
  {\longleftarrow}
  {\left[\begin{array}{c|cc}
    \PP^1&2&\mathbf0\\
    \PP^n&1&\mathbf a\\
    A&\mathbf0&Q
  \end{array}\right].}
\end{equation*}

\begin{equation*}
\tag{$\delta$}
\label{eq:delpezzo-six-identity}
\configurationpair
  {\left[\begin{array}{c|ccc}
    \PP^2&1&1&\mathbf a\\
    \PP^2&1&1&\mathbf a\\
    A&\mathbf0&\mathbf0&Q
  \end{array}\right]}
  {\longleftrightarrow}
  {\left[\begin{array}{c|cc}
    \PP^1&1&\mathbf a\\
    \PP^1&1&\mathbf a\\
    \PP^1&1&\mathbf a\\
    A&\mathbf0&Q
  \end{array}\right].}
\end{equation*}
\endgroup

The identities \eqref{eq:standard-splitting-change},
\eqref{eq:surface-two-one-rule} and \eqref{eq:delpezzo-six-identity}
go back to ref.~\cite{CandelasEtAl1988}
(see also refs.~\cite{AndersonEtAl2017,GrayHauptLukas2013}).
In \eqref{eq:graph-return-change}, the graph construction of
Subsection~\ref{sec:graph-embeddings} (see also ref.~\cite{Ottem2015})
gives every smooth member on the right an isomorphic presentation on
the left. For reachability we can use this change in either direction,
since the two configurations share a smooth member.
\subsection{The 4,874 presentations satisfying E1--E3}
\label{sec:direct-configuration-changes}

For all $4{,}874$ entries we recover the starting presentation up to
free equivariant deformation along any finite chain of configuration
identities with compatible divisor markings. For exactly $4{,}613$
entries, an isomorphism suffices for every smooth final member.
We first treat changes involving curve
bases, then add surface bases. Subsection~\ref{sec:direct-further-coverage}
shows why these two cases suffice to recover the row classes even for
identities outside the list above.
\subsubsection{Splittings, contractions and curve identities}
\label{sec:configuration-sequences}

In \eqref{eq:standard-splitting-change}, a splitting replaces one
equation column by $n+1$ columns and adds a $\PP^n$ row with degree
one in those columns.  A contraction deletes such a row and merges
the $n+1$ columns by adding their degrees. We call the operation ineffective when the general incidence projection
is an isomorphism onto a smooth determinantal member.
Under the hypotheses below, these operations change only the ambient presentations of the $\PP^1$ bases of K3 fibrations. The row maps within each such group factor through the same $\PP^1$, and the internal equations cut out this base curve. By parametrizing these curves and substituting into the remaining equations, we show inductively that the original configuration is recovered, including all its column degrees.

\begin{theorem}[Mixed sequences of ineffective splittings and contractions]
\label{thm:mixed-split-contraction}
Let $C_0$ be a configuration whose smooth members satisfy
E1 and E2, and suppose $c_2\cdot J_i>0$ for every ambient class.
Consider any finite sequence
\[
 C_0\longrightarrow C_1\longrightarrow\cdots\longrightarrow C_N
\]
of standard ineffective splittings and contractions.  Assume every
$C_r$ has a smooth, connected Calabi-Yau member.
For every smooth member $X$ of $C_N$, there are a smooth
member $X_0$ of $C_0$ and an isomorphism $X\simeq X_0$.
\end{theorem}

\begin{proof}[Proof of Theorem~\ref{thm:mixed-split-contraction}]
In $C_0$ and after each step, we eliminate pure linear equations
by restricting to the hyperplanes they define and omitting any point
factors. Reinserting the linear equations gives the same threefold
in its original ambient space.
If $m$ of the $n+1$ columns of a splitting have degree zero on all
old factors, their linear equations are independent by smoothness
and restrict the added $\PP^n$ to $\PP^{n-m}$. In either direction
we use $n-m$ in place of $n$ below. For $m=n$ the reduced
configuration is unchanged.

We prove the following claim by induction on $r$. For every smooth
member $Y$ of $C_r$, there is a presentation of $Y$ in $C_0$,
with row classes $J_i$, such that the rows and equations defining
$Y$ in $C_r$ satisfy (i)--(iii) below.
\begin{enumerate}[label=(\roman*),leftmargin=*,itemsep=0.3em]
\item The original factors with numerical dimension $\nu(J_i)\geq2$ are still present,
with the same row classes $J_i$.
\item The remaining factors form one nonempty group for each original
class $J_s$ with $\nu(J_s)=1$.  Every row in this group has class
$kJ_s$ for a positive integer $k$.
\item In each group, the equations involving only its factors cut
out a smooth $\PP^1$.  Parametrizing these curves and substituting
into the remaining equations gives exactly the rows and column
degrees of $C_0$.  The $\PP^1$ replacing the group for $J_s$ has
class $J_s$.
\end{enumerate}
We call the equations supported in one such group internal.

\emph{The starting configuration.}
E1 makes the original classes $J_i$ primitive and independent.
If $\nu(J_i)=1$, Lemma~\ref{lem:curve-compression} writes
$J_i=kF$, where $F$ is a K3 fibre class and
$c_2\cdot F=24$, $h^0(F)=2$.  Primitivity gives $k=1$.
The $n_i+1$ coordinate sections are independent by
Appendix~\ref{app:e3-uniform-proof}, so
$n_i+1\leq h^0(J_i)=2$ and this factor is $\PP^1$.
Thus each group in $C_0$ is already a single $\PP^1$, and the
construction leaves $C_0$ unchanged.

\emph{A common smooth member.}
Suppose the three properties hold for every smooth member of $C_r$,
and consider the step $C_r\longrightarrow C_{r+1}$.
Since the operation is ineffective, there is a smooth member $M$
with both presentations, identified by the incidence projection.
Apply the induction hypothesis to its $C_r$ presentation.  It gives
a $C_0$ presentation of $M$ with the indicated row classes.
The assumptions E1 and E2 on $C_0$ therefore give
\[
 \operatorname{Pic}(M)=\bigoplus_i\ZZ J_i,
 \qquad
 \operatorname{Nef}(M)=\sum_i\RR_{\geq0}J_i.
\]
We first compare the rows of the two presentations on this member.

\emph{A splitting.}
Let $H$ be the class of the added projective factor.
It is nef, so the displayed Picard group and nef cone give
\[
 H=\sum_i a_iJ_i,\qquad a_i\in\ZZ_{\geq0}.
\]
By the induction hypothesis, each $J_i$ is a rational multiple of
an old row class.  Substituting these representatives gives a
relation among the rows of the split presentation, with coefficient
one on $H$.  Lemma~\ref{lem:row-relation-support} then gives
$\nu(H)=1$.  It also says that the terms in the proportionality
group containing $H$ sum to zero.  This group must contain an old
row, since $H$ alone cannot sum to zero.  Hence $H$ is proportional
to one original class $J_s$ with $\nu(J_s)=1$.
Its integral expansion above gives $H=kJ_s$ with $k>0$ an integer.
The new factor therefore joins the group for $J_s$, and all old
factors remain.

\emph{A contraction.}
The contracted presentation embeds $M$ in the product of the
remaining factors.  Their row classes therefore have an ample
sum $A$.  By the induction hypothesis, each remaining row lies
in one original direction.  If the contraction deleted the last
row in the direction $J_i$, the coefficient of $J_i$ in $A$ would
be zero.  The displayed nef cone would then put $A$ on its boundary,
contradicting ampleness.  Thus every original direction still has
a row representing it.  In particular, a factor with
$\nu(J_i)\geq2$ cannot be deleted, since it is the only row in
its direction.

\emph{An arbitrary smooth member of $C_{r+1}$.}
Now let $Y$ be any such member.  The coefficients giving smooth
complete intersections form a nonempty open subset of the
irreducible coefficient space of $C_{r+1}$.  Over this connected
locus, the universal complete intersection is a smooth proper
family.  The ambient line bundles and the relative tangent bundle
are defined on the whole family.  Parallel transport from $M$ to
$Y$ therefore preserves the relations among the integral row classes,
intersection products and $c_2$ pairings.  Since $H^1(\cO)=H^2(\cO)=0$
on each member, the exponential
sequence identifies the Picard group with $H^2(-,\ZZ)$.
We continue to write $J_i$ for the transported line bundle classes.

Let $K_a$ denote the current ambient row classes.  Their bundles
are globally generated on every member, hence nef, and their sum
$w=\sum_aK_a$ is ample.  Their numerical dimensions are therefore
determined by the unchanged intersection numbers
$K_a^kw^{3-k}$, $1\leq k\leq3$.  In particular,
$\nu(K_a)=1$ exactly when $K_a^2w=0$ and $K_aw^2>0$.
Together with the transported class relations, this gives the same
maximal proportionality groups on $Y$, with the same numerical
dimensions and positive $c_2$ pairings.  Thus the row description
established on $M$ also holds on $Y$.

We now apply Lemma~\ref{lem:curve-compression} directly to each
group of numerical dimension one on $Y$.  It proves that the entire
zero locus of the internal equations on this member is a smooth
$\PP^1$.  Parametrizing these curves and substituting into the
remaining equations gives a CICY presentation isomorphic to $Y$.
The passage through the family supplies the numerical hypotheses
of the lemma; the parametrizations construct the isomorphism on
$Y$.  We now identify the resulting classes and degrees with those
of $C_0$.

\emph{Recovering the original classes.}
The class $F$ of the $\PP^1$ replacing the group for $J_s$ is
a positive multiple of $J_s$.  The starting case gave
$c_2\cdot J_s=24$, and this pairing is preserved by transport.
Lemma~\ref{lem:curve-compression} gives $c_2\cdot F=24$ as well.
Consequently $F=J_s$.  The factors of numerical dimension at least
two are already the original ones, so all row classes now agree
with those of $C_0$.

\emph{Recovering the column degrees.}
By induction, the substitutions for $C_r$ give the column degrees
of $C_0$.  We compare these degrees across the single operation.
Focus on the group containing the added or deleted factor, and
call a column internal here when it involves only this group.
If its row classes are $k_iJ_s$ and an external column has entries
$q_{i\alpha}$, substitution gives the new $\PP^1$ degree
\[
 e_\alpha=\sum_i k_iq_{i\alpha},
\]
as in \eqref{eq:curve-block-degrees}. The added or deleted row
has degree zero in every untouched column, so all those columns
have the same degrees after substitution.

For a splitting that adds $\PP^n$, the ambient dimension of this
group increases by $n$.  Its internal zero locus is a curve on
both sides, so Lemma~\ref{lem:curve-compression} makes the number
of internal equations increase by $n$ too.
If the split column is internal, all $n+1$ replacement columns
are internal and disappear under parametrization.
If it is external, exactly $n$ replacement columns are internal,
leaving one external column.  Since the internal columns have
zero degrees outside the group, this one external column has all
the old outside degrees.  After parametrization, the $\PP^1$
row has total degree two on both sides.  All its other entries
already agree, so the remaining entry also equals its old value.

For a contraction deleting $\PP^n$, the ambient dimension and the
number of internal equations both decrease by $n$.
If the merged column is internal, all $n+1$ columns being merged
are internal and disappear under parametrization.
If it is external, exactly $n$ of the merged columns are internal
and one is external.  The merged column has the same outside
degrees as that external column.  Again the other entries of the
parametrized $\PP^1$ row agree, and its total degree two fixes the
remaining entry.

The substitutions therefore recover $C_0$, including every column
degree.  All three properties hold for every smooth member of
$C_{r+1}$, completing the induction.
\end{proof}

Each of the following three identities replaces an embedded smooth rational
curve by $\PP^1$ via a parametrization. For a plane conic the external
degree row $\mathbf a$ becomes $2\mathbf a$. For a curve of bidegree
$(1,1)$ in $\PP^1\times\PP^1$, the two external rows
$\mathbf a,\mathbf b$ become $\mathbf a+\mathbf b$.
For a curve of bidegree $(2,1)$ in the same product, the external
rows $\mathbf 0,\mathbf a$ become $2\mathbf a$.
We call the second change the diagonal identity.

\begin{corollary*}[Curve identities]
The conclusion of Theorem~\ref{thm:mixed-split-contraction} continues
to hold when the sequence also includes the conic, diagonal
and bidegree-$(2,1)$ curve identities in either direction.
For the diagonal identity, the external degrees $\mathbf a,\mathbf b$
of the two $\PP^1$ rows must agree.
\end{corollary*}

\begin{proof}
For each identity, the affected row maps on a common smooth member
factor through the same map to $\PP^1$. In the $\PP^1$ coordinates the
external degrees are $2\mathbf a$ on both sides, using $\mathbf a=\mathbf b$
for the diagonal. The numerical relations among the row classes persist
under deformation, so Lemma~\ref{lem:curve-compression} gives the curve
replacement on every smooth member. The preceding induction therefore
recovers $C_0$.
\end{proof}

The theorem and corollary apply to all $4{,}874$ chosen direct-class
presentations.  Carry a given finite free action across the
constructed isomorphism to a member of $C_0$.  Since $C_0$ satisfies
E1--E3, the transported action is ambient-induced and gives an
isomorphic quotient. The geometric idea behind these results is simple.
The hypotheses of the starting configuration matrices severely restrict the possible changes
of the ambient divisor classes: redundant rows can only
arise from different presentations of the $\PP^1$ bases
of K3 fibrations. Replacing these presentations
inductively recovers the starting configuration.

\subsubsection{Adding surface identities}
\label{sec:deformation-extensions}
\label{sec:mixed-equivariant-return}

For the curve identities considered in the preceding subsection,
we showed that every smooth member of the final configuration
is isomorphic to a member of the starting configuration.
For surface identities, this need no longer be the case.
Even a single surface identity can produce a free quotient
that cannot be realized in the starting presentation up to
isomorphism. We illustrate this phenomenon with the following
example.

Apply \eqref{eq:surface-two-one-rule} from right to left to the
first two factors of the tetraquadric (entry $7862$). In
$\PP^1_t\times\PP^2_z\times\PP^1_x\times\PP^1_y$ consider
\[
  Y_\lambda=V(Q_\lambda,F),\qquad
  Q_\lambda=t_0^2z_0+t_1^2z_1+\lambda t_0t_1z_2,\qquad
  F=\sum_{i,j,k}a_{ijk}z_i^2x_j^2y_k^2.
\]
The first equation defines a ruled surface over $\PP^1_t$.
The kernel of the corresponding map
$\cO^{\oplus3}\to\cO(2)$ is $\cO(-1)^{\oplus2}$ for
$\lambda\ne0$, giving $\PP^1\times\PP^1$ with $z$-class
$\cO(1,1)$, and $\cO\oplus\cO(-2)$ at zero, giving
$\mathbb F_2$.

Changing the signs of $t_1,z_2,x_1,y_1$ preserves both equations.
The monomials of $F$ have no common zero. Thus a general $Y_0$
is smooth by Bertini and avoids the sixteen fixed points.
For small nonzero $\lambda$ the action remains free on the
smooth tetraquadric $Y_\lambda$.

Write $f,h$ for the $t,z$ classes. The nearby ruling class
$h-f$ has degree $-1$ on a line in $Y_0$ obtained by fixing
$z=[0:0:1]$ and $(x,y)$ with $F=0$. Hence
$\operatorname{Nef}(Y_0)$ is strictly smaller than its general
nef cone by \eqref{eq:general-nef-orthant} below and
ref.~\cite{Wilson1997}. The two cones agree on every smooth
tetraquadric by E2. An isomorphism of the quotients would
lift to an isomorphism of their simply connected covers,
which is impossible.

This example shows that recovering the starting presentation
may require a deformation. We will show that such a deformation
can be performed while preserving the given free action,
even when several $\mathbb F_2$ bases occur simultaneously. To do this, we first introduce the notion of general nef cone.

Fix a smooth member $X_0$ of $C_0$ with Picard rank $\rho$. By E1 and E2, its row classes $J_1,\ldots,J_\rho$ form an integral Picard basis and generate its nef cone:
\[
 \Nef(X_0)=\sum_{i=1}^{\rho}\RR_{\geq0}J_i=:\mathcal C.
\]
On any smooth projective deformation $Y$ of $X_0$, we use the same notation for the classes obtained by parallel transport.

For the $4{,}874$ direct-class configurations, the vertical-line count $\mathsf B_i$ is nonzero for every $i$ (Subsection~\ref{sec:e2-4874}). By the formula in~\cite{KimKreschPantev2003}, the ambient integral for $\mathsf B_i$ in Appendix~\ref{sec:stable-map-appendix} equals the sum of the genus-zero Gromov-Witten invariants of $X_0$ over curve classes of ambient degree $e_i$. We may therefore choose a class $\beta_i$ with nonzero invariant and
\[
 J_j\cdot\beta_i=\delta_{ij}.
\]
By deformation invariance, this invariant remains nonzero on $Y$, so the transported class $\beta_i$ is effective. Hence every nef divisor $D=\sum_j a_jJ_j$ on $Y$ satisfies
\[
 a_i=D\cdot\beta_i\geq0,
\]
and consequently $\Nef(Y)\subseteq\mathcal C$.

We next identify the general nef cone. Let $\Nef_{\rm gen}(X)$ denote the nef cone of a very general member of the full local deformation space of $X$. Since $H^2(X,\cO_X)=0$, ample line bundles extend locally and remain ample nearby. Taking closures gives
\[
 \Nef(X)\subseteq\Nef_{\rm gen}(X).
\]
Applying this to $X_0$ and using the upper bound established above, we obtain
\[
 \mathcal C=\Nef(X_0)
 \subseteq\Nef_{\rm gen}(X_0)
 \subseteq\mathcal C.
\]
Thus
\begin{equation}
 \Nef_{\rm gen}(X_0)=\mathcal C
 =\sum_{i=1}^{\rho}\RR_{\geq0}J_i.
 \label{eq:general-nef-orthant}
\end{equation}

Every row class in a CICY presentation of $Y$ is nef, so it lies in
$\Nef_{\rm gen}(Y)$ even when $\Nef(Y)$ shrinks under deformation.
We now show that parallel transport identifies the general nef cones
of $X_0$ and $Y$ and that every automorphism of $Y$ preserves this
common cone.

Along a smooth projective deformation path, Ehresmann's theorem
identifies the underlying differentiable manifolds. A partition of
unity on the path combines local families of fibrewise K\"ahler forms
into a family of symplectic forms. By ref.~\cite{Wilson1997}, parallel transport therefore identifies
the general K\"ahler cones. Since $H^{2,0}=0$, taking closures
identifies the general nef cones. In the direct class, \eqref{eq:general-nef-orthant} gives
\[
 \Nef_{\rm gen}(Y)=\Nef_{\rm gen}(X_0)=\mathcal C.
\]

In particular, every nonzero nef class on $Y$ is a nonnegative combination of the original $J_i$. Since $c_2\cdot J_i>0$ for every $i$, we have $c_2(Y)\cdot D>0$ for every nonzero nef class $D$. These conclusions apply, in particular, to the pullbacks of ample divisors from a surface base.

For either class, every automorphism $g$ of $Y$ preserves
$\Nef_{\rm gen}(Y)$. Indeed, contraction with a holomorphic volume
form gives $H^0(Y,T_Y)\simeq H^0(Y,\Omega_Y^2)=0$, so the
Kuranishi family $\mathcal Y\to (B,0)$ is universal
\cite{BGL2022}.
Reidentifying the central fibre by $g$ induces a map of the base
germ. By universality, the map induced by $g^{-1}$ is its inverse.
Thus $g$ extends to an isomorphism of family germs over a biholomorphism $\phi$ of
$(B,0)$. Choose $s$ such that both $s$ and $\phi(s)$ are very
general. This is possible since the exceptional set and its inverse
image under $\phi$ are each contained in a countable union of
proper closed analytic subsets~\cite{Kawamata1997}. In a local marking, the pullback induced by
$\mathcal Y_s\simeq\mathcal Y_{\phi(s)}$ agrees with $g^*$ by
naturality of parallel transport. Both fibres have the same marked
nef cone $\Nef_{\rm gen}(Y)$, proving the claim.

We return to the direct class to bound the Picard rank of
smooth projective surfaces that occur as images of $Y$.

\begin{theorem}[A bound on surface projections]
\label{thm:surface-rank-bound}
Let $X_0$ be a smooth CICY threefold whose ambient classes form
an integral basis of its torsion-free Picard group.  Suppose
\eqref{eq:general-nef-orthant} holds and $c_2\cdot J_i>0$ for all $i$.
If $Y$ is a smooth projective deformation of $X_0$ and admits a surjective
morphism to a smooth projective surface $S$, then
\begin{equation}
 \rho(S)\leq3.
 \label{eq:surface-rank-bound}
\end{equation}
The endpoint $Y$ need not itself have a CICY presentation.
\end{theorem}

To see the bound, pull back an ample divisor from \(S\) to \(Y\) and transport its class to \(X_0\). By \eqref{eq:general-nef-orthant}, it is a nonnegative integral combination of the ambient classes, giving a projection \(X_0\to S_0\) onto a smooth weak del Pezzo surface. In fact, \(S_0\) must be del Pezzo: otherwise, a \((-2)\)-curve would produce an elliptic ruled divisor in \(X_0\), contradicting the equality of its nef cone with the general nef cone. The nef cone of \(S_0\) is generated by independent ambient classes, so the del Pezzo classification gives \(\rho(S_0)\leq3\). Finally, divisor classes pulled back from \(S\) lie in the same ambient span, yielding

\[
\rho(S)\leq\rho(S_0)\leq3.
\]
Appendix~\ref{app:surface-rank-proof} gives the full proof.

For the $4{,}874$ direct-class entries, put $w=\sum_iJ_i$ and
$D_I=\sum_{i\in I}J_i$. Our
\href{https://github.com/jtwangbimsa-dragon/CICY_ambient_free_quotient_completeness/tree/3908e2726f99baeba5e24adc1015931c8b868ba3/data/surface_rank}{enumeration}
gives $50{,}219$ supports $I$ with $D_I^3=0$ and $D_I^2w>0$.
This matches the number of genus-one fibrations reported in~\cite{AndersonEtAl2017}.
We further verify that $Z(I)=\{j:D_I^2J_j=0\}$ has at most three
elements for every such $I$. Let $D=f^*A$ for a surjection $f:Y\to S$ and an ample class $A$ on $S$.
By \eqref{eq:general-nef-orthant}, $D$ has nonnegative coefficients in the
original basis. Since all $J_iJ_jJ_k$ are nonnegative, the vanishing
of $D^3$ and of each $D^2J_j$ depends only on the support $I$ of $D$.
As $D^3=0$ and $D^2\ne0$, this support occurs in the enumeration.
For any nef $Q$ on $S$, the coefficients of $f^*Q$ are nonnegative,
so $D^2f^*Q=0$ forces $f^*Q$ to be supported on $Z(I)$.
Since nef classes span $N^1(S)_\RR$ and pullback is injective,
$\rho(S)\leq |Z(I)|\leq3$.

The surface identity \eqref{eq:surface-two-one-rule} satisfies this
condition and can be combined with the splittings, contractions and
curve identities of Subsection~\ref{sec:configuration-sequences}.
For general coefficients, the surface on the left is $\PP^1\times\PP^1$.
For special coefficients it can instead be the Hirzebruch surface
$\mathbb F_2$.  A smooth threefold built from this surface need not
be isomorphic to a member of $C_0$.  The next theorem shows that it
can still deform to one while preserving its given free action.
Here the diagonal identity may have $\mathbf a\ne\mathbf b$.

Call an ambient row class $K$ big if $K^3>0$, equivalently if its
projection has three-dimensional image. We first give a recovery
argument assuming that the big row classes are unchanged.
Subsection~\ref{sec:direct-further-coverage} verifies this hypothesis
for all $4{,}874$ direct-class entries.

\begin{theorem}[Recovery from curve and surface bases]
\label{thm:mixed-equivariant-return}
Let $C_0$ satisfy E1, E3, \eqref{eq:general-nef-orthant} and
$c_2\cdot J_i>0$ for every row. Consider a finite chain
$C_0,\ldots,C_N$ of CICY configurations. Assume that adjacent
configurations have a common smooth member on which the transported
classes $J_i$ agree, and that every configuration has the same set
of big row classes as $C_0$ under this identification.

For every smooth member $Y$ of the final configuration and every finite
free action $G\curvearrowright Y$, there is a smooth projective free
$G$-equivariant deformation to a member of $C_0$.
If $\Nef(Y)$ already equals the transported general nef cone, then
$Y$ itself is isomorphic to a member of $C_0$, and the given action
is transported by this isomorphism.
\end{theorem}

\begin{proof}
We normalize each configuration by recovering the row classes from
its curve and surface bases. We then show that adjacent configurations
give the same matrix, even when successive identities use different
smooth members.

\paragraph{Existence of a normalized presentation.}

Let $Y$ be any smooth member of an intermediate configuration $C$.
We identify the Picard groups of $X_0$ and $Y$ by parallel transport
along the smooth projective deformations. By E1 the transported classes
$J_1,\ldots,J_\rho$ form an integral basis of $\Pic(Y)$.
As shown after \eqref{eq:general-nef-orthant}, $\Nef(Y)\subseteq\mathcal C$.
Each current row class $H_r$ is the pullback of a hyperplane class,
so it is nef. Thus $H_r=\sum_i u_{ri}J_i$ with
$u_{ri}\in\ZZ_{\geq0}$.

After eliminating pure linear equations, we apply the following steps to this presentation of $Y$.
\begin{itemize}
\item We replace each maximal group
of proportional curve rows by a single row for their common base $\PP^1$.
The class of the new row is $p^*\cO_{\PP^1}(1)$, the fibre class of
the map $p:Y\to\PP^1$ (Lemmas~\ref{lem:row-relation-support}
and~\ref{lem:curve-compression}).
The remaining rows are independent.
\item For each row, we complete its space of sections by
Proposition~\ref{prop:e3-finite-completion} and Appendix~\ref{app:e3-uniform-proof} if needed.
\item Next, for every row $Q$ of numerical dimension two,
we identify its maximal surface block by the condition
$Q^2H=0$ on the current rows $H$
(Proposition~\ref{prop:surface-base-from-rows}).
Proposition~\ref{prop:surface-presentations} gives all possible
formats of these blocks.
For each smooth quadric block with a mixed hyperplane row, we use
the two $\PP^1$ rows given by its rulings.
For an $\mathbb F_2$ block, we keep its incidence presentation
(Appendix~\ref{app:mixed-surface-formats}).
\end{itemize}
After surface replacements, we do not require a return to the curve
or section-completion steps.
Indeed, the class $F$ of either new $\PP^1$ row cannot be proportional
to an old row $H$ outside the block. Otherwise $Q^2F=0$ would imply $Q^2H=0$,
so $H$ would already belong to the block.
The surface classification excludes redundancies within
the replaced block, so Lemma~\ref{lem:row-relation-support} rules out any new row relation.
Since the surface projection has connected fibres, the two coordinates
of each new $\PP^1$ row give all sections of its line bundle.
Thus row independence and completeness are preserved.

After each such quadric replacement we identify the maximal blocks again,
rather than keeping track of the old blocks.
Each replacement removes one row of numerical
dimension two and introduces only $\PP^1$ rows.
The process therefore terminates after finitely many steps. When the process terminates, we can identify all remaining rows in the original Picard basis.

Let $\mathcal R$ be the set of divisor classes of the rows in the resulting presentation of $Y$.
\begin{itemize}
\item By hypothesis the big rows have the original classes $J_i$ with
$J_i^3>0$. The operations above preserve these classes. In particular,
completing the sections of a row leaves its line bundle unchanged.
\item For a recovered $\PP^1$ row with fibre class $F$, the Hodge index theorem applied
to $F^2=0$ and the nonnegative expansion of $F$ on $X_0$ gives $F=kJ_i$ for one original curve row,
and $c_2\cdot F=c_2\cdot J_i=24$ gives $k=1$.
\item For the surface rows, the weight formula
\eqref{eq:mixed-integral-weights} of Lemma~\ref{lem:integral-surface-classes} identifies
the generators of anticanonical degree two or three with original generators.
A quadric hyperplane $u$ on the base $S$ of $p:Y\to S$ has anticanonical degree four and positive square,
so $p^*u=F_a+F_b$, where $F_a=J_a$ and $F_b=J_b$ are the fibre classes of two distinct original $\PP^1$ rows.
On a smooth quadric the two rulings give rows with classes $F_a$ and $F_b$.
For an $\mathbb F_2$ base, $F_a=p^*f$ for the ruling class $f$ and $F_b$ is not nef on $Y$, so we use the rows with classes
$F_a$ and $F_a+F_b$ as in \eqref{eq:mixed-F2-classes}. By Lemma~\ref{lem:disjoint-weak-bases},
distinct maximal $\mathbb F_2$ bases give disjoint ordered pairs $(a,b)$ of original row indices.
Let $\mathcal W$ denote the set of these pairs. From the
original Picard basis $J_1,\ldots,J_\rho$, where
$\rho=\operatorname{rk}\Pic(X_0)=\operatorname{rk}\Pic(Y)$, we form the candidate set of row classes
\begin{equation}
 \mathcal K(\mathcal W)=
 \{J_a,J_a+J_b:(a,b)\in\mathcal W\}
 \cup
 \{J_i:i\notin
 \bigcup_{(a,b)\in\mathcal W}\{a,b\}\}.
 \label{eq:mixed-weak-frame}
\end{equation}
Each of the disjoint changes $(J_a,J_b)\mapsto(J_a,J_a+J_b)$ has
determinant one, so $\mathcal K(\mathcal W)$ is an integral basis.
Every recovered row belongs to this basis.
\end{itemize}

It remains to check that no class in $\mathcal K(\mathcal W)$ is missing.
The sum of the recovered rows is ample, being the restriction of
$\cO(1,\ldots,1)$ from the new ambient product. It therefore lies in the
interior of $\mathcal C$, so its coefficient at every $J_i$ is positive.
For each $(a,b)\in\mathcal W$ the incidence presentation already
contains both $J_a$ and $J_a+J_b$. Outside these pairs, the only
element of $\mathcal K(\mathcal W)$ involving $J_i$ is $J_i$ itself.
Hence $\mathcal R=\mathcal K(\mathcal W)$. The recovered rows form
an integral Picard basis and use their complete spaces of sections.

\paragraph{Uniqueness on a fixed smooth member.}

The nef cone of $Y$ determines the recovered basis.
Fix $(a,b)\in\mathcal W$ and a ruling $\ell$ as in Lemma~\ref{lem:disjoint-weak-bases}.
By $\mathcal R=\mathcal K(\mathcal W)$, each $J_i$ with $i\notin\{a,b\}$ is either an
outside row or the difference of two outside rows.
The corresponding outside projections are constant on $\ell$. Hence
\[
 J_i\cdot\ell=\delta_{ia}-\delta_{ib},\qquad
 \Bigl(\sum_i t_iJ_i\Bigr)\cdot\ell=t_a-t_b.
\]
Thus every nef class satisfies $t_a\geq t_b$ for each $(a,b)\in\mathcal W$.
Conversely, inside the general nef cone $\mathcal C=\sum_i\RR_{\geq0}J_i$ of
\eqref{eq:general-nef-orthant}, these inequalities
allow us to write
\[
 t_aF_a+t_bF_b
 =(t_a-t_b)F_a+t_b(F_a+F_b)
\]
as a nonnegative combination of the recovered nef rows.
Consequently,
\begin{equation}
 \Nef(Y)=\mathcal C\cap
 \bigcap_{(a,b)\in\mathcal W}\{t_a\geq t_b\}
 =\operatorname{Cone}\mathcal R.
 \label{eq:mixed-actual-nef}
\end{equation}

Since $\mathcal R$ is an integral basis, its elements are
precisely the primitive generators of the extremal rays
of $\Nef(Y)$.
They are therefore intrinsic to $Y$.
Each mixed row $J_a+J_b$ also determines its ordered pair, since only $J_a$ of its two summands is nef on $Y$.

Any two normalized presentations of the same $Y$ must
have these same row line bundles.
Since both use complete sections, they also give the same
ambient embedding up to coordinate changes.
The normal bundle then determines the column multidegrees
uniquely by Lemma~\ref{lem:complete-row-columns}.

Thus the normalized configuration matrix on a fixed $Y$
is unique, up to row and column permutations.

\paragraph{Independence of the member and the sequence of identities.}

The preceding uniqueness holds on a fixed smooth member. Successive
identities may use different common members. Appendix~\ref{app:mixed-fixed-output}
shows that, after recording the degree substitutions \eqref{eq:mixed-degree-substitution}
for any remaining $\mathbb F_2$ blocks, the final degree matrix depends
only on the configuration $C$. Denote it by $N(C)$.

On a common smooth member of $C_r$ and $C_{r+1}$, uniqueness identifies
the normalized rows and columns up to permutation, as well as the remaining
$\mathbb F_2$ blocks. Applying the same substitutions on both sides gives
\[
 N(C_r)=N(C_{r+1}).
\]
A different common member for the next pair gives the same $N(C_{r+1})$,
so we can iterate \eqref{eq:mixed-normal-matrix} along the chain.

At $X_0$ the original $J_i$ are nef and generate $\mathcal C$, so
$\Nef(X_0)=\mathcal C$. Its primitive ray generators give the original rows,
with no $\mathbb F_2$ blocks by \eqref{eq:mixed-actual-nef}.
E3 and Lemma~\ref{lem:complete-row-columns} then give the original columns. Thus
\[
 N(C_N)=\cdots=N(C_0)=C_0.
\]

\paragraph{Preserving the given free action.}

Let $Y$ be a smooth member of the final configuration, and let a finite
group $G$ act freely on $Y$. The replacements made so far are isomorphisms,
so they carry the given action to the normalized presentation.
If any $\mathbb F_2$ bases remain, Appendix~\ref{app:mixed-equivariant-smoothing}
constructs a deformation of $Y$ in which all these bases become $\mathbb F_0$
simultaneously and the given $G$-action extends over the family.
Since $N(C_N)=C_0$, this gives a smooth projective deformation from $Y$
to a member of $C_0$, with $G$ acting freely throughout.
If no $\mathbb F_2$ blocks remain, the recovery is entirely by isomorphisms.
By \eqref{eq:mixed-actual-nef}, this applies when $\Nef(Y)=\mathcal C$.
This proves the theorem.
\end{proof}

The key geometric observation is that the hypotheses on the
starting configuration strongly constrain the possible bases
of K3 and genus-one fibrations throughout the deformation family.
This allows us to recover the starting configuration matrix
directly from the geometry of the final member, without having
to reverse the individual identities in the chain.

\subsubsection{Big row classes and reachable configurations}
\label{sec:direct-further-coverage}
\label{sec:direct-reachable}

To apply Theorem~\ref{thm:mixed-equivariant-return} to an arbitrary
identity chain, it remains to show that the big row classes cannot
change. We first enumerate the matrices compatible with the intersection
numbers and Chern classes of the starting threefold. This proves
invariance of the big rows before we decide which matrices are reachable.

\begin{theorem}
\label{thm:common-member-return}
For each of the $4{,}874$ direct-class entries, the big row classes
are invariant under changes of CICY presentation throughout the
smooth projective deformation type.

Let $C_0$ be the chosen presentation of any such entry.
We determine all reduced configuration matrices reachable
from $C_0$ by finite chains of configuration identities
with compatible divisor markings. Every reachable reduced
matrix can be obtained using only
\eqref{eq:standard-splitting-change},
\eqref{eq:surface-two-one-rule} and
\eqref{eq:graph-return-change}.
Up to row and column permutations, we obtain $20{,}001$
pairs of a starting entry and a reachable reduced matrix,
involving $14{,}387$ distinct matrices.

Every smooth member of a reachable configuration, together
with any given finite free action, deforms freely and
equivariantly to a member of $C_0$.

For exactly $4{,}613$ entries, namely those for which $C_0$
has no two identical $\PP^1$ rows, every smooth member of
every reachable configuration is isomorphic to a member
of $C_0$. For $239$ of the remaining $261$ entries, no
reachable configuration admits a smooth member with a
nontrivial finite free action. Thus only $22$ entries may
require an equivariant deformation for nontrivial free
quotients.
\end{theorem}

\begin{proof}
We first enumerate all possible reduced configuration matrices.
For each direct-class entry, we then use the intersection form
and the $c_2$ pairing to restrict the possible presentations in
its smooth projective deformation type. We show that every
remaining candidate has the same big row classes as the
starting presentation. We then determine which candidates are reachable by constructing
explicit chains of configuration identities and using the
uniqueness of the normalized matrix to exclude the remaining
pairs. Theorem~\ref{thm:mixed-equivariant-return} then gives
the free equivariant deformation to the starting presentation.
Finally, we determine precisely when an isomorphism suffices
for every smooth member by examining the $\PP^1$ rows of
the starting configuration.

\paragraph{Reduced matrices.}
Let $Y$ be a smooth CICY threefold. After eliminating pure linear
equations and point factors, every row map is nonconstant by
Proposition~\ref{prop:e3-uniform}. An equation of bidegree $(1,1)$
supported on two $\PP^1$ factors must therefore have rank two,
since a rank-one equation would force one of the two projections
to be constant. Its zero locus is the graph of an isomorphism
between the two factors. Substitution removes the equation and
replaces the two rows by their sum. We repeat this operation
until no such diagonal remains. These reductions preserve the
threefold up to isomorphism and leave the big row classes unchanged.

We represent a reduced matrix by a bipartite graph with one
vertex for each row and column and $q_{i\alpha}$ edges joining
row $i$ to column $\alpha$. The graph is connected, since
otherwise $Y$ would be a product. Every vertex has valency at
least two. The Calabi-Yau condition and the dimension of $Y$
give
\begin{equation}
 \sum_v(\deg v-2)
 =\sum_i(n_i-1)+\sum_\alpha(|q_\alpha|-2)=6,
 \qquad |q_\alpha|=\sum_iq_{i\alpha}.
 \label{eq:mixed-global-budget}
\end{equation}

Suppressing all vertices of valency two leaves at most six
vertices, with loops and parallel edges allowed. Each edge
of the resulting graph represents an alternating path in the
original graph. Three consecutive internal vertices of types
row, column, row would give a diagonal $\PP^1$ equation.
The possible path lengths are therefore $2$ or $4$ between
two rows, $1$ or $3$ between a row and a column, and $2$
between two columns.

We enumerate the possible valencies using the partitions of
six in \eqref{eq:mixed-global-budget}. For each choice of
vertex types, we construct all connected graphs with these
valencies and expand their edges using the allowed path lengths.
This gives $95{,}443$ reduced matrices up to row and column
permutations, before imposing the existence of a smooth member.
An independent count using Burnside's lemma gives the same result.

\paragraph{Numerical candidates.}
For each of the $4{,}874$ direct-class entries, we consider only
the reduced matrices with the same Euler characteristic as
the starting presentation. This leaves $68{,}405$ distinct
matrices and $13{,}358{,}105$ pairs of a starting entry and
a candidate matrix.

Let $J_i$ be the row classes of the starting presentation
$C_0$ and $K_a$ those of a candidate presentation.
If the latter presents a smooth projective deformation of
a member of $C_0$, then E1 and
\eqref{eq:general-nef-orthant} give
\[
 K_a=\sum_i u_{ai}J_i,\qquad
 u_{ai}\in\ZZ_{\geq0}.
\]
Every $J_i$ must occur in at least one such expression,
since $\sum_a K_a$ is ample and hence lies in the interior
of $\mathcal C$.

Computing the $c_2$ pairings by adjunction gives
\[
 c_2\cdot J_i\geq24,\qquad c_2\cdot K_a\leq64
\]
for all candidate pairs. Hence each $K_a$ contains at most
two summands and must be of the form
\[
 K_a=J_i\qquad\text{or}\qquad K_a=J_i+J_j,
\]
where $i=j$ is allowed.
We enumerate these assignments, requiring every $J_i$ to
occur and matching all $c_2$ pairings and triple intersection
numbers. Exactly $23{,}608$ pairs satisfy these conditions.

\paragraph{Invariance of the big row classes.}
Let
\[
 I=\{i:J_i^3>0\},\qquad A=\{a:K_a^3>0\}.
\]
For all $23{,}608$ remaining pairs, direct computation from
the two configuration matrices gives
\begin{equation}
 |A|=|I|,\qquad
 \sum_{a\in A}c_2\cdot K_a
 =\sum_{i\in I}c_2\cdot J_i.
 \label{eq:direct-big-pairing}
\end{equation}
Both equalities are independent of the choice of assignment.

Since all triple intersections of the $J_i$ are nonnegative,
any row containing a big $J_i$ is itself big. Thus every
$J_i$ with $i\in I$ occurs in at least one $K_a$ with
$a\in A$. By \eqref{eq:direct-big-pairing}, these occurrences
already account for the entire $c_2$ pairing of the big
rows. Since $c_2\cdot J_i>0$ for every $i$, no additional
summands or repetitions are possible.

Finally, $|A|=|I|$ implies that each big row consists of
exactly one original big class. Hence the two presentations
have precisely the same big row classes.
\paragraph{Reachable configurations.}
We now determine which of the $23{,}608$ candidate pairs are
reachable. The $4{,}874$ starting entries give $4{,}615$ distinct
matrices up to row and column permutations. For each of these
matrices, we construct a tree of reachable configurations using
only \eqref{eq:standard-splitting-change},
\eqref{eq:surface-two-one-rule} and
\eqref{eq:graph-return-change}. The accompanying data contain
$8{,}942$, $275$ and $555$ edges of these three types,
respectively.

To establish reachability, it suffices to show that the two
configurations at each edge have a common smooth member.
For every matrix in the trees, we verify that the product of
the defining divisor classes in the ambient Chow ring is
nonzero. General equations therefore give a nonempty smooth
threefold by Bertini.

For each edge of type \eqref{eq:standard-splitting-change}, the two configurations have the
same Euler characteristic. The splitting is therefore ineffective
by refs.~\cite{AndersonEtAl2017} and~\cite{Wang2018}.
For \eqref{eq:surface-two-one-rule}, a general $(2,1)$
surface is $\PP^1\times\PP^1$ with plane class $\cO(1,1)$.
For \eqref{eq:graph-return-change}, a common smooth member
follows from the graph construction of
Subsection~\ref{sec:graph-embeddings}.
Thus every edge connects two configurations with a
common smooth member.

The trees realize $20{,}001$ pairs of a starting entry and
a reduced matrix, involving $14{,}387$ distinct matrices.
For each of the remaining $3{,}607$ candidate pairs,
the target matrix $C$ already belongs to a tree rooted at
a different starting matrix $C_0'$.

Since the big row classes are unchanged, the normalization
of Subsection~\ref{sec:deformation-extensions} applies along
every such chain. By \eqref{eq:mixed-normal-matrix}, the
path from $C_0'$ gives $N(C)=C_0'$, whereas a path from
$C_0$ would give $N(C)=C_0$. This contradicts the uniqueness
of the normalized matrix. The trees therefore exhaust all
reachable reduced configurations.

\paragraph{Recovery of the starting presentation.}
For every reachable configuration, the big row classes
coincide with those of $C_0$. The remaining rows can
therefore be recovered from the curve and surface bases
of the fibrations studied in the preceding subsection.
By Theorem~\ref{thm:mixed-equivariant-return}, every smooth
member of a reachable configuration, together with any
given finite free action, deforms freely and equivariantly
to a member of $C_0$.

By the corollary in Appendix~\ref{app:mixed-fixed-output},
every smooth member of every reachable configuration admits
the starting presentation if and only if $C_0$ has no two
identical $\PP^1$ rows. Exactly $4{,}613$ of the $4{,}874$
direct-class entries satisfy this condition.

For $239$ of the remaining $261$ entries,
Subsection~\ref{sec:free-action-results} excludes nontrivial
finite free actions in the starting presentation.
By equivariant recovery, the same exclusion holds for
every reachable configuration. Thus only $22$ entries
may require an equivariant deformation for nontrivial
free quotients.
\end{proof}

\paragraph{Beyond configuration identities.}
Theorem~\ref{thm:common-member-return} establishes completeness
along arbitrary finite chains of configuration identities.
We now consider free actions throughout the smooth projective
deformation type, without assuming an identity chain or even
the existence of a CICY presentation. The invariance of the
general nef cone allows us to extend the divisibility tests
of Theorem~\ref{thm:descent} to this setting.

\begin{proposition}
\label{prop:direct-deformation-exclusion}
For $4{,}501$ of the $4{,}874$ direct-class entries, no
smooth projective deformation of a member of the chosen
presentation admits a nontrivial finite free action.
\end{proposition}

\begin{proof}
Let $Y$ be a smooth projective deformation of a smooth member $X_0$
of the chosen presentation. By the argument following \eqref{eq:general-nef-orthant},
every automorphism of $Y$ preserves $\mathcal C$. Its action on
the Picard lattice therefore permutes the primitive ray generators
$J_i$.

By Cauchy's theorem, any nontrivial finite free action
contains a free element of prime order $p$. Its induced
permutation $\sigma$ preserves the triple intersection
form and the $c_2$ pairing and satisfies $\sigma^p=1$,
allowing $\sigma=1$.

For each prime $p\mid\chi_{\rm top}(X_0)/2$ and each
such permutation, let
\[
 D_B=\sum_{i\in B}J_i
\]
for every orbit $B$ of $\sigma$. These classes are invariant
under the cyclic action. By Theorem~\ref{thm:descent},
$p$ must divide
\[
 \chi(D_B),\qquad
 \chi(D_B+D_{B'})\quad(B\ne B'),\qquad
 c_2\cdot D_B,\qquad
 D_BD_{B'}D_{B''},
\]
where repetitions are allowed in the triple products.

We enumerate the permutations preserving the intersection
form and the $c_2$ pairing by matching the rows successively
and checking all pairings and triple products among the
rows already matched. Of the $12{,}591$ candidate pairs
$(p,\sigma)$, only $980$ satisfy all the divisibility
conditions, involving $373$ entries. This excludes
nontrivial finite free actions throughout the smooth
projective deformation type for the remaining
$4{,}874-373=4{,}501$ entries.
\end{proof}

\subsection{The 2,635 extended-class entries under deformation}
\label{sec:extended-configuration-changes}

For each of the $2{,}635$ extended-class entries, the chosen
presentation realizes, up to isomorphism, every nontrivial free
quotient arising from any ordinary CICY presentation in the same
smooth projective deformation type. No chain of configuration
identities is required. We first consider an arbitrary smooth projective deformation $Y$,
which need not admit a CICY presentation. For each automorphism
of $Y$, the transported ambient classes and their pullbacks are
nef on a common very general deformation, even if they are not nef
on $Y$ itself. We can therefore use the finite sets of candidate
Picard actions computed for the chosen presentations. The divisibility
conditions for free actions on $Y$ then exclude nontrivial finite
free actions for $2{,}625$ entries and restrict the group to $C_3$
for the remaining ten.

\begin{theorem}[Free actions throughout the deformation type]
\label{thm:extended-deformation}
Let $C_0$ be one of the $2{,}635$ extended-class presentations
and $X_0$ a smooth member. If a nontrivial finite group $G$ acts freely
on a smooth projective deformation $Y$ of $X_0$, then
$C_0$ occurs in Table~\ref{tab:ten}, $G\simeq C_3$, and $Y/G$ has
the indicated Hodge numbers.
\end{theorem}

\begin{proof}
Transport the integral Picard basis $J_1,\ldots,J_\rho$ from $X_0$
to $Y$, preserving the cubic form and the $c_2$ pairing. Each $J_i$
is nef on $X_0$, hence belongs to
$\Nef_{\rm gen}(X_0)$. The comparison following \eqref{eq:general-nef-orthant} identifies
this cone with $\Nef_{\rm gen}(Y)$, which is $G$-stable. Thus
\[
 J_i,\ g^*J_i\in\Nef_{\rm gen}(Y)
 \qquad (1\leq i\leq\rho,\ g\in G).
\]
All these classes are therefore nef on a common very general deformation.
Their mixed triple products satisfy \eqref{eq:qw-nonnegative}
and \eqref{eq:nef-necessary}, placing the matrix $M$ of $g^*$
in $\mathcal C(C_0)$. Since $\ord(M)\mid\ord(g)$ and indices are
unchanged, Theorem~\ref{thm:descent} on $Y$ gives \eqref{eq:e2chi}.
Hence E2$^\chi$ forces $G$ to permute the $J_i$.

Since $w=\sum_iJ_i$ is fixed, the blocks $B$ defined by equal
pairs $(c_2\cdot J_i,J_i\cdot w^2)$ are $G$-stable.
Applying descent to the invariant classes $D_B=\sum_{i\in B}J_i$
and their pairwise sums gives
\[
 \ord(g)\mid\gcd\bigl(\{\chi(D_B)\}_B\cup
              \{\chi(D_B+D_{B'})\}_{B\ne B'}\bigr).
\]
On the \href{https://github.com/jtwangbimsa-dragon/CICY_ambient_free_quotient_completeness/blob/3908e2726f99baeba5e24adc1015931c8b868ba3/data/chosen_configurations/02_extended_class_2635.csv}{chosen matrices},
this gcd is $3$ for the ten entries in Table~\ref{tab:ten}
and $1$ elsewhere.

Thus every nonidentity element has order three and fixes all rows
in blocks of size at most two. For each other row $i$, Riemann-Roch
gives $\chi(J_i+J_j)\in\{5,8\}$ for some such fixed row $j$.
Since $3\nmid\chi(J_i+J_j)$, descent gives
$\operatorname{Stab}_G(J_i)=\operatorname{Stab}_G(J_i+J_j)=1$.
Thus $G$ acts freely on every larger block.
Each of the ten entries has one of size three or six,
so $|G|\mid6$ and Cauchy's theorem gives $G\simeq C_3$.

With $f$ fixed rows, the orbit count and the degree-three cover give
\[
 h^{1,1}(Y/G)=\dim H^2(Y,\QQ)^G=f+\frac{\rho-f}{3},\qquad
 h^{2,1}(Y/G)=h^{1,1}(Y/G)-\frac{\chi_{\rm top}(X_0)}6,
\]
as in Table~\ref{tab:ten}.
\end{proof}
Together with the $4{,}501$ exclusions in
Subsection~\ref{sec:direct-further-coverage}, this rules out nontrivial
finite free actions throughout the smooth projective deformation type
for $4{,}501+2{,}625=7{,}126$ entries. For the ten exceptional
extended-class entries, we now recover the chosen presentation
whenever the threefold admits an ordinary CICY presentation
and carries a nontrivial finite free action.

\begin{theorem}[Free quotients in all CICY presentations]
\label{thm:extended-cicy-return}
Let $X_0$, $Y$ and the nontrivial finite group $G$ acting freely on $Y$
be as in Theorem~\ref{thm:extended-deformation}. Suppose $Y$ admits
an ordinary CICY presentation as in \eqref{eq:cicy-dimension-cy}.
Then $Y$ is $G$-equivariantly isomorphic to a member of the chosen
presentation $C_0$. Thus $C_0$ realizes $Y/G$ up to isomorphism.
\end{theorem}

\begin{proof}
Reduce the presentation of $Y$ as in Subsection~\ref{sec:direct-reachable}.
Of the $95{,}443$ reduced matrices, $12{,}799$ match the Euler
characteristic of an entry in
Table~\ref{tab:ten}. On all ten starting lattices $c_2$ takes values in
$6\ZZ$. Requiring $6\mid t_a$ for every target row pairing $t_a$ with
$c_2$ leaves $9{,}645$ matrices.

For each matching pair, seek integral row classes $v_a$ in the transported
basis $J_i$, allowing repetitions. With $d_{abc}$ the target triple
products, $w=\sum_i J_i$ and $A=\sum_a v_a$, require
\[
\begin{gathered}
 c_2\cdot v_a=t_a,\qquad v_av_bv_c=d_{abc},\qquad
 v_aJ_iJ_j,\ v_av_bJ_i\geq0,\\
 v_a^2A=0\quad\Longrightarrow\quad v_a^2J_i=0\quad\text{for all }i.
\end{gathered}
\]
The inequalities hold on a common very general deformation as in
Theorem~\ref{thm:extended-deformation}. The last test follows since
$v_a$ is nef and $A\pm\epsilon J_i$ is ample on $Y$ for small $\epsilon$.
Each starting lattice satisfies \eqref{eq:qw-negative-kernel}, so
\eqref{eq:completed-square-ellipsoid} bounds the integral solutions of
$c_2\cdot v=t_a$, $v^2w\geq0$, using any integral solution of the
linear equation as origin.

These tests leave $35$ matrices. Applying the indicated identities to
the \href{https://github.com/jtwangbimsa-dragon/CICY_ambient_free_quotient_completeness/blob/3908e2726f99baeba5e24adc1015931c8b868ba3/beta/checks/ten/ten.csv}{ten chosen matrices}
gives exactly this list after reduction, counting the starting matrices.
\begin{center}
\begin{tabular}{@{}llr@{}}
\toprule
Entries & Identities & Matrices per entry\\
\midrule
$242,1306,2104$ & \eqref{eq:standard-splitting-change} on rows $1,4$ & 3\\
$3620$ & \eqref{eq:standard-splitting-change} on rows $1,5$ & 3\\
$1215,4415,5967,5982,7664$ & \eqref{eq:standard-splitting-change} on row $1$ & 2\\
$7800$ & \eqref{eq:standard-splitting-change}, \eqref{eq:surface-two-one-rule},
\eqref{eq:graph-return-change}, \eqref{eq:delpezzo-six-identity} & 13\\
\bottomrule
\end{tabular}
\end{center}

\emph{First nine entries.}
All $22$ matrices are obtained from the chosen presentations
by contracting subsets of the indicated plane rows.
It therefore suffices to reverse each contraction on an
arbitrary smooth member. Write the contracted equation as
$p=t_0f(a,b)+t_1g(a,b)$.
The two $(1,1)$ forms have a common zero, which we may
place at $([0:1],[0:1])$. Hence
\[
p=\det\begin{pmatrix}
A(t)&B(t)&C(t)\\
-a_1&a_0&0\\
-b_1&0&b_0
\end{pmatrix}
\]
for suitable linear forms $A,B,C$.
Smoothness forces rank two everywhere on the threefold,
so the kernel recovers the deleted plane coordinate
regularly. Iterating gives the required isomorphism.

\emph{Entry $7800$.}
In each of the $13$ matrices, set aside the plane cubic and let $S$
be cut out by the other equations. Every plane cubic has a zero, so
$Y\to S$ is onto. Thus $S$ is connected and, by the Jacobian
criterion, smooth.
Let $h$ denote the plane class. Then $Y\in|-K_S+3h|$ on $S\times\PP^2$.
The class $-K_S$ is globally generated, and ambient intersection gives
$K_S^2=6$. Thus $S$ is a weak del Pezzo surface of degree six.
Since $S$ is the minimal resolution of its anticanonical model,
the classification identifies it as the blow-up of $\PP^2$ at three
possibly infinitely near points~\cite{Dolgachev2012,Kuznetsov2021}.

Write $H,E_i$ for the line and total exceptional classes.
In the chosen basis (first plane, three lines, cubic plane),
write $v=(u,b_1,b_2,b_3,z)\in\ZZ^5$. Since $c_2=(36,24,24,24,36)$,
$c_2\cdot v=24$ gives $u+z=2k$ and $\sum_i b_i=1-3k$ for some
$k\in\ZZ$. The triple products give
\[
 v^2w=3(k-1)^2-3\sum_i b_i^2-18z^2+16z
 \leq 2-6k^2-18z^2+16z .
\]
For integral $z$, the last two terms have nonpositive sum.
Thus $v^2w\geq0$ forces $k=0$. Since $\sum_i b_i=1$, the equality
above and $\sum_i b_i^2\geq1$ then force $z=0$ and $\sum_i b_i^2=1$. The only solutions
are the three $\PP^1$ row classes of $C_0$.
For the pullbacks $F_i$ of $H-E_i$,
adjunction gives $F_i^2=0$, $c_2(Y)\cdot F_i=24$ and $F_iF_jh=3$
for $i\ne j$. Thus the $F_i$ are distinct and exhaust these solutions.
By the proof of Theorem~\ref{thm:extended-deformation}, $G\simeq C_3$
cycles them. An infinitely near centre would make some $F_j-F_i$
nonzero and effective, yet its three translates sum to zero,
contradicting positivity against the square of an ample class.

The three pencils through the distinct centres realize $S$ as a graph
closure in $\PP^2\times(\PP^1)^3$, even if the centres are collinear.
The three incidence equations
have degrees $(1,e_i)$. Put $D=(0,1,1,1)$, so $D|_S=\sum_i F_i=-K_S$.
In the Koszul resolution of $\mathcal I_S(D)$ the terms of plane
degree $-1$ and $-2$ are acyclic, and the last term
$\cO(-3,0,0,0)$ has cohomology only in degree two.
Hence $H^1(\mathcal I_S(D))=0$. The cubic coefficients therefore lift to sections of
$\cO(D)$, giving multidegree $(0,1,1,1,3)$ and recovering $C_0$.
In both cases conjugation transports the given action.
\end{proof}

By Theorems~\ref{thm:common-member-return} and~\ref{thm:extended-cicy-return},
the chosen presentations cover nontrivial free quotients up to
isomorphism along these chains for at least
$4{,}613+239+2{,}635=7{,}487$ entries.


\section{Conclusion}
\label{sec:conclusion}

For $7{,}509$ of the $7{,}820$ CICY-list entries considered in this paper,
a single presentation per entry suffices to capture all nontrivial
free quotients arising along arbitrary finite chains of configuration
identities. We prove this up to free equivariant deformation for all
$7{,}509$ entries and up to isomorphism for at least $7{,}487$ of them.

We first show that every finite free action on every smooth member
of the chosen presentation extends to the ambient product.
Building on refs.~\cite{Yanez2022,ChandraEtAl2024}, we give two
computable criteria that force the group to permute the restricted
ambient hyperplane classes. Since the ambient coordinates form
bases of the corresponding spaces of sections, this gives the
required extension. To compare presentations, we use the deformation
invariance of the general K\"ahler cone~\cite{Wilson1997} and the invariance of the
general nef cone under automorphisms. This cone constrains both the
divisor classes that can occur as rows of a new configuration and
the possible group actions on the Picard lattice.

For the $4{,}874$ direct-class entries, the big ambient divisor
classes remain unchanged along every identity chain. We recover
the remaining rows from K3 fibrations over curves and genus-one
fibrations over surfaces. The two sides of each identity give
the same normalized matrix, so the reconstruction works along
an arbitrary chain even when successive identities use different
common smooth members. When necessary, we deform all $\mathbb{F}_2$
bases simultaneously to $\mathbb{P}^1\times\mathbb{P}^1$ while
preserving the given free action on the threefold. Combining this reconstruction with a finite enumeration, we
determine all reachable reduced matrices for each direct-class
entry and give explicit chains realizing them. We obtain $20{,}001$
pairs of a starting entry and a reachable matrix, involving
$14{,}387$ distinct matrices. An $\mathbb{F}_2$ base can arise only
if the starting matrix has two identical $\mathbb{P}^1$ rows.
Among the $74$ direct-class entries admitting nontrivial free
actions, only $22$ satisfy this condition and may therefore
require an equivariant deformation.

For the $2{,}635$ extended-class entries, no identity chain is
required. The general nef cone and the divisibility conditions
exclude nontrivial finite free actions throughout the smooth
projective deformation type for $2{,}625$ entries. The corresponding
argument for the direct class gives a further $4{,}501$ exclusions,
bringing the total to $7{,}126$. For the remaining ten extended-class entries, only $C_3$ can act
freely and nontrivially. We enumerate all $35$ reduced matrices in
these ten cases and recover the chosen presentation up to equivariant
isomorphism for every ordinary CICY threefold in these deformation
types carrying a free $C_3$-action.

Thus, for these $7{,}509$ entries, the classification of free
quotients up to the equivalences described above reduces to the
study of ambient actions in the chosen presentations. This
suggests a strategy for the remaining $311$ entries and for other
families of Calabi-Yau threefolds with several presentations.
More broadly, our results show how the intrinsic geometry of
a Calabi-Yau threefold can determine when a single ambient
presentation suffices to capture all its free quotients.

\section*{Data and code availability}

The chosen matrices for the $7{,}509$ entries are listed by CICY number
in two tables, covering the \href{https://github.com/jtwangbimsa-dragon/CICY_ambient_free_quotient_completeness/blob/3908e2726f99baeba5e24adc1015931c8b868ba3/data/chosen_configurations/01_direct_class_4874.csv}{$4{,}874$}
direct-class entries and the \href{https://github.com/jtwangbimsa-dragon/CICY_ambient_free_quotient_completeness/blob/3908e2726f99baeba5e24adc1015931c8b868ba3/data/chosen_configurations/02_extended_class_2635.csv}{$2{,}635$}
extended-class entries. The repository also provides the
\href{https://github.com/jtwangbimsa-dragon/CICY_ambient_free_quotient_completeness/blob/3908e2726f99baeba5e24adc1015931c8b868ba3/data/cicy_criteria_input_7820.jsonl}{input data} for all $7{,}820$
entries, the \href{https://github.com/jtwangbimsa-dragon/CICY_ambient_free_quotient_completeness/tree/3908e2726f99baeba5e24adc1015931c8b868ba3/code}{code} for checking the completeness criteria
and a \href{https://github.com/jtwangbimsa-dragon/CICY_ambient_free_quotient_completeness/blob/3908e2726f99baeba5e24adc1015931c8b868ba3/beta/README.md}{guide} to reproducing the results.

For the direct class, we provide the enumeration
\href{https://github.com/jtwangbimsa-dragon/CICY_ambient_free_quotient_completeness/tree/3908e2726f99baeba5e24adc1015931c8b868ba3/beta/checks/direct}{programs} and a
\href{https://github.com/jtwangbimsa-dragon/CICY_ambient_free_quotient_completeness/blob/3908e2726f99baeba5e24adc1015931c8b868ba3/beta/checks/direct/reachable.csv}{table} of all reachable reduced
matrices, with one path to each from the chosen matrix.
For the extended class, we provide the
\href{https://github.com/jtwangbimsa-dragon/CICY_ambient_free_quotient_completeness/blob/3908e2726f99baeba5e24adc1015931c8b868ba3/beta/checks/indices.csv}{indices} for each entry, the
\href{https://github.com/jtwangbimsa-dragon/CICY_ambient_free_quotient_completeness/blob/3908e2726f99baeba5e24adc1015931c8b868ba3/beta/checks/check.py}{code} to compute them and the
\href{https://github.com/jtwangbimsa-dragon/CICY_ambient_free_quotient_completeness/tree/3908e2726f99baeba5e24adc1015931c8b868ba3/beta/checks/ten}{checks} for the ten exceptional entries.

\acknowledgments\quad

The author gratefully acknowledges the support of the Beijing
Institute of Mathematical Sciences and Applications (BIMSA).
Generative AI tools were used to assist with manuscript preparation,
mathematical reasoning, proof development, and code implementation.
The author takes full responsibility for all mathematical
results and computations.

\appendix
\addtocontents{toc}{\protect\setcounter{tocdepth}{1}}
\hypersetup{bookmarksdepth=section}

\section{Stable maps and the uniform existence of curve classes}
\label{sec:stable-map-appendix}

Let $A=\prod_r\mathbb P^{n_r}$ with hyperplane classes $H_r$, and let
$X_s=Z(s)$ for a section $s$ of $E=\bigoplus_{a=1}^{K}\mathcal O_A(q_a)$
with multidegrees $q_a$. For nonzero effective $\beta$, the proper stack
$\mathcal M_\beta=\overline{\mathcal M}_{0,0}(A,\beta)$ parametrizes
genus-zero stable maps up to isomorphism \cite{Kontsevich1995,FultonPandharipande1997}.
Such a map $f:C\to A$ has finite automorphism group, its domain is a
connected nodal tree of projective lines, and $H_r\cdot f_*[C]=\beta_r$.
For $\beta=e_i$, this is the vertical-line parameter space of
Subsection~\ref{sec:e2-4874}.

Let $\pi:\mathcal U_\beta\to\mathcal M_\beta$ and
$\operatorname{ev}:\mathcal U_\beta\to A$ be the universal curve and
evaluation map. Each summand of $f^*E$ has nonnegative degree on every
component of $C$, so $H^1(C,f^*E)=0$. Hence
\begin{equation}
 F_\beta=\pi_*\operatorname{ev}^*E,
 \qquad (F_\beta)_{[f]}=H^0(C,f^*E),
 \label{eq:appendix-Fbeta}
\end{equation}
is a vector bundle \cite{FultonPandharipande1997}. Its section
$\sigma_s([f])=f^*s$ vanishes exactly when $f(C)\subset X_s$.

For this product of projective spaces,
$\dim\mathcal M_\beta=\dim A-3+c_1(TA)\cdot\beta$, and its virtual and ordinary
fundamental classes agree. Since $\dim A-K=3$ and $\sum_a q_{ra}=n_r+1$,
this dimension equals the rank of $F_\beta$. The top Chern number
$n_\beta$ of this bundle depends only on the configuration and $\beta$.
\begin{align}
 \dim\mathcal M_\beta
 &=K+\sum_r(n_r+1)\beta_r
 =\sum_a(q_a\cdot\beta+1)=\operatorname{rk}F_\beta,\label{eq:appendix-dimension}\\
 n_\beta&=\int_{[\mathcal M_\beta]^{\rm vir}}c_{\rm top}(F_\beta).
 \label{eq:appendix-nbeta}
\end{align}

\begin{lemma}[Stable maps and the integral Picard lattice]
\label{lem:stable-map-picard}
Let $\beta\neq0$ be an effective multidegree.  If $n_\beta\neq0$, then
every zero locus $X_s$ contains an effective integral one-cycle of ambient
multidegree $\beta$.  Consequently, on any smooth member $X_s$, a rational
class $v=\sum_r v_rJ_r$, where $J_r=H_r|_{X_s}$, cannot be an integral
divisor class if
\[
 v\cdot\beta=\sum_r v_r\beta_r\notin\ZZ.
\]
\end{lemma}

\begin{proof}
If $X_s$ contained no such map, $\sigma_s$ would be nowhere zero and
would give a trivial line subbundle of $F_\beta$.  Its quotient has rank
$\operatorname{rk}F_\beta-1$, so $c_{\rm top}(F_\beta)=0$, contradicting
$n_\beta\ne0$.  Thus some $f:C\to X_s$ exists.  Its pushforward
$f_*[C]$ is an effective one-cycle with integer multiplicities and degree
$\beta$, possibly reducible.  Every integral divisor on a smooth $X_s$
pairs integrally with this cycle, proving the last assertion.
\end{proof}

The E1 calculation uses $\beta=e_i+e_j$ or $e_i+e_j+e_k$ with distinct
indices. For these degrees the diagonal torus $T$ of $A$ acts on
$\mathcal M_\beta$ with isolated fixed maps, each with trivial automorphism
group. Write $\mathcal G_\beta$ for their labelled trees, with vertices at
coordinate fixed points and one degree-one edge in each active factor.
By equivariant localization \cite{AtiyahBott1984,BerlineVergne1982,Kontsevich1995,GraberPandharipande1999},
\begin{equation}
 n_\beta=\sum_{\Gamma\in\mathcal G_\beta}
 \frac{e_T(F_\beta|_\Gamma)}{e_T(T_\Gamma\mathcal M_\beta)}.
 \label{eq:fixed-graph-sum}
\end{equation}
Here $e_T$ is the product of the torus weights on the indicated space.
The \href{https://github.com/jtwangbimsa-dragon/CICY_ambient_free_quotient_completeness/blob/3908e2726f99baeba5e24adc1015931c8b868ba3/code/FINITE_PICARD_ACTION/e1_generators/stable_map_euler.py}{accompanying stable-map program}
evaluates the sum in exact rational arithmetic.

\section{The uniformity of E3 and equivariant defining equations}
\label{app:graphs-and-sections}
\label{app:e3-uniform-proof}

We prove Proposition~\ref{prop:e3-uniform} and the section count used in
Proposition~\ref{prop:e3-finite-completion}.  Throughout, the configuration
is linearly reduced.  Its row sums are $n_j+1$, and each column has total
degree at least two.

\paragraph{No coordinate section vanishes identically.}
A possible contribution to $H^0(\mathcal I_X(e_i))$ is
\[
 H^{p-1}\!\left(\cA,\cO_{\cA}
       \left(e_i-\sum_{\alpha\in I}q_\alpha\right)\right),
 \qquad |I|=p\geq1.
\]
For the chosen columns $I$, write $s_j=\sum_{\alpha\in I}q_{j\alpha}$
for their total degree in row $j$.  The row sums give
$0\leq s_j\leq n_j+1$.  On the individual projective factors, the
line bundles in this calculation are
\[
 \cO_{\PP^{n_j}}(-s_j)\quad(j\ne i),
 \qquad \cO_{\PP^{n_i}}(1-s_i).
\]
For $\cO_{\PP^n}(k)$, the only possibly nonzero cohomology groups are
$H^0$ when $k\geq0$ and $H^n$ when $k\leq-n-1$.
Thus, for $j\ne i$, we need either $s_j=0$, giving $H^0$, or
$s_j=n_j+1$, giving $H^{n_j}$.

In row $i$, nonzero $H^0$ requires
$s_i=0$ or $1$.  Nonzero $H^{n_i}$ would require
$1-s_i\leq-n_i-1$, or $s_i\geq n_i+2$, which exceeds the row sum.

Let $R=\{j\ne i:s_j=n_j+1\}$.  The cohomology degrees add across
the factors, so a nonzero group above requires
$\sum_{j\in R}n_j=p-1$.  The total degree of the selected columns would
then be at most
\[
 \sum_{j\in R}(n_j+1)+1\leq2p-1,
\]
whereas it is at least $2p$.  Thus all these groups vanish.  Every row
map is consequently nonconstant.

\paragraph{Which subsets can give extra sections?}
For a possible extra contribution to $H^0(X,L_i)$, replace $p-1$ by
$p$ in the preceding calculation.  The total selected degree in row $i$
is zero or one, and $\sum_{j\in R}n_j=p$.
If that degree is zero, the selected rows and columns form a separate
zero-dimensional factor of the complete intersection.  Nonemptiness,
smoothness and connectedness force this factor to be one point, making
its row maps constant, a contradiction.  The remaining possibility is
exactly \eqref{eq:e3-exact-subset-test}.  If it never occurs, only the
ambient term contributes and restriction is an isomorphism.

\paragraph{A subset gives an actual quadratic presentation.}
Suppose \eqref{eq:e3-exact-subset-test} holds.  Exactly one selected column,
say $\alpha_0$, has degree one on row $i$.  Let $T$ be the complement
of $R$.  In the two corresponding ambient products define the entire
zero loci
\[
 C=V(F_\alpha:\alpha\in I\setminus\{\alpha_0\})\subset\cA_R,
 \qquad
 Z=V(F_\alpha:\alpha\notin I)\subset\cA_T.
\]
The remaining equation cuts out $X$ in $C\times Z$ and has line bundle $L_C\boxtimes H$,
where $H=\cO_{\cA_T}(e_i)|_Z$.

We must check these entire zero loci, not only their general points.
Choose an irreducible reduced component $Z_0$ containing the projection
of $X$.  The line bundle $H|_{Z_0}$ is nontrivial: otherwise all its
coordinate sections would be constant in a trivialization and the
$i$th row map on $X$ would be constant.  For any $c\in C$, the remaining
equation on $\{c\}\times Z_0$ therefore has a zero.  Indeed a nowhere-zero
section would trivialize $H|_{Z_0}$.  Hence $X\to C$ is surjective.
At a point above $c$, the gradients of the equations defining $C$ are
an independent subset of the defining gradients of $X$.  They use only
$\cA_R$ directions.  Thus $C$ is smooth of dimension one at every point,
and it is connected.  Pullback of holomorphic one-forms gives
$h^1(C,\cO_C)=0$, so $C\simeq\PP^1$.
Adjunction and the saturated row sums give $L_C=\cO_{\PP^1}(2)$.

Over every point of $Z$, a quadratic on $\PP^1$ has a zero, including
when it vanishes identically.  Therefore $X\to Z$ is also surjective.
The same Jacobian argument shows that the entire $Z$ is smooth,
connected and three-dimensional.  Adjunction gives $K_Z=-H$.
Consequently
\[
 X=V(q)\subset\PP^1\times Z,
 \qquad q\in H^0(\PP^1,\cO(2))\otimes H^0(Z,H).
\]
Push the hypersurface sequence to $Z$.  It gives
\[
 0\longrightarrow\cO_Z\longrightarrow f_*\cO_X
 \longrightarrow\cO_Z(-H)\longrightarrow0,
 \qquad R^1f_*\cO_X=0.
\]
The middle term is a locally free algebra of rank two.  Its trace,
divided by two, splits the unit inclusion.  Thus
$f_*\cO_X=\cO_Z\oplus\cO_Z(-H)$, even if some fibres of $f$ are
entire projective lines.  The projection formula gives
$h^0(X,L_i)=h^0(Z,H)+1$.  The old $n_i+1$ coordinate sections are
independent on $Z$, since they are independent on $X$.
This proves the strict inequality in every smooth member and completes
Proposition~\ref{prop:e3-uniform}.

\paragraph{The exact deficit after replacing curve blocks.}
Use Lemma~\ref{lem:curve-compression} to replace each maximal group
of proportional numerical-dimension-one rows by its $\PP^1$ base.
For the fibre class $F$ the connected K3 fibration has
$h^0(X,F)=2$.  A subset satisfying
\eqref{eq:e3-exact-subset-test} gives the curve $C$ just constructed;
all its rows lie on one such ray.  After the replacements, $R$ must
therefore consist of a single $\PP^1$ row $s$.  Hence $|I|=1$ and its
column is $2e_s+e_i$.

The associated group is one-dimensional and has indices $(-1,1)$ in
\eqref{eq:direct-e3-spectral-sequence}.  Every possible incoming
differential starts in total degree $-1$; all these groups vanish by
the first degree estimate above.  The outgoing differential on the
first page lands in $H^1(\cA,\cO(e_i))=0$, and later outgoing
differentials lie outside the Koszul complex.  The ambient term has
no incoming differential for the same reason.  Each indicated column
thus contributes exactly one section, proving
\eqref{eq:e3-exact-deficit}.
Its target cannot be a numerical-dimension-one row, since that row
already has exactly two sections.  The graph replacements consequently
leave all source $\PP^1$ factors unchanged.  Each removes one column
$2e_s+e_i$ and inserts two columns $e_s+e_i$, so it creates no new
deficit of this form.  After $\sum_i r_i$ steps every row satisfies E3.

We now turn from the coordinate sections in E3 to the choice of
equivariant defining equations needed for the fixed-point tests in
Subsection~\ref{sec:free-action-results}.

\begin{lemma}[Equivariant defining equations]
\label{lem:equivariant-equations}
Let a cyclic group $C_p$ of prime order act on $\cA$ preserving a
smooth connected complete intersection $X$ satisfying E1.
For a suitable lift $\gamma$ of the coordinate action, $X$ admits
defining equations $\mathbf F$ of the original multidegrees satisfying
$\mathbf F(\gamma(g)x)=\rho(g)\mathbf F(x)$ for all $g\in C_p$,
where $\rho$ is a representation by constant matrices.
\end{lemma}

\begin{proof}
Transport coordinates around each moving orbit of factors and
rescale the generator's lift on each fixed factor to have $p$th
power one. The original equations identify the conormal bundle
$N^*_{X/\cA}$ with $\bigoplus_q B_q^{\oplus m_q}$, where $B_q=\cO_X(-q)$ and
$m_q$ is the multiplicity of the column degree $q$.
By E1 and Krull-Schmidt uniqueness \cite{Atiyah1956}, the action
permutes these degrees with their multiplicities.

For $w=\sum_iJ_i$, a nonzero map $B_q\to B_r$ with $q\ne r$
forces $(q-r)\cdot w^2>0$ by ampleness. Thus quotienting
$\operatorname{Hom}_X(B_q,N^*_{X/\cA})$ by the span of maps factoring
through some $B_r$ with $r\ne q$ leaves precisely the
$m_q$-dimensional block $W_q$ of degree $q$.
The map $H^0(\cA,\mathcal I_X(q))\to W_q$ taking conormal classes
is onto since the original equations of degree $q$ map to a basis.
Average a linear splitting over the stabilizer of $q$ and transport
it along the orbit. Lifting bases of the $W_q$ gives equations
with the required transformation law. Their conormal map
is block triangular with invertible diagonal blocks, so Nakayama's
lemma shows that they define $X$ scheme-theoretically near $X$.

By global generation, the universal zero locus of all tuples of
these degrees is a vector bundle over $\cA$. Its projection to the
affine coefficient space is proper. By the Jacobian criterion it is
smooth along the original fibre, hence dominant. Semicontinuity
of $h^0(\cO)$ near this fibre gives a connected general fibre.
The finite map in its Stein factorization \cite{StacksStein}
is thus birational, hence an isomorphism
by normality. All fibres are connected. Since $X$ is open and closed
in the new zero scheme, it is the whole scheme.
\end{proof}

For each fixed row in the tests of Subsection~\ref{sec:free-action-results},
Riemann-Roch and E3 give $\chi(X,L_i)=n_i+1=h^0(X,L_i)$.
Since $H^2(X,L_i)=0$ by Subsection~\ref{sec:completeness-results} and
$H^3(X,L_i)=0$ by Serre duality, $H^1(X,L_i)=0$ as well.
For a free action, holomorphic Lefschetz \cite{AtiyahBott1968} then
gives trace zero on the coordinates for every nonidentity element.
Thus each character occurs $(n_i+1)/p$ times.

\section{Fibration structures in curve and surface identities}
\label{app:fibrations-return}

We want to understand how the smooth members of configurations obtained
by curve and surface identities are related to the starting family.
For the $4{,}874$ chosen presentations in
Subsection~\ref{sec:direct-configuration-changes}, the ambient divisor
classes impose strong restrictions on the curves and surfaces that
can occur as fibration bases. The curve bases give isomorphic
replacements. A surface identity can produce an $\mathbb F_2$ base,
which we deform while preserving the given free action.
For background on fibrations visible in CICY configuration matrices,
see ref.~\cite{AndersonEtAl2017}.

\subsection{Row maps and curve bases}
\label{app:curve-surface}

\paragraph{The row maps.}
Let
\[
 Y\subset\cA=\prod_{a=1}^{m}\PP^{n_a}
\]
be a smooth CICY threefold with
$h^1(\cO_Y)=h^2(\cO_Y)=0$, after eliminating pure linear equations.
Write $H_a=c_1(L_a)$ for the hyperplane class of its $a$th row.
The coordinate sections generate $L_a$. The row classes $H_a$ are
nonzero and nef (Appendix~\ref{app:e3-uniform-proof}), and $w=\sum_aH_a$ is ample.

For a nonzero nef divisor $D$, its numerical dimension is defined by
\[
 \nu(D)=\max\{k:D^kw^{3-k}>0\}.
\]
If $D$ is globally generated, this is the dimension of the image of
the map defined by its sections. In particular, this applies to every
row and every nonnegative integral sum of rows.
By Stein factorization \cite{StacksStein}, the map factors through
a normal base, with connected fibres over that base and a finite
map to the original image.
There are three cases:
\[
\begin{array}{c|c|c}
\nu(D)&\text{dimension of the base}&\text{general fibre}\\ \hline
1&1&\text{a K3 surface if }c_2(Y)\cdot D>0\\
2&2&\text{a smooth curve of genus one}\\
3&3&\text{a point after Stein factorization}
\end{array}
\]
The first two cases give the fibrations studied in this appendix.
In the third case, $D$ is big and the map defined by its sections is
generically finite. For the $4{,}874$ direct-class entries,
Theorem~\ref{thm:common-member-return} shows that the big row
classes are unchanged.

\paragraph{Curve bases.}
Start with a chosen configuration $C_0$ satisfying E1--E3 and apply
a finite sequence of standard ineffective splittings and contractions,
together with the curve identities of Subsection~\ref{sec:configuration-sequences}. These operations
give a new configuration $C$. We want to show that every smooth member
of $C$ can still be presented by $C_0$.

The new configuration may contain linearly dependent row divisor
classes. From these relations one can identify rows that describe the same curve
base in different projective factors. We will show that all row
relations separate into such curve groups and that the internal
equations of each group define a smooth $\PP^1$. Parametrizing this
curve replaces the whole group of rows and its internal equations by
one $\PP^1$ row. After substituting these parametrizations into the
remaining equations, we obtain an isomorphic member of the family
defined by $C_0$. For curve replacements and their cohomological
interpretation, see
refs.~\cite{CandelasEtAl1988,GreenHubsch1987Cohomology,GreenHubschLutken1989}.

Put rows $a$ and $b$ in the same group if $H_a=cH_b$ numerically
for some $c>0$. The following result shows that every relation among
row classes splits into relations within these groups, involving
only rows of numerical dimension one.

\begin{lemma}[Relations among row classes]
\label{lem:row-relation-support}
If $\sum_a t_aH_a=0$ numerically with $t_a\in\RR$, then $t_a=0$
for every row with $\nu(H_a)\geq2$. For each positive proportionality group $B$ with
$\nu(H_a)=1$, one has
\[
 \sum_{a\in B}t_aH_a=0.
\]
\end{lemma}

\begin{proof}
For a smooth variety $Z$, let $\Omega_Z^1$ denote its cotangent
bundle. Let
$p_a:Y\to\PP^{n_a}$ be the row map, so that
$L_a=p_a^*\cO_{\PP^{n_a}}(1)$, and put
$E_a=p_a^*\Omega^1_{\PP^{n_a}}$.
Pulling back the Euler sequence on $\PP^{n_a}$ gives
\[
 0\longrightarrow E_a\longrightarrow
 (L_a^{-1})^{\oplus(n_a+1)}\longrightarrow\cO_Y\longrightarrow0.
\]
The associated long exact cohomology sequence contains
\[
\begin{aligned}
 H^0(Y,L_a^{-1})^{\oplus(n_a+1)}
 &\longrightarrow H^0(Y,\cO_Y)
 \xrightarrow{\partial_a}H^1(Y,E_a)\\
 &\longrightarrow H^1(Y,L_a^{-1})^{\oplus(n_a+1)}
 \longrightarrow H^1(Y,\cO_Y).
\end{aligned}
\]
Since $H_a$ is nonzero and nef, $H^0(Y,L_a^{-1})=0$.
As $H^0(Y,\cO_Y)=\CC$, exactness makes $\partial_a$ injective, so
\[
 \eta_a:=\partial_a(1)\in H^1(Y,E_a),\qquad \eta_a\ne0.
\]
Pullback of one-forms gives a map $E_a\to\Omega_Y^1$, and hence
a map $\rho_a:H^1(Y,E_a)\to H^1(Y,\Omega_Y^1)$.
The Euler connecting class represents the hyperplane class on
$\PP^{n_a}$. Pulling it back gives
\[
 1\xmapsto{\partial_a}\eta_a
 \xmapsto{\rho_a}c_1(L_a)=H_a,
\]
where we also write $H_a$ for its cohomology class.

We next use the defining equations to find where relations among
these classes can come from. Let $f_\alpha$ denote the $\alpha$th
defining equation, of multidegree $(q_{1\alpha},\ldots,q_{m\alpha})$.
Here $q_{a\alpha}$ is its degree in the coordinates of the $a$th
projective factor, so its divisor class is
$D_\alpha=\sum_a q_{a\alpha}H_a$.
The conormal bundle of $Y$ and the restricted cotangent bundle of $\cA$
are given by
\[
 N^*_{Y/\cA}=\bigoplus_\alpha\cO_Y(-D_\alpha),
 \qquad \Omega_\cA^1|_Y=\bigoplus_aE_a.
\]
The full conormal sequence is therefore
\[
 0\longrightarrow\bigoplus_\alpha\cO_Y(-D_\alpha)
 \xrightarrow{(df_\alpha)}\bigoplus_aE_a
 \longrightarrow\Omega_Y^1\longrightarrow0.
\]
The associated
long exact cohomology sequence contains
\[
\begin{aligned}
 H^0(Y,\Omega_Y^1)
 &\longrightarrow\bigoplus_\alpha H^1(Y,\cO_Y(-D_\alpha))\\
 &\xrightarrow{\delta}\bigoplus_aH^1(Y,E_a)
 \xrightarrow{\rho}H^1(Y,\Omega_Y^1)\\
 &\longrightarrow\bigoplus_\alpha H^2(Y,\cO_Y(-D_\alpha)),
\end{aligned}
\]
where $\rho$ restricts to $\rho_a$ on the $a$th summand.
A numerically trivial real divisor class has zero cohomology class
on a smooth projective variety. Thus the given relation satisfies
\[
 \rho\left(\sum_at_a\eta_a\right)=\sum_at_aH_a=0.
\]
By exactness, there is a class
$\xi\in\bigoplus_\alpha H^1(Y,\cO_Y(-D_\alpha))$ such that
\[
 \delta(\xi)=\sum_at_a\eta_a.
\]

We now show which equation classes can contribute to this equality.
Every $D_\alpha$ is nonzero and globally generated. If
$\nu(D_\alpha)\geq2$, the map defined by $|D_\alpha|$ has image
of dimension at least two. Bertini's theorem then gives a general
member $T\in|D_\alpha|$ that is smooth and irreducible
\cite{Kawakita2024}. The restriction sequence
\[
 0\longrightarrow\cO_Y(-D_\alpha)\longrightarrow\cO_Y
 \longrightarrow\cO_T\longrightarrow0
\]
gives the cohomology sequence
\[
\begin{aligned}
 H^0(Y,\cO_Y)&\longrightarrow H^0(T,\cO_T)\\
 &\longrightarrow H^1(Y,\cO_Y(-D_\alpha))
 \longrightarrow H^1(Y,\cO_Y).
\end{aligned}
\]
Both $Y$ and $T$ are connected and projective, so the first map is
the isomorphism $\CC\to\CC$. Since $H^1(Y,\cO_Y)=0$, exactness gives
\[
 H^1(Y,\cO_Y(-D_\alpha))=0
 \qquad\text{if }\nu(D_\alpha)\geq2.
\]
Thus only equations with $\nu(D_\alpha)=1$ can contribute to $\delta(\xi)$.
We will also use the same vanishing for a globally generated row bundle:
the restriction argument applies to any globally generated $D$ with
$\nu(D)\geq2$, and Serre duality with $K_Y\simeq\cO_Y$ gives
\begin{equation}
 H^2(Y,\cO_Y(D))=H^1(Y,\cO_Y(-D))^*=0.
 \label{eq:semiample-H2-vanishing}
\end{equation}

For each equation with $\nu(D_\alpha)=1$, we have
\[
 0=D_\alpha^2w
 =\sum_aq_{a\alpha}^2H_a^2w
  +2\sum_{a<b}q_{a\alpha}q_{b\alpha}H_aH_bw.
\]
All terms are nonnegative because the row classes are nef and the
degrees $q_{a\alpha}$ are nonnegative. Thus, if
$q_{a\alpha}>0$, then $H_a^2w=0$ and $\nu(H_a)=1$.
If both $q_{a\alpha}$ and $q_{b\alpha}$ are positive, we also have
$H_aH_bw=0$. To see why these rows are proportional, put
\[
 c=\frac{H_aw^2}{H_bw^2}>0,\qquad \Delta=H_a-cH_b.
\]
Then $\Delta w^2=0$ and $\Delta^2w=0$. The Hodge index theorem says
that the intersection form $(D,E)\mapsto DEw$ is negative definite
on the numerical divisor classes orthogonal to $w$.
It follows that $\Delta=0$ numerically, so $H_a=cH_b$.

By the preceding results, only equations with $\nu(D_\alpha)=1$ can contribute to $\delta(\xi)$, and the rows involved in each such equation belong to a single proportionality group of numerical dimension one. For each group $B$, let $\xi_B$ be the part of $\xi$ corresponding to equations supported on $B$. Since these equations depend only on the coordinates of the factors in $B$, their differentials have no components outside $B$. Thus
\[
 \delta(\xi)=\sum_B\delta(\xi_B),
 \qquad
 \delta(\xi_B)\in\bigoplus_{a\in B}H^1(Y,E_a).
\]
Comparing the row components of
\[
 \delta(\xi)=\sum_a t_a\eta_a,
\]
we obtain $t_a\eta_a=0$ whenever $\nu(H_a)\geq2$, and hence $t_a=0$ because $\eta_a\ne0$. For each group $B$, the same comparison gives
\[
 \delta(\xi_B)=\sum_{a\in B}t_a\eta_a.
\]
Applying $\rho$ and using $\rho\circ\delta=0$ and $\rho(\eta_a)=H_a$, we obtain
\[
 \sum_{a\in B}t_aH_a=0.
\]
Thus every relation is a sum of relations supported on individual proportionality groups.
\end{proof}

\paragraph{Replacing a curve base by \texorpdfstring{$\PP^1$}{P1}.}
Lemma~\ref{lem:row-relation-support} shows that relations among row
classes occur only within positive proportionality groups of numerical
dimension one. The projection to the factors in such a group has a
curve as its image. We now identify this curve and its fibres.
Under the condition $c_2(Y)\cdot H_a>0$ for the rows in the group,
the next lemma shows that the equations involving only these factors
cut out precisely this curve as a smooth $\PP^1$. The projection has
connected fibres, with a K3 surface as its general fibre.

Parametrizing this curve and substituting into the remaining equations
gives an isomorphic CICY, with the whole group and its internal equations
replaced by a single $\PP^1$ row. This is the curve replacement we will
use below when studying configuration identities.

\begin{lemma}[Replacing a curve base]
\label{lem:curve-compression}
Let $B$ be a maximal positive proportionality group with
$\nu(H_a)=1$ and $c_2(Y)\cdot H_a>0$ for $a\in B$.
Call an equation internal if it involves only the factors in $B$,
and external otherwise. The internal equations cut out a smooth
connected curve
\[
 C\simeq\PP^1\subset\cA_B=\prod_{a\in B}\PP^{n_a}.
\]
The projection $p:Y\to C$ has connected fibres, and its general fibre is a
K3 surface. There are positive integers $k_a$ such that
$L_a=p^*\cO_{\PP^1}(k_a)$. Replacing $C$ by its $\PP^1$ parameter
gives a CICY isomorphic to $Y$: delete the internal columns and replace
the degrees of each external column by
\begin{equation}
 e_\alpha=\sum_{a\in B}k_aq_{a\alpha}
 \quad\text{in the new }\PP^1\text{ row}.
 \label{eq:curve-block-degrees}
\end{equation}
These new degrees sum to two. For $F=p^*\cO_{\PP^1}(1)$,
\[
 c_2(Y)\cdot F=24,\qquad h^0(Y,F)=2.
\]
\end{lemma}

\begin{proof}
Fix a row $a_0\in B$. Since $\nu(H_{a_0})=1$, the row map $p_{a_0}$ has
a curve as its image. Its Stein factorization is
\[
 Y\xrightarrow{\pi}C'\xrightarrow{g_{a_0}}p_{a_0}(Y)
 \hookrightarrow\PP^{n_{a_0}},
\]
where $\pi$ has connected fibres, $g_{a_0}$ is finite, and
$\pi_*\cO_Y=\cO_{C'}$. The equality
$\pi_*\cO_Y=\cO_{C'}$ says that functions on $\pi^{-1}(U)$
come from functions on $U$. A \v{C}ech cocycle on $C'$ that becomes
a coboundary on $Y$ is therefore already a coboundary on $C'$.
Thus pullback gives an injection
\[
 0\longrightarrow H^1(C',\cO_{C'})
 \longrightarrow H^1(Y,\cO_Y)=0.
\]
Consequently $C'$ has genus zero, so $C'\simeq\PP^1$.

Let $V=\pi^{-1}(t)$ be a smooth general fibre, which is connected
by the Stein factorization. As $V$ is a fibre over a smooth curve,
its normal bundle is trivial:
\[
 N_{V/Y}\simeq\cO_Y(V)|_V
 \simeq\pi^*\cO_{C'}(t)|_V\simeq\cO_V.
\]
Since $K_Y\simeq\cO_Y$, the adjunction formula gives
\[
 K_V\simeq\bigl(K_Y\otimes\cO_Y(V)\bigr)|_V
 \simeq\cO_V.
\]

Since the nonconstant row map $p_{a_0}$ factors through $\pi$,
$L_{a_0}\simeq\pi^*\cO_{\PP^1}(d)$ for some positive integer $d$.
Thus $H_{a_0}=d[V]$.
The tangent-bundle sequence
\[
 0\longrightarrow T_V\longrightarrow T_Y|_V
 \longrightarrow\cO_V\longrightarrow0
\]
gives
\[
 \int_Vc_2(V)=c_2(Y)\cdot[V]
 =\frac{c_2(Y)\cdot H_{a_0}}{d}>0,
\]
so $V$ is a K3 surface
\cite{Oguiso1993,AspinwallLouis1996}.

To replace the curve base, we need to identify the full zero locus
of the internal equations in $\cA_B$. We first show that there are
exactly $\dim\cA_B-1$ internal equations.

Put $a=\dim\cA_B$, let $\cA_T$ be the product of the outside
factors, and put $b=\dim\cA_T$. Let $k$ be the number of internal equations.
For $j\in B$, we have $H_j=\lambda_jH_{a_0}=\lambda_jd[V]$
for some $\lambda_j>0$. Since
$\cO_Y(V)\simeq\pi^*\cO_{\PP^1}(1)$, every curve $\Gamma$ in a
fibre of $\pi$ satisfies $\deg(L_j|_\Gamma)=H_j\cdot\Gamma=0$.
Thus $p_j$ is constant on each fibre and factors through $C'$.
The $B$ coordinates are therefore fixed on $V$, allowing us to
view $V$ as a surface in $\cA_T$; also $L_j|_V\simeq\cO_V$,
as needed for the determinant calculation below.
Fix the coordinates in $\cA_B$ at a general point of their joint
image. The external equations then
cut out a smooth fibre in $\cA_T$, with $V$ as one of its connected
components.

Let $E=\bigoplus_{\alpha\ {\rm external}}\cO_V(-D_\alpha)$.
The external differentials generate the conormal bundle of $V$
in $\cA_T$, giving a short exact sequence
\[
 0\longrightarrow\mathcal K\longrightarrow E
 \longrightarrow N^*_{V/\cA_T}\longrightarrow0.
\]
Since $V$ is a surface, the target has rank $b-2$. Hence
\[
 \ell:=\operatorname{rk}\mathcal K
 =(a+b-3-k)-(b-2)=a-k-1.
\]
It remains to show that $\ell=0$.

For each outside row $j\notin B$, the internal equations have degree
zero, so the Calabi-Yau row sum gives
\[
 \sum_{\alpha\ {\rm external}}q_{j\alpha}=n_j+1.
\]
The row line bundles for $j\in B$ are trivial on $V$. Therefore
\[
 \det E\simeq
 \cO_V\Bigl(-\sum_{\alpha\ {\rm external}}D_\alpha\Bigr)
 \simeq K_{\cA_T}|_V.
\]
On the other hand, adjunction and $K_V\simeq\cO_V$ give
\[
 \det N^*_{V/\cA_T}
 \simeq K_{\cA_T}|_V\otimes K_V^{-1}
 \simeq K_{\cA_T}|_V.
\]
Taking determinants of the short exact sequence now gives
\[
 \det\mathcal K\simeq\cO_V.
\]

For $j\notin B$, the nef class $H_j|_V$ is nonzero: otherwise
$H_j\cdot[V]\cdot w=[V]^2w=0$, so the Hodge index theorem would
make $H_j$ positively proportional to $[V]$, contrary to the
maximality of $B$. Each external equation involves an outside row,
hence $D_\alpha|_V$ is nonzero and nef.

Suppose $\ell>0$. Taking the $\ell$th exterior power of the inclusion
$\mathcal K\hookrightarrow E$ gives
\[
 \begin{aligned}
 \cO_V\simeq\det\mathcal K
 &\hookrightarrow\bigwedge^\ell E\\
 &=\bigoplus_{|I|=\ell}
   \cO_V\Bigl(-\sum_{\alpha\in I}D_\alpha\Bigr),
 \end{aligned}
\]
where $I$ runs over the $\ell$-element sets of external equations.
Each sum $\sum_{\alpha\in I}D_\alpha|_V$ is nonzero and nef.
The line bundles on the right have negative intersection with an
ample divisor on $V$, so they have no nonzero global sections.
This contradicts the image of $1\in H^0(V,\cO_V)$ under the inclusion,
giving $\ell=0$ and hence $k=a-1$.

Let $C\subset\cA_B$ be the common zero locus of the internal
equations, and put
\[
 \mathcal E_T=\bigoplus_{\alpha\ {\rm external}}M_\alpha,
\]
where $M_\alpha$ is the line bundle on $\cA_T$ with the outside
degrees of equation $\alpha$.
At a general point of the projection image, the $b-2$ external
equations cut out a nonempty smooth surface $Z\subset\cA_T$, whose
class is $c_{b-2}(\mathcal E_T)$. For an ample divisor class $h$ on
$\cA_T$,
\[
 \int_{\cA_T}c_{b-2}(\mathcal E_T)h^2
 =\int_Z h^2>0.
\]
Thus the top Chern class of $\mathcal E_T$ is nonzero.

For any $c\in C$, fixing the $B$ coordinates gives a section
$s_c$ of the same bundle $\mathcal E_T$.
Since $c_{b-2}(\mathcal E_T)\ne0$, the section $s_c$
must vanish somewhere.
Hence the external equations have a common zero above every
$c\in C$, so $p:Y\to C$ is surjective.

At every $c\in C$, the $a-1$ internal differentials are independent:
they are part of the independent defining differentials of $Y$
at a point above $c$. Thus $C$ is a smooth curve, connected as
the image of $Y$. The row maps induce a nonconstant map
$C'\simeq\PP^1\to C$, so $C\simeq\PP^1$.

We next show that $p$ has connected fibres.
For general $c\in C$, put $Y_c=p^{-1}(c)$.
This fibre is the disjoint union of $\deg(C'\to C)$
connected fibres of $\pi$.
The surface $Y_c\subset\cA_T$ is a smooth complete intersection
whose defining equations have the full Calabi-Yau row sums.
If it were disconnected, then $h^0(Y_c,\cO_{Y_c})>1$.
In its Koszul resolution, the terms $s$ steps before $\cO_{\cA_T}$
are the bundles $\bigotimes_{\alpha\in I}M_\alpha^{-1}$ with $|I|=s$.
The long exact cohomology
sequences of this resolution would require a nonempty set $I$ with
\[
 H^{|I|}\!\left(\cA_T,
      \bigotimes_{\alpha\in I}M_\alpha^{-1}\right)\ne0.
\]
In each outside row $j$, put
$s_j=\sum_{\alpha\in I}q_{j\alpha}$. The row sum gives
$0\leq s_j\leq n_j+1$. In this range,
$\cO_{\PP^{n_j}}(-s_j)$ has cohomology only when $s_j=0$ or
$s_j=n_j+1$, in degrees zero and $n_j$, respectively.
By the K\"unneth formula, nonvanishing therefore requires
\[
 s_j\in\{0,n_j+1\}\quad\text{for every }j\notin B,
 \qquad
 \sum_{j\in R}n_j=|I|,
\]
where $R=\{j\notin B:s_j=n_j+1\}$.

The equations in $I$ involve only the rows in $R$.
They use the full degree sum in each row of $R$, so all
other external equations have degree zero in those rows.
Thus these equations and rows define a
separate factor of $Y_c$. This factor is zero-dimensional: its
ambient dimension is $\sum_{j\in R}n_j=|I|$, and these $|I|$
equations are part of the smooth complete intersection defining $Y_c$.
The rows in $R$ would then be constant on each connected component
of $Y_c$, in particular on $V$. This contradicts the nonzero
restrictions of all outside rows to $V$.
Consequently $Y_c$ is connected. The finite map $C'\to C$ has degree
one and is an isomorphism, so $p$ has connected fibres and
$p_*\cO_Y=\cO_C$.

Finally, choose a parametrization $\varphi:\PP^1\xrightarrow{\sim}C$.
For each row $j\in B$, the hyperplane bundle pulls back to
$\cO_{\PP^1}(k_j)$ for a positive integer $k_j$.
Thus its coordinates are homogeneous polynomials of degree $k_j$
in the new variables $[s:t]$, and
$L_j\simeq p^*\cO_{\PP^1}(k_j)$ after identifying $C$ with $\PP^1$.
Substituting these coordinates into external equation $\alpha$ gives
degree
\[
 e_\alpha=\sum_{j\in B}k_jq_{j\alpha}
\]
in the new $\PP^1$ row, as in \eqref{eq:curve-block-degrees}.
The isomorphism
\[
 \varphi\times\mathrm{id}_{\cA_T}:
 \PP^1\times\cA_T\xrightarrow{\sim}C\times\cA_T
\]
identifies the new external zero locus with $Y$.
Deleting the internal equations and replacing the factors in $B$
by $\PP^1$ decrease both the ambient dimension and the number of
equations by $a-1$, so the result is again a threefold complete
intersection.

Since $C$ is the smooth complete intersection of the internal
equations, adjunction and the original Calabi-Yau row sums give
\[
 \begin{aligned}
 \sum_{\alpha\ {\rm external}}e_\alpha
 &=\sum_{j\in B}k_j\Bigl(n_j+1-
       \sum_{\alpha\ {\rm internal}}q_{j\alpha}\Bigr)\\
 &=-\deg K_C=2.
 \end{aligned}
\]
The outside degrees are unchanged, so all rows satisfy the
Calabi-Yau degree conditions. The smooth general fibre is a K3
surface with class $F=p^*\cO_{\PP^1}(1)$. Thus $c_2(Y)\cdot F=24$,
and $p_*\cO_Y=\cO_{\PP^1}$ gives $h^0(Y,F)=2$.
\end{proof}

These replacements involve disjoint sets of coordinates and can be
performed in any order.  Each group then has just one nonzero $\PP^1$
row.  Lemma~\ref{lem:row-relation-support} shows that no relation among
the remaining rows is possible.  This proves the replacement assertion
used in Proposition~\ref{prop:e3-finite-completion}.

\subsection{Surface bases and their Picard ranks}
\label{app:surface-projections}

\paragraph{When the projection fills the internal zero locus.}
Let $B$ be a set of rows and $T$ its complement. Let
$X\subset\cA_B\times\cA_T$ be a smooth, connected complete-intersection
threefold. Let $S\subset\cA_B$ be the zero locus of the $k$ equations
supported on $B$ and $Z\subseteq S$ the image of $X$.
At any point of $X$, the internal differentials are independent and
involve only coordinates on $\cA_B$. Thus $S$ is smooth along $Z$, of
dimension $d=\dim\cA_B-k$, and $\dim Z\leq d$.
For $d\leq3$, let $H$ be the hyperplane class of an embedding of $\cA_B$.
Then $H^d w^{3-d}>0$ on $X$, with $w$ ample, forces equality. Indeed,
$d$ general hyperplanes have no common point on an image of smaller dimension.

Suppose $\dim Z=d$. Take a general fibre $X_y$ of $X\to Z$.
By generic smoothness it is smooth of dimension $3-d$. The remaining
equations cut it out in $\cA_T$, and there are exactly $\dim\cA_T-(3-d)$
of them. Writing $M_\alpha$ for their line bundles on $\cA_T$, we obtain
\[
 [X_y]=\prod_\alpha c_1(M_\alpha).
\]
This class is nonzero because $X_y$ has positive degree with respect to
an ample divisor on $\cA_T$. The product depends only on the column degrees.
For any smooth, connected member with these degrees, fixing a point of
its internal zero locus gives a section of $\bigoplus_\alpha M_\alpha$.
Its top Chern class is the nonzero product above, so the section has
a zero. The projection therefore fills the entire internal zero locus.
The internal differentials are now independent everywhere on it, so
it is smooth of dimension $d$ and connected as the image of the threefold.

\phantomsection\label{par:classical-surface-projections}
\paragraph{The degree-six, degree-four and degree-two identities.}
For the degree-six identity \eqref{eq:delpezzo-six-identity} and the
degree-four and degree-two identities in ref.~\cite{CandelasEtAl1988},
the row sums on each side give $\sum_\alpha a_\alpha=1$,
so for general coefficients the equation in that one column cuts out
the threefold $Y$ in the product of the two smooth surfaces defined by
the other columns.
If the image of either projection were a curve $C$, dimension would give
$Y=C\times T$ for a component $T$ of the other surface, forcing $C$
to have genus one since $K_Y\simeq\cO_Y$, contrary to $h^1(Y,\cO_Y)=0$.
The preceding projection argument therefore shows that every smooth member
maps onto both surfaces and that both are smooth and connected.
On the displayed surface $S$, adjunction and the row degrees give a globally
generated $-K_S$ of square $6$, $4$ or $2$, respectively.
Thus $S$ is weak del Pezzo and its Picard number $10-K_S^2$ is $4$, $6$ or $8$,
respectively.

\paragraph{The direct class.}
Let $Y$ be a smooth projective deformation of a smooth member $X_0$ of
a direct-class configuration. By Subsection~\ref{sec:deformation-extensions},
parallel transport identifies every nef class of $Y$ with a class in the
general nef cone $\sum_i\RR_{\geq0}J_i$ of \eqref{eq:general-nef-orthant}.
Since $H^1(X,\cO_X)=H^2(X,\cO_X)=0$ on every member $X$, the exponential
sequence identifies $\Pic(X)$ with $H^2(X,\ZZ)$. Parallel transport
therefore carries the integral Picard basis $J_i$ from E1 to an integral
basis on $Y$. Each current ambient row is globally generated, hence nef,
so its class has the form
\[
 H_a=\sum_i u_{ai}J_i,\qquad u_{ai}\in\ZZ_{\geq0}.
\]
Individual $J_i$ can cease to be nef on a special member.
Their $c_2$ pairings stay positive under deformation, so $c_2(Y)$
is positive on every nonzero nef class of $Y$.

\subsubsection{The surface defined by the internal equations}
\label{app:surface-block}
Suppose a nonnegative integral sum $D$ of the current rows has
$\nu(D)=2$. Let $E$ be a smooth connected general fibre of its
Stein factorization. By adjunction, $E$ is a curve of genus one.
To obtain a surface base inside the configuration, take all rows whose
coordinates are constant on $E$:
\[
 B=\{a:H_a\cdot E=0\}.
\]
Since $D\cdot E=0$ and the rows are nef, every row occurring
with positive coefficient in $D$ belongs to $B$. The joint
projection to the rows in $B$ thus has image of dimension at least two. It contracts
the general fibre $E$, so the image has dimension exactly two.

\begin{proposition}[The surface defined by the internal equations]
\label{prop:surface-base-from-rows}
Let $D=\sum_a d_aH_a$ be a sum of row classes of the given
presentation with $d_a\in\ZZ_{\geq0}$ and $\nu(D)=2$, and define
$B$ as above. Suppose $c_2(Y)$ is positive on every nonzero nef class.
The equations supported in $B$ define a smooth connected surface
$S\subset\cA_B$, and the projection $p:Y\to S$ is surjective
with connected fibres. Its general fibre has genus one.
Write the external equation bundles on $S\times\cA_T$ as
$C_\alpha+U_\alpha$, where $C_\alpha$ is a line bundle on $S$
and $U_\alpha$ is a line bundle on $\cA_T$, with pullbacks to
the product understood. Then
\begin{equation}
 -K_S=\sum_\alpha C_\alpha,\qquad
 \sum_\alpha U_\alpha=-K_{\cA_T}.
 \label{eq:surface-external-degrees}
\end{equation}
In particular, $S$ is a weak del Pezzo surface with
$2\leq K_S^2\leq9$.
\end{proposition}

\begin{proof}
Put $a=\dim\cA_B$, $b=\dim\cA_T$ and let $k$ be the number of
internal equations. The curve $E$ is a connected component of a
smooth general fibre of the projection to its image. Fixing the
$B$ coordinates, the external differentials give a surjection
\[
 \bigoplus_\alpha\cO_E(-U_\alpha)\longrightarrow N^*_{E/\cA_T}
\]
whose kernel has rank $(a+b-3-k)-(b-1)=a-k-2$. Both determinants
are $K_{\cA_T}|_E$ by the row sums and adjunction, since $K_E$ is
trivial. Each $U_\alpha$ has positive degree on $E$ by the definition
of $B$. A kernel of positive rank would therefore embed its trivial
determinant into a sum of negative-degree line bundles by taking
exterior powers. Hence $k=a-2$.

The projection argument at the start of this subsection now gives
surjectivity onto a smooth connected surface $S$. If the general
fibre were disconnected, the Koszul argument of
Lemma~\ref{lem:curve-compression} would give a zero-dimensional factor,
making an outside row constant on $E$. This contradicts the definition
of $B$. Stein factorization and normality of $S$ then give connected
fibres everywhere.

Adjunction on $S\subset\cA_B$ and the Calabi-Yau row sums give
\eqref{eq:surface-external-degrees}. Each $C_\alpha$ is the restriction
of a globally generated line bundle on $\cA_B$. Hence
$N:=-K_S=\sum_\alpha C_\alpha$ is globally generated and nef.
Pullback of holomorphic forms from $S$ to $Y$ is injective, so
$h^1(S,\cO_S)=h^0(S,K_S)=0$.
Moreover, $N$ is numerically nonzero. Global generation gives a
nonzero section with effective zero divisor $Z$ and
$N\simeq\cO_S(Z)$. If $N$ were numerically trivial, then
$A\cdot Z=0$ for an ample divisor $A$. Since every nonzero effective
divisor has positive intersection with $A$, we must have $Z=0$.
Thus $N\simeq\cO_S$, giving $K_S\simeq\cO_S$ and
$h^0(S,K_S)=1$, a contradiction. Since $p$ is surjective, $p^*N$
is also nonzero and nef. The hypothesis gives $c_2(Y)\cdot p^*N>0$,
so the following lemma proves the assertion about $S$ and its degree.
\end{proof}

\begin{lemma*}[Weak del Pezzo bases of complete intersections]
\phantomsection\label{lem:weak-del-pezzo-base}
Let $S$ be a smooth connected projective surface and $T$ a smooth
projective variety. Let $Y\subset S\times T$ be a smooth Calabi-Yau
threefold cut out as a complete intersection by equations of classes
$C_\alpha+U_\alpha$, with $C_\alpha$ on $S$ and $U_\alpha$ on $T$.
Suppose the projection $p:Y\to S$ is surjective, each $C_\alpha$ is
globally generated, and $N=-K_S=\sum_\alpha C_\alpha$.
If $c_2(Y)\cdot p^*N>0$, then $S$ is a weak del Pezzo surface
with $2\leq K_S^2\leq9$.
\end{lemma*}

\begin{proof}
Since each $C_\alpha$ is globally generated, so is their sum
$N=-K_S$. In particular, all these classes are nef. Suppose $N^2=0$. Then
\[
 0=N^2=\sum_\alpha N\cdot C_\alpha.
\]
Each summand is nonnegative, so $N\cdot C_\alpha=0$ for every
$\alpha$.

Write $D_\alpha=C_\alpha+U_\alpha$. By the normal bundle sequence
and $c_1(Y)=0$, we have
\[
 c_2(Y)=\left(
 c_2(S)+Nc_1(T)+c_2(T)
 -\sum_{\alpha<\beta}D_\alpha D_\beta
 \right)\bigg|_Y.
\]
Since $[Y]=\prod_\alpha D_\alpha$, it follows that
\[
 c_2(Y)\cdot p^*N
 =\int_{S\times T}
 N\left(
 c_2(S)+Nc_1(T)+c_2(T)
 -\sum_{\alpha<\beta}D_\alpha D_\beta
 \right)\prod_\alpha D_\alpha.
\]
The term containing $Nc_2(S)$ vanishes because $S$ is a surface.
Every other potentially nonzero term must contain exactly one
additional divisor class from $S$, which is either $N$ or some
$C_\alpha$. Since $N^2=N\cdot C_\alpha=0$, all such terms vanish.
This contradicts $c_2(Y)\cdot p^*N>0$. Hence $N^2>0$. As $N$ is nef, it is also big, so $S$ is a weak
del Pezzo surface with $1\leq K_S^2\leq9$
\cite{Dolgachev2012}.

Global generation of $-K_S$ excludes degree one \cite{GreenHubsch1988Surfaces}.
Indeed, suppose $N^2=1$.
Since $N$ is globally generated and big, a general member
$\Gamma\in|N|$ is smooth and irreducible by Bertini.
Adjunction gives
\[
 K_\Gamma\simeq(K_S+N)|_\Gamma\simeq\cO_\Gamma,
\]
so $\Gamma$ has genus one. The line bundle $L=N|_\Gamma$ has
degree one and is globally generated. However, Riemann-Roch
gives $h^0(\Gamma,L)=1$, since $K_\Gamma$ is trivial and
$L^{-1}$ has negative degree. Its unique section up to scalar
vanishes at one point, contradicting global generation. Therefore $2\leq K_S^2\leq9$.
\end{proof}

\subsubsection{The Picard rank of a surface base}
\label{app:surface-rank-proof}

The general nef cone bounds the Picard rank of the surfaces in Theorem~\ref{thm:surface-rank-bound}.

\begin{proof}[Proof of Theorem~\ref{thm:surface-rank-bound}]
Let $f:Y\to S$ be the given surjective morphism.
Choose an integral ample class $A$ on $S$, and write $D$ for
$f^*A$ and its transported class on $X_0$. The general-cone
inclusion gives
\[
 D=\sum_i d_iJ_i,\qquad d_i\in\ZZ_{\geq0}.
\]
On $X_0$, this class is globally generated and has numerical
dimension two. Proposition~\ref{prop:surface-base-from-rows} therefore
gives a projection $p_0:X_0\to S_0$ onto a smooth weak del Pezzo
surface.
We first bound the Picard rank of $S_0$, then compare it with
that of $S$.

The deformation inclusion gives $\Nef(X_0)\subseteq\Nef_{\rm gen}(X_0)$.
Conversely, by hypothesis every class in $\Nef_{\rm gen}(X_0)$ is a
nonnegative combination of the $J_i$. Each $J_i$ is the pullback of a
hyperplane class and is therefore nef on $X_0$, so every such combination
lies in $\Nef(X_0)$. Hence
\[
 \Nef(X_0)=\Nef_{\rm gen}(X_0)
 =\sum_i\RR_{\geq0}J_i.
\]
Therefore $X_0$ contains no divisor that is a $\PP^1$-bundle
over an elliptic curve: such a divisor would make the actual nef cone
strictly smaller than the general one \cite{Wilson1992,Wilson1993}.

We next show that $S_0$ is del Pezzo. Since $-K_{S_0}$ is nef with
positive square, failure of ampleness would give an irreducible curve
$C\subset S_0$ with $(-K_{S_0})\cdot C=0$. On a weak del Pezzo surface
any such curve is a smooth rational curve with $C^2=-2$ \cite{Dolgachev2012}.
We restrict the external equations to $C$ to show that $p_0^{-1}(C)$
would be a $\PP^1$-bundle over an elliptic curve, which the preceding
paragraph rules out.

For each external equation $\alpha$, the coefficients are sections
of the line bundle $C_\alpha$ on $S_0$, and $U_\alpha$ gives its
multidegree in the coordinates of $\cA_T$.
By Proposition~\ref{prop:surface-base-from-rows}, $-K_{S_0}=\sum_\alpha C_\alpha$
with each $C_\alpha$ nef. Since $(-K_{S_0})\cdot C=0$, each $C_\alpha|_C$
has degree zero and is therefore trivial on $C\simeq\PP^1$.
After trivializing these bundles on $C$, the coefficients are global
regular functions on $\PP^1$, hence constant. Thus
\[
 p_0^{-1}(C)=C\times T,
\]
where $T\subset\cA_T$ is cut out by the external equations.
This inverse image is a nonzero Cartier divisor in the smooth
threefold $X_0$, so $T$ is a pure curve.

If $t\in T$ were singular, we could choose two independent tangent
vectors to $T$ at $t$. Along $R=C\times\{t\}$ these vectors lie in the
second factor of $C\times T\subset X_0$, so they give two everywhere
independent sections of the rank-two normal bundle $N_{R/X_0}$. Their wedge
would be a nonzero global section of $\det N_{R/X_0}$. Since $K_{X_0}$ is
trivial, adjunction gives $\det N_{R/X_0}\simeq K_R\simeq\cO_{\PP^1}(-2)$,
which has no nonzero sections. Thus $T$ is smooth.

The fibres of $p_0$ are connected, so $T$ is connected.
Adjunction and the outside row sums give
\[
 K_T\simeq
 \left(K_{\cA_T}\otimes
 \cO_{\cA_T}\Bigl(\sum_\alpha U_\alpha\Bigr)\right)\bigg|_T
 \simeq\cO_T.
\]
Thus $T$ has genus one, and $C\times T$ is the excluded
elliptic ruled divisor. This proves that $S_0$ is del Pezzo.

Let $E_0$ be a smooth general fibre of $p_0$, and put
\[
 I_0=\{j:D^2J_j=0\}.
\]
Every row appearing in $D$ is among the base rows and factors
through $S_0$. Thus $D$ descends to a nef class $A_0$ on $S_0$;
its numerical dimension two gives $A_0^2>0$. Numerically,
\[
 D=p_0^*A_0,\qquad D^2=A_0^2[E_0],\qquad A_0^2>0.
\]
Therefore $I_0$ consists exactly of the rows constant on $E_0$,
which are the rows used to construct $S_0$. Write
$J_j=p_0^*Q_j$ for $j\in I_0$. The classes $Q_j$ are nef
and independent, since the $J_j$ are independent.

For any nef class $Q$ on $S_0$, expand its pullback as
$p_0^*Q=\sum_i b_iJ_i$ with $b_i\geq0$. Three divisor classes
on a surface have zero product, so
\[
 0=D^2p_0^*Q=\sum_i b_iD^2J_i.
\]
Each term is nonnegative, and $D^2J_i>0$ for $i\notin I_0$.
Hence $b_i=0$ outside $I_0$. Pullback under a surjective morphism
is injective on numerical divisor classes, giving
\[
 \Nef(S_0)=\sum_{j\in I_0}\RR_{\geq0}Q_j,
 \qquad \rho(S_0)=|I_0|.
\]
Thus the nef cone is generated by $\rho(S_0)$ independent rays;
its dual cone of effective curve classes also has exactly
$\rho(S_0)$ extremal rays. If $\rho(S_0)\geq4$, the del Pezzo
classification writes $S_0$ as the blow-up of
$r=\rho(S_0)-1\geq3$ points of $\PP^2$ in general position
\cite{Dolgachev2012}. The $r$ exceptional curves and the strict
transforms of the three lines through pairs of the first three
points are distinct $(-1)$-curves. They give at least
$r+3>\rho(S_0)$ extremal rays, a contradiction. Therefore
$|I_0|\leq3$.

Finally, let $Q$ be any nef class on the original surface $S$.
Its pullback $f^*Q$, transported to $X_0$, lies in the same
nonnegative cone and satisfies $D^2f^*Q=0$. The same calculation
forces its coefficients outside $I_0$ to vanish. Since nef classes
span $N^1(S)_{\RR}$ and pullback is injective,
\[
 \rho(S)\leq|I_0|\leq3.
\]
\end{proof}

\subsection{Identifying the surface classes in the original basis}
\label{app:mixed-surface-picard}
\label{app:mixed-equivariant-proof}

Let $X_0$ satisfy the hypotheses of Theorem~\ref{thm:surface-rank-bound}
and let $Y$ be a smooth CICY deformation of $X_0$. For a surface
projection $p:Y\to S$ as in Proposition~\ref{prop:surface-base-from-rows},
we use the $c_2$ pairing to identify the pullbacks of divisor classes
on $S$ in the transported integral basis $J_i$.

\begin{lemma}[Line bundles pulled back from a surface]
\label{lem:surface-pullback-cohomology}
For any line bundle $Q$ on $S$,
\begin{equation}
 \chi(Y,p^*Q)=(-K_S)\cdot Q,
 \qquad c_2(Y)\cdot p^*Q=12(-K_S)\cdot Q.
 \label{eq:mixed-surface-weight}
\end{equation}
\end{lemma}

\begin{proof}
Put $T=\cA_T$ and twist the Koszul resolution of $Y\subset S\times T$
by $Q\boxtimes\cO_T$. As in Lemma~\ref{lem:curve-compression},
projective-space cohomology~\cite{Bott1957} and the K\"unneth formula
show that a subset of equations can contribute only if it uses degree
$0$ or $n_j+1$ in each outside row $j$. A nonempty proper subset of
this kind would split the general fibre into a product on disjoint rows.
Since the fibre is a connected curve, some outside row would be constant
on it, contrary to the choice of $B$ in Proposition~\ref{prop:surface-base-from-rows}.
Only the first and last terms contribute. By
\eqref{eq:surface-external-degrees} the last term is
$(Q+K_S)\boxtimes K_T$. There are $\dim T-1$ equations and
$\chi(T,K_T)=(-1)^{\dim T}$, so Riemann-Roch on $S$ gives
\[
 \chi(Y,p^*Q)=\chi(S,Q)-\chi(S,Q+K_S)=(-K_S)\cdot Q.
\]
Since $(p^*Q)^3=0$, threefold Riemann-Roch gives the second equality
(see also \cite{Kollar2015Elliptic}).
\end{proof}

\begin{lemma}[Integral classes on a surface base]
\label{lem:integral-surface-classes}
For $Y$ in the deformation branch above and each maximal surface
projection $p:Y\to S$, the subgroup
$p^*\Pic(S)$ is generated by a subset of the original classes $J_i$.
If $S\simeq\mathbb F_2$, let $C$ be its negative section and $f$
its ruling class, and put $u=C+2f$. There are distinct original
classes $F_a,F_b$ such that
\begin{equation}
 p^*f=F_a,\qquad p^*u=F_a+F_b,\qquad p^*C=F_b-F_a.
 \label{eq:mixed-F2-classes}
\end{equation}
\end{lemma}

\begin{proof}
Choose an integral ample class $A$ on $S$, put $D=p^*A$, and set
$I_0=\{i:D^2J_i=0\}$. By the proof of
Theorem~\ref{thm:surface-rank-bound}, the corresponding surface $S_0$
on the starting member is del Pezzo, and its primitive nef generators
pull back to the $J_i$ with $i\in I_0$. The possibilities are~\cite{Dolgachev2012}
\[
\begin{array}{c|c|c}
 S_0&\text{integral nef basis}&(-K_{S_0})\text{-degrees}\\ \hline
 \PP^2&h&3\\
 \mathbb F_0=\PP^1\times\PP^1&f,g&2,2\\
 \mathbb F_1&h,f&3,2\\
 \text{degree-seven del Pezzo}&h,f,g&3,2,2
\end{array}
\]
where $h$ comes from a line in $\PP^2$ and $f,g$ are fibre classes
of maps to $\PP^1$. Denote their pullbacks by $H$ and $F_a,F_b$,
respectively, omitting absent classes. Each $F$ has square zero on the threefold.
For an integral nef class $Q$ on $S$, the coefficients of $p^*Q$ in
the original basis are integers by E1. The proof of Theorem~\ref{thm:surface-rank-bound}
shows that they are nonnegative and vanish outside $I_0$. Thus
\[
 p^*Q=a_HH+\sum_F a_FF,\qquad a_H,a_F\in\ZZ_{\geq0}.
\]
Applying \eqref{eq:mixed-surface-weight} on both $Y$ and the starting
member, and using deformation invariance of the $c_2$ pairing, gives
\begin{equation}
 3a_H+2\sum_F a_F=(-K_S)\cdot Q.
 \label{eq:mixed-integral-weights}
\end{equation}
For anticanonical degree two, $p^*Q$ is one of the $F$ classes, and
for degree three it is $H$. If $Q$ has degree four and $Q^2>0$, its
pullback has nonzero square since $p$ is surjective. This excludes
$2F$ and leaves $F_a+F_b$ with $a\ne b$.

Since $\rho(S)\leq3$, the weak del Pezzo classification leaves the four
surfaces in the table and two further cases~\cite{Dolgachev2012}.
In the four del Pezzo cases, the integral nef basis pulls back
to distinct original generators by the preceding argument and the
injectivity of pullback. On $\mathbb F_2$, the integral nef basis
$f,u=C+2f$ has anticanonical degrees $2,4$, with $u^2=2$.
Hence $p^*f=F_a$ and $p^*u=F_a+F_b$ after relabelling, giving
$p^*C=F_b-F_a$. The weak degree-seven surface is obtained by blowing
up a point of $\PP^2$ and then a point on its exceptional curve.
Let $e_1,e_2$ be the total exceptional classes. The integral nef basis
\[
 h,\qquad f=h-e_1,\qquad u=2h-e_1-e_2
\]
has degrees $3,2,4$, with $u^2=2$. Its elements pull back to $H,F_a,F_a+F_b$, respectively.
In both cases, subtracting $p^*f$ from $p^*u$ recovers $F_b$.
Thus in every case $p^*\Pic(S)$ is generated over $\ZZ$ by a subset
of the original classes $J_i$.
\end{proof}

\subsection{Surface presentations and distinct weak bases}
\label{app:mixed-surface-formats}
We now know the possible surface divisor classes. We next determine
which of them can occur as rows of a CICY configuration.
First replace the curve groups and complete the row section spaces
by the graph construction of Subsection~\ref{sec:graph-embeddings}, eliminating pure linear
equations. These operations preserve the threefold up to isomorphism.
They also preserve each surface base $S$.

If the target row of a graph replacement belongs to the surface group,
its coordinates are constant on a general fibre, where the graph
equation is a nonzero quadratic in the source $\PP^1$-coordinate.
Since the fibre is connected, the source coordinate takes a single
value there, so the source row belongs to the same group and the
replacement can be made on $S$.

\begin{proposition}[The possible surface presentations]
\label{prop:surface-presentations}
After curve replacements and completion of sections, a maximal
surface base has one of the following presentations, up to row
and column permutations:
\begin{center}
\small
\setlength{\tabcolsep}{4pt}
\begin{tabular}{@{}llll@{}}
\toprule
Surface & Ambient factors & Internal degrees & External sum\\
\midrule
$\PP^2$ & $\PP^2_h$ & none & $3h$\\
$\mathbb F_0$ & $\PP^1_f\times\PP^1_g$ & none & $2f+2g$\\
$\mathbb F_0$ & $\PP^3_u$ & $2$ & $2u$\\
$\mathbb F_0$ or $\mathbb F_2$
 & $\PP^1_f\times\PP^3_u$ & $(1,1),(1,1)$ & $2u$\\
$\mathbb F_1$ & $\PP^1_f\times\PP^2_h$ & $(1,1)$ & $f+2h$\\
Degree seven
 & $\PP^1_f\times\PP^1_g\times\PP^2_h$
 & $(1,0,1),(0,1,1)$ & $f+g+h$\\
\bottomrule
\end{tabular}
\end{center}
The quadric in $\PP^3$ is the standard Segre model, and the incidence
presentations in the last three rows are described in ref.~\cite{GreenHubsch1988Surfaces}.
On $\mathbb F_0$, $u=f+g$; on $\mathbb F_2$, $u=C+2f$.
Every external equation on the incidence presentation
$\PP^1_f\times\PP^3_u$ has degree zero in $f$.
\end{proposition}

\begin{proof}
Let $Q_1,\ldots,Q_m$ be the surface row bundles, with factors $\PP^{n_i}$.
After curve replacement the rows are independent by
Lemma~\ref{lem:row-relation-support}. The rank bound of
Theorem~\ref{thm:surface-rank-bound} and the equality $p_*\cO_Y=\cO_S$
then give, after section completion,
\[
 m\leq\rho(S)\leq3,\qquad n_i=h^0(S,Q_i)-1.
\]
A row with $Q_i^2=0$ has $n_i=1$ after curve replacement.

Put $a=\sum_i n_i$ and let $e_i$ be the total external degree in row $i$.
Since pure linear equations have been eliminated, each of the $a-2$
internal columns has total degree at least two. The Calabi-Yau row
sums and adjunction give
\begin{equation}
 -K_S=\sum_i e_iQ_i,
 \qquad 2(a-2)\leq a+m-\sum_i e_i,
 \qquad a\leq m+4-\sum_i e_i.
 \label{eq:mixed-surface-budget}
\end{equation}
Since some $e_i>0$, we have $a\leq6$.

For each tuple of positive row dimensions in this range, we list the
nonnegative internal matrices with $a-2$ columns, column sums at least
two and row sums at most $n_i+1$. Let $x_i$ denote the ambient
hyperplane classes. The intersection number $Q_i\cdot Q_j$ is the
coefficient of $\prod_k x_k^{n_k}$ in
\[
 x_ix_j\prod_\alpha\left(\sum_k q_{k\alpha}x_k\right).
\]
Up to row and column permutations, eleven matrices satisfy
$m\leq\rho(S)=10-K_S^2\leq3$.

Three of these matrices contain a quadratic equation supported on a
single $\PP^2$ factor. Its row has image of dimension at most one, so
it cannot remain a $\PP^2$ row after curve replacement. In a fourth
matrix, a $\PP^1$ factor occurs only in a quadratic supported on that
factor, giving either a disconnected or a nonreduced surface. The
remaining excluded matrix is the $(2,1)$ hypersurface in
$\PP^1\times\PP^2$. Its restriction sequence gives
$h^0(S,\cO_S(0,1))=4$, so the three coordinates of the $\PP^2$ row
do not span its sections.

The six remaining matrices are those in the table. In the incidence
presentation in $\PP^1_f\times\PP^3_u$, $K_S^2=8$ and $-K_S=2u$.
Thus $S$ is $\mathbb F_0$ or $\mathbb F_2$, since $\mathbb F_1$ has
primitive anticanonical class. The degree-seven model is del Pezzo
since $-K_S=f+g+h$ is ample. Finally, the two $(1,1)$ equations in
$\PP^1_f\times\PP^3_u$ exhaust the $f$-row sum, so every external
equation has degree zero in $f$.
\end{proof}

\paragraph{Replacing the surface presentation.}
For each surface block, our aim is to recover the rows corresponding to
the original classes $J_i$ of $C_0$ and to write the defining equations
of the threefold in those rows. By Lemma~\ref{lem:integral-surface-classes}
and Proposition~\ref{prop:surface-presentations}, this requires a further
replacement only for the quadric and incidence presentations of
$\mathbb F_0$, and a deformation in the case of $\mathbb F_2$.

For $S\simeq\mathbb F_0$, the two complete rulings identify $S$ with
$\PP^1_f\times\PP^1_g$. Their classes $f,g$ pull back to the original
classes $F_a,F_b$ on $Y$. In the quadric and incidence presentations
$u=f+g$, so the $u$-row has class $F_a+F_b$. Substituting the ruling
coordinates into an external equation of degree $d$ in $u$ gives a
polynomial of bidegree $(d,d)$. Since the external degrees sum to $2u$,
each ruling row has total degree two. The internal equations now hold
identically, and the rewritten external equations give an isomorphic
presentation of $Y$ in the two ruling rows. In the incidence
case, the existing row $f$ is one of these rulings, so any other surface
group using that row keeps the same map to $\PP^1_f$.

For $\PP^2$, $\mathbb F_1$ and the degree-seven del Pezzo surface, the
displayed row classes already pull back to original classes $J_i$, so
we use the existing rows and external equations.

On $\mathbb F_2$ with negative section $C$, the class $u-f=C+f$ pulls
back to $F_b$. Its degree $(C+f)\cdot C=-1$ prevents it from defining
a second ruling. We therefore keep the incidence presentation in
$\PP^1\times\PP^3$ until we deform the base to $\mathbb F_0$ with the
given free action in Appendix~\ref{app:mixed-equivariant-smoothing}.
To deform several such bases at once, we first show that distinct bases
use disjoint pairs of original row classes and that the inverse images
of their negative sections are disjoint.

\begin{lemma}[Distinct $\mathbb F_2$ bases]
\label{lem:disjoint-weak-bases}
Let $p:Y\to S\simeq\mathbb F_2$ be a maximal surface projection,
and let $C\subset S$ be the negative section. Then its inverse image
$E=p^{-1}(C)$ is a smooth divisor isomorphic to $\PP^1\times T$,
where $T$ is an elliptic curve. In terms of the original divisor
classes $F_a,F_b$ in \eqref{eq:mixed-F2-classes},
\[
 [E]=F_b-F_a.
\]
In any one presentation as in Proposition~\ref{prop:surface-presentations}, distinct maximal
$\mathbb F_2$ blocks use disjoint pairs of original row indices,
and the inverse images of their negative sections are disjoint.
\end{lemma}

\begin{proof}
By Proposition~\ref{prop:surface-presentations}, each external
equation depends on the surface coordinates only through the
$u$-row. An equation of degree $d$ in $u$, written as a polynomial
in the outside coordinates, has coefficients that are sections of $\cO_S(du)$.
Since $u\cdot C=0$ and $C\simeq\PP^1$, this bundle is trivial on
$C$. In a trivialization the coefficients are constant along $C$,
giving $E=C\times T$, where $T$ is the fibre over any point of $C$.
The argument in Appendix~\ref{app:surface-rank-proof} shows that
$T$ is a smooth connected curve with trivial canonical bundle, hence
elliptic. The same product over the negative section appears in the
elliptic model of ref.~\cite{MorrisonVafa1996II}.
By \eqref{eq:mixed-F2-classes}, we have $[E]=p^*C=F_b-F_a$.

Let $\ell=C\times\{t\}\subset E=C\times T$. Since $f\cdot C=1$
and $u\cdot C=0$, writing $F_a=J_a$ and $F_b=J_b$ in \eqref{eq:mixed-F2-classes} gives
\[
 J_a\cdot\ell=1,\qquad J_b\cdot\ell=-1.
\]

Now consider a second maximal $\mathbb F_2$ block in the same
presentation. Denote its projection by $p'$, the divisor
over its negative section by $E'$ and its index pair by $(a',b')$.
Write $f,u$ and $f',u'$ for their respective
$\PP^1$ and $\PP^3$ rows. The blocks cannot share
the $u$-row, since its pullback $U$ determines the maximal block
as the set of rows $H$ satisfying $U^2H=0$.
Indeed, $u^2=2$, so $U^2$ is numerically twice the class of a
general fibre. Nor can they share the $f$-row.
The two internal equations of bidegree $(1,1)$
exhaust its row sum of two. A second $\mathbb F_2$ block using this row would
therefore have to use the same two columns and hence the same
$u$-row.

In the product description $E=C\times T$, the point $t$ fixes
all coordinates outside the first block along $\ell$.
In particular, the second projection $p'$ is constant on $\ell$.
Its two row classes are $J_{a'}$ and $J_{a'}+J_{b'}$, so
\[
 J_{a'}\cdot\ell=J_{b'}\cdot\ell=0.
\]
It follows that $\{a,b\}\cap\{a',b'\}=\varnothing$.

If $x\in E\cap E'$, the ruling $\ell$ through $x$ would be
contained in the fibre of $p'$ over $p'(x)$. This fibre is a
smooth elliptic curve by the product description of $E'$.
It cannot contain $\ell\simeq\PP^1$. Thus $E\cap E'=\varnothing$.
\end{proof}

\subsection{Recovering the rows and the equation degrees}
\label{app:mixed-fixed-output}

On a smooth member $Y$ of $C$, the nef cone determines the recovered
rows, and the normal bundle of their embedding determines the columns.
An $\mathbb F_2$ base keeps its incidence rows on $Y$. We show that
recording the degrees after smoothing gives a matrix $N(C)$ depending
only on $C$ and invariant under the allowed identities, up to row and
column permutations.

\paragraph{Recovering the columns.}
By \eqref{eq:mixed-actual-nef} the recovered rows are the primitive
generators of the nef cone. Their complete spaces of sections fix
the embedding up to projective coordinate changes.

\begin{lemma}[Columns from a complete row embedding]
\label{lem:complete-row-columns}
Suppose two CICY presentations of the same smooth connected threefold
use the complete spaces of sections of the same integral Picard basis.
After matching the rows, their column multidegrees agree up to permutation.
\end{lemma}

\begin{proof}
The embeddings differ by changes of section bases, so their normal
bundles are isomorphic. The two complete intersections give
\[
 N\simeq\bigoplus_\alpha\cO_Y(D_\alpha)
 \simeq\bigoplus_\beta\cO_Y(D'_\beta).
\]
Uniqueness of the decomposition into indecomposable bundles
\cite{Atiyah1956} identifies the equation line bundles, with their
multiplicities. Their multidegrees agree because the row bundles
form an integral Picard basis.
\end{proof}

\paragraph{Uniqueness of the normalized matrix.}

Write $H_i$ for the current row classes. A row $Q$ of numerical
dimension two determines its maximal block by $\{i:Q^2H_i=0\}$,
and its internal columns are those supported on that block.
The curve replacement weights $c_2\cdot H_i/24$ and the columns
used to complete the row sections are also fixed by $C$.

The two remaining surface substitutions are
\begin{equation}
 \begin{array}{rcl}
 \PP^3_u[2]&:&
 u\text{-degree }d\longmapsto(d,d),\\
 \PP^1_f\times\PP^3_u[(1,1),(1,1)]&:&
 u\text{-degree }d\longmapsto(d,d).
 \end{array}
 \label{eq:mixed-degree-substitution}
\end{equation}
Both substitutions delete the internal columns. The incidence row $f$
has external degree zero. On $\mathbb F_0$, the rulings give $(d,d)$
by isomorphism. On $\mathbb F_2$, we record $(d,d)$ in $N(C)$ while
keeping $F_a,F_a+F_b$ on $Y$. Appendix~\ref{app:mixed-equivariant-smoothing}
realizes this substitution with the given free action.

Distinct maximal blocks cannot share a row of numerical dimension
two, since its general connected fibre determines the block.
In a block determined by such a row, every $\PP^1$ factor must occur
in an internal column. Otherwise the surface would be $\PP^1\times Z$
with $Z$ a curve, and the projection with two-dimensional image
would factor through $Z$. These two facts exclude sharing an incidence
row $f$ between such blocks, since both its columns also use $u$.

After either smooth quadric replacement, the two ruling rows have equal
degrees in every remaining column. If a different such block contained
just one ruling, its internal columns would omit that row. If it contained
both, their sum $u$ would already have been constant on its general
fibre, so the original blocks would coincide. An existing row proportional
to a new ruling already belonged to the replaced block by maximality.
The remaining $\mathbb F_2$ pairs are disjoint by
Lemma~\ref{lem:disjoint-weak-bases}.

Each substitution affects only its own rows, even in a shared external
column, and removes one mixed row of numerical dimension two. The
substitutions therefore terminate with the same $N(C)$ for every order
and every smooth member of $C$.

\paragraph{Invariance along the identity chain.}

On a common smooth member of adjacent configurations $C$ and $C'$,
\eqref{eq:mixed-actual-nef} identifies their recovered rows and
$\mathbb F_2$ pairs. Lemma~\ref{lem:complete-row-columns} identifies
the columns, so the same degree substitutions give
\begin{equation}
 N(C)=N(C').
 \label{eq:mixed-normal-matrix}
\end{equation}
Successive pairs may use different common members since $N(C)$ depends
only on $C$. As $C_0$ is already normalized, iteration gives
$N(C_N)=N(C_0)=C_0$.

\begin{corollary*}
Let $C_0$ be a chosen direct-class presentation. Consider all chains
from $C_0$ satisfying the hypotheses of Theorem~\ref{thm:mixed-equivariant-return}.
Every smooth member of every configuration reachable by such a chain
is isomorphic to a member of $C_0$ if and only if $C_0$ has no two
identical $\PP^1$ rows.
\end{corollary*}
\begin{proof}
Suppose first that $C_0$ has no such pair.
Applying \eqref{eq:mixed-normal-matrix} up to $C_r$ gives $N(C_r)=C_0$.
By \eqref{eq:mixed-degree-substitution}, any remaining $\mathbb F_2$ block
would give two identical $\PP^1$ rows in $N(C_r)$, since each external
degree $d$ becomes $(d,d)$. Thus no such block remains and all
replacements are isomorphisms.

Conversely, suppose that two $\PP^1$ rows of $C_0$ are identical.
Apply \eqref{eq:surface-two-one-rule} from right to left using the
family $S_\lambda=V(Q_\lambda)$ in the tetraquadric example of
Subsection~\ref{sec:deformation-extensions}.
By E1, the original projection onto $\PP^1\times\PP^1$ is surjective,
since otherwise the two independent row classes would both come
from a curve or a point. Since the external degrees are unchanged,
the projection argument of Appendix~\ref{app:surface-projections}
ensures that $Y_\lambda\to S_\lambda$ remains surjective.

By Bertini and openness of smoothness, general external equations
give a smooth projective family near $\lambda=0$. For $\lambda\ne0$,
the plane class on $S_\lambda\simeq\PP^1\times\PP^1$ has bidegree
$(1,1)$, so the nearby fibres admit the starting presentation.
They are connected, and hence so is $Y_0$. This step preserves the
big row classes since the affected rows factor through surfaces.

On $S_0\simeq\mathbb F_2$, the negative section lies over $z=[0:0:1]$.
As in the tetraquadric example, the second ruling class $h-f$ is
nef on the nearby fibres but has degree $-1$ on the line in $Y_0$
obtained by fixing this $z$ and a solution of the external equations.
Thus the nef cone of $Y_0$ is strictly smaller than its general nef
cone, whereas the two cones agree on every smooth member of $C_0$
by E2 and \eqref{eq:general-nef-orthant}. Hence $Y_0$ cannot admit
the starting presentation.
\end{proof}

\subsection{Smoothing the weak blocks with the given free action}
\label{app:mixed-equivariant-smoothing}

The remaining task is to deform the weak $\mathbb F_2$ bases
to $\mathbb F_0$ without changing the given free action.
We first construct the equivariant surface deformations, and
then extend the external equations over them.

\paragraph{The action on the weak surfaces.}

By \eqref{eq:mixed-actual-nef}, the recovered rows are the
primitive generators of the actual nef cone. Hence $G$ permutes
them and, by Lemma~\ref{lem:lift}, acts on the ambient product.
In a weak block the $u$-row $U$ has numerical dimension two.
The rows $L$ of its maximal surface block are exactly those with
$U^2L=0$. Thus $G$ permutes these projections and their
$\mathbb F_2$ bases up to isomorphism.

Absorbing their internal equations into the surface factors,
we write
\[
Y\subset\left(\prod_{i=1}^k S_i\right)\times A,
\qquad S_i\simeq\mathbb F_2.
\]
The external equations depend on each $S_i$ only through its
$u_i$-coordinates, with degrees satisfying
$\sum_\alpha a_{i\alpha}=2$.

\begin{lemma}[Equivariant deformation of the weak base]
\label{lem:equivariant-weak-base}
Each weak base $S\simeq\mathbb F_2$ admits a smooth deformation
to $\mathbb F_0$ equivariant under its stabilizer $H\subset G$.
The bundle $u=C+2f$ extends over the family, and its complete
sections give equivariant maps to a fixed $\PP^3$.
\end{lemma}

\begin{proof}
By Lemma~\ref{lem:disjoint-weak-bases}, the negative section
$C\subset S$ pulls back to
$E=C\times B$, where $B$ is elliptic.
The stabilizer permutes the $\PP^1$ rulings of $E$, since
every map $\PP^1\to B$ is constant. No nonidentity element
can preserve a ruling, as it would then have a fixed point
on it. Hence $H$ acts on $B$ by translations and preserves
its one-form. The holomorphic Lefschetz formula also gives
an invariant Calabi-Yau three-form \cite{AtiyahBott1968}.

Adjunction therefore gives equivariant isomorphisms
\[
 \operatorname{pr}_C^*N_{C/S}\simeq N_{E/Y}
 \simeq K_E\simeq\operatorname{pr}_C^*K_C.
\]
Pushing forward along $\operatorname{pr}_C$ and using
$H^0(B,\cO_B)=\CC$ gives
\begin{equation}
N_{C/S}\simeq_H K_C.
\label{eq:mixed-equivariant-normal}
\end{equation}

Identify the ruling base with $C$, and write $r:S\to C$.
The natural $H$-actions on the two factors of
$\cO_S(u)=\cO_S(C)\otimes r^*K_C^{-1}$ give a linearization
whose restriction to $C$ is trivial by \eqref{eq:mixed-equivariant-normal}.
With $\PP(V)$ parametrizing lines, $V=(r_*\cO_S(u))^\vee$
gives $S=\PP(V)$, and the
negative section gives an equivariant sequence
\[
0\to\cO_C\to V\to N_{C/S}\to0.
\]
It splits by $H^1(C,\cO_C(2))=0$, and averaging makes
the splitting equivariant. Thus $V\simeq_H\cO_C\oplus K_C$.

For $C=\PP(W)$, the Euler sequence
\[
0\to K_C\to W^\vee\otimes\cO_C(-1)\to\cO_C\to0
\]
is $\operatorname{PGL}(W)$-equivariant since scalars cancel on the middle term. Pushing it out along
multiplication by $t$ on $K_C$ gives an equivariant family
of extensions with middle bundles $V_t$, where
\[
V_0=\cO_C\oplus K_C,\qquad
V_t\simeq\cO_C(-1)^{\oplus2}\quad(t\ne0).
\]
Consequently,
\begin{equation}
S_t=\PP(V_t),\qquad
S_0\simeq_H S,\quad S_t\simeq\mathbb F_0\quad(t\ne0).
\label{eq:mixed-SO3-smoothing}
\end{equation}

The underlying surface deformation is also described in ref.~\cite{BerglundHubsch2018}.
The tautological dual bundle $U$ restricts to $u$ at zero
and to $\cO(1,1)$ elsewhere. The dual extension and
$H^1(C,\cO_C)=0$ show that its relative section bundle
is an extension of the constant bundle $H^0(C,T_C)$
by $\cO_{\mathbb A^1}$. This splits equivariantly by
affineness and averaging, with the prescribed identification
at zero. Hence the complete sections give equivariant maps
$\varphi_t:S_t\to\PP^3_u$ to a fixed projective space.
\end{proof}

Transport this construction along each $G$-orbit of weak
blocks, using the same parameter $t$.

\paragraph{Equivariant external equations.}

Let $T\subset A$ be defined by the equations independent
of the weak factors, and let $F_1,\ldots,F_r$ be the remaining
equations. The row-degree bound gives the following common-zero
property: after fixing any complementary coordinates satisfying
their internal equations, assign each remaining equation to
a weak factor in which it has positive degree. No factor is
chosen more than twice. The product of the equation classes
therefore contains a positive monomial $\prod_i u_i^{m_i}$
with $m_i\leq2$. Since $u_i^2=2$, the top Chern class is nonzero,
so the equations have a common zero.

In particular, $Y\to T$ is surjective. Thus $T$ is connected,
$G$-stable, and smooth by the Jacobian criterion, with
$d=\dim T=3-2k+r$.

The central images of the $S_i$ in their fixed $\PP^3$
spaces are quadrics $q_i=0$. In the relative multigraded
coordinate ring over $T$, consider
\[
\mathcal J=(q_1,\ldots,q_k,F_1,\ldots,F_r).
\]
This ideal is saturated. Indeed, its affine zero set has
dimension $3+k$ where all coordinate blocks are nonzero.
If $s>0$ blocks vanish, the common-zero property lifts the
projective zero set in the remaining factors to the central image of $Y$,
of dimension three, so the corresponding affine stratum has dimension at most
$3+k-s$. Every component, however, has dimension at least
$d+4k-(k+r)=3+k$. Thus no component lies in the irrelevant
locus. The generators form a regular sequence, and the
ideal is generically reduced because the central surface
maps are isomorphisms away from their negative sections.
A complete intersection has no embedded components, so
$\mathcal J$ is reduced and saturated. It is the ideal of the
central image of $Y$, which is $G$-stable by equivariance of
the surface maps.

We now remove the dependence of the external equations on
the central quadrics. In each quadratic polynomial space
choose a stabilizer-invariant complement to the line
$\CC q_i$, and transport it along the group orbit.
Such complements exist by averaging. Replace each $F_\alpha$
by its projection onto these complements in the rows where
$a_{i\alpha}=2$, leaving the other degrees unchanged.
Denote the resulting polynomials by $\widetilde F_\alpha$.
Each difference $F_\alpha-\widetilde F_\alpha$ lies in the ideal
$(q_1,\ldots,q_k)$, so the
projected equations give the original sections on the central surfaces.

By the conormal argument of Lemma~\ref{lem:complete-row-columns},
$G$ permutes the column multidegrees of the recovered presentation.
The internal weak columns have positive $f_i$-degree, and the
remaining columns with positive weak degree are exactly the external
columns $F_\beta$. Thus the weak multidegree $d$ of
$g\widetilde F_\alpha$ is that of some $F_\gamma$.
Locally on $T$, stability of $\mathcal J$ gives a homogeneous relation
\[
 g\widetilde F_\alpha
 =\sum_{i:\,d_i=2} A_iq_i+\sum_\beta B_\beta\widetilde F_\beta.
\]
Project in the weak rows where $d_i=2$. The left side is fixed
because the complements were transported with the group action.
Each $A_i$ has degree zero in row $i$, so the quadric terms
disappear. The column $F_\gamma$ uses the whole degree of each
of these rows. For $\beta\ne\gamma$, the projection therefore
acts only on $B_\beta$. For $\beta=\gamma$, it fixes the product
since $B_\gamma$ has degree zero in these rows. The projected
relation thus belongs to $(\widetilde F_\beta)$.

Applying the same argument to $g^{-1}$ shows that the modified
external equations generate a $G$-stable ideal sheaf independent
of the central quadrics.

\paragraph{Completing the deformation.}

On $(\prod_i S_i(t))\times T$, impose the pullbacks of
the fixed polynomials $\widetilde F_\alpha$ through the
maps $\varphi_{i,t}$. The central fibre is the original
$Y$ with its given action. By the relative Jacobian criterion
and properness, smoothness and freeness persist near zero.

For $t\ne0$, every weak surface is $\mathbb F_0$ and
$U_i(t)=f_i+g_i$. Thus each external degree becomes
$(a_{i\alpha},a_{i\alpha})$, recovering the matrix
$N(C)=C_0$ by Appendix~\ref{app:mixed-fixed-output}.

The smooth members of $C_0$ have complete row sections by
Proposition~\ref{prop:e3-uniform}. The quotients form a smooth
projective family. The quotient map is finite \'etale, and the
group norm of a relatively ample bundle descends to a relatively
ample bundle on the quotient.
If $\Nef(Y)=\mathcal C$, no weak blocks remain and all
replacements are isomorphisms.
This proves Theorem~\ref{thm:mixed-equivariant-return}.


\end{document}